\documentclass[12pt]{article}
\pdfoutput=1
\usepackage{draft}
\usepackage{multirow}
\usepackage{diagbox}
\newtheorem{conjecture}{Conjecture}

\newtheorem{question}{Question}
\newtheorem{theorem}{Theorem}
\newtheorem{proposition}{Proposition}
\newtheorem{lemma}{Lemma}
\usepackage{comment}
\newcommand{\Proof}[1][Proof]{\par\noindent\emph{#1.}\ }

\newcommand{\bW}{\mathbb{W}}
\newcommand{\bV}{\mathbb{V}}

\begin{document}

\begin{center}

\hfill \\
\hfill \\
\vskip 1cm

\title{On Refined BPS Invariants of 3-Manifolds
}

\author{Du Pei}

\address{Centre for Quantum Mathematics, University of Southern Denmark, \\Campusvej 55, 5230 Odense, Denmark}

\email{dpei@imada.sdu.dk}

\end{center}

\begin{abstract} We propose and study a refinement of the $\hat Z$ invariant motivated by the 3d--3d correspondence and the geometry of Higgs bundles on a disk. Using an improved understanding of the $T[M_3]$ theory and its boundary conditions, we define a new two-variable series $\hat Z_a(M_3;q,t)$ via a refined integral for negative-definite plumbed 3-manifolds, possibly with vertices of higher genus. We prove that it is a topological invariant and reduces to the unrefined $\hat Z$ at $t=1$ for Seifert manifolds, and that Wilson lines, which are inserted via Macdonald polynomials, give rise to Cherednik's DAHA--Jones polynomials of torus knots. In examples, we show that the new invariant recovers refined Chern--Simons theory at roots of unity, leads to surgery formulae organized by Bailey chains, and satisfies $q$-difference equations that encode the 3-manifold character variety in the classical limit, in a way reminiscent of the AJ conjecture. We also propose a candidate for its categorification, which for lens spaces is given by a relative Lie algebra (co)homology. 

\end{abstract}

 \tableofcontents

\section{Introduction}

The $\hat Z$ invariant is designed to count BPS states in M-theory when a stack of M5-branes wraps a 3-manifold \cite{Gukov:2016gkn,Gukov:2017kmk}. While currently we do not have a universal definition for all 3-manifolds, there are classes for which it can be defined \cite{Cheng:2018vpl,Chung:2018rea,Gukov:2019mnk,Park:2020edg,Park:2021ufu,Costantino:2021yfd,Ri:2022bxf,Murakami:2022bhn}.

For Seifert manifolds, physics predicts that it can be refined by an additional ``Macdonald $t$ parameter,'' which is related to a rotation of Higgs fields on a disk (cf.~\cite[Section~4]{Gukov:2020lqm}), together with a list of expected properties. Although various generalizations of $\hat Z$ have been constructed in the literature (see e.g.~\cite{Chung:2018rea,Park:2019xey,Ferrari:2020avq,Akhmechet:2021drb,Ri:2022bxf,LilesMcSpirit,Liles:2024,Moore:2024}),
this exact refinement fulfilling all items on the wishlist has hitherto been unknown.

In this paper, we construct exactly such a refined invariant with almost all the anticipated properties. 

\subsection{The refined integral}

We will start with the original definition for plumbed 3-manifolds,
\begin{equation}\label{eq:GPPV}
\begin{aligned}
\hat Z_a(M_3;q)&=q^{-\frac{3s+\sum_v a_v}{4}}\;\mathrm{v.p.}\oint\prod_{v}\frac{dz_v}{2\pi i z_v}\Big(z_v-\frac1{z_v}\Big)^{2-d_v}\;\Theta^{-M}_a(z)\,,\\
\Theta^{-M}_a(z)&=\sum_{\ell\in 2M\bZ^s+a}q^{-\frac{(\ell,M^{-1}\ell)}{4}}\prod_v z_v^{\ell_v}\,.
\end{aligned}
\end{equation}
Here $M_3$ is given by a plumbing tree with $s$ vertices, weights $a_v$, degrees $d_v$ and negative-definite linking matrix $M$, the label $a\in(2\bZ^s+d)/2M\bZ^s$ corresponds to a Spin$^c$ structure, and ``v.p.'' denotes taking the principal value (the average of the expansions of the integrand for $|z_v|<1$ and $|z_v|>1$).

The proposed new invariant is given by an integral of the same form as \eqref{eq:GPPV},
\begin{equation}\label{eq:refinedint}
\hat Z_a(M_3;q,t)=q^{-\frac{3s+\sum_va_v}{4}}\oint_{0}\prod_{v}\frac{dz_v}{2\pi iz_v}\,\Big(z_v-\frac1{z_v}\Big)^{2-d_v}\Phi(z_v)^{1-d_v}\prod_{(u,v)}\tilde K(z_u^2,z_v^2)\;\Theta^{-M}_{a}(z;t)\,,
\end{equation}
where the first and second products respectively run over the vertices and edges of the tree, and
\begin{equation}\label{eq:refinedtheta}
\Theta^{-M}_{a}(z;t):=\sum_{\ell\in2M\bZ^s+a}q^{-\frac{(\ell,M^{-1}\ell)}{4}}\;t^{\frac{(\tilde d,\,M^{-1}(\ell+\tilde d))}{2}}\prod_vz_v^{\ell_v}\,,
\end{equation}
with $\tilde d$ standing for the vector $(d_v-2)_v$. The symbol $\oint_0$ means taking the constant term of the integrand when expanded at $z_v\to0$, which replaces the principal value description in the original integral.\footnote{In fact, when $|q|<|qt|<1$, (equivalently~$|q|<|t^{-1}|<1$), the integrand has no poles in the region $0<|z_v|\le 1$, and the integral for each $z_v$ can be along the unit circle.
}

Besides the $t$-refined theta function, the two new ingredients are
\begin{equation}\label{eq:local}
\Phi(z):=\frac{(z^2/t;q)_\infty}{(1-z^2)\,(qtz^2;q)_\infty}\,,
\end{equation}
associated with the vertices, and
\begin{equation}\label{eq:kernel}
\tilde K(x,y):=\frac{(qt;q)_\infty\,(qxy;q)_\infty}{(qtx;q)_\infty\,(qty;q)_\infty}\sum_{n\ge0}\frac{(x/t;q)_n\,(y/t;q)_n}{(q;q)_n\,(qxy;q)_n}\,(qt)^n\,
\end{equation}
associated with the edges. 

The vertex factor $\Phi$ is a ``one-sided'' version (i.e.~the half associated with the positive root) of the Macdonald weight of type $A_1$.
 The edge factor $\tilde K$ is built from the Harish-Chandra series of the Macdonald operator of type $A_1$, as we will explain in Section~\ref{sec:refined}.

At $t=1$, one has $\Phi=1$, $\tilde K=1$ and $\Theta^{-M}_a(z;1)=\Theta^{-M}_a(z)$, so that the refined integral \eqref{eq:refinedint} becomes the original one \eqref{eq:GPPV} with the principal value replaced by the expansion at $z_v\to0$ (or equivalently, an integral along $|z_v|<1$). If the plumbing tree has at most one vertex of degree at least three, the expansions at $0$ and at $\infty$ are exchanged by $\ell\mapsto-\ell$, which sends $a$ to $-a$, leading to
\begin{equation}\label{eq:t1}
\tfrac12\Big(\hat Z_a(M_3;q,1)+\hat Z_{-a}(M_3;q,1)\Big)=\hat Z_a(M_3;q)\,.
\end{equation}
Therefore, in the $t=1$ limit, we recover the unrefined $\hat Z$ for Seifert manifolds, while giving a new variant of it for general plumbed 3-manifolds.

\subsection{Integral \texorpdfstring{$(q,t)$}{(q,t)}-series}

The proposed refined invariant turns out to fulfill quite a long list of expected properties. To begin with, the expression \eqref{eq:refinedint} is an integral series in $q$ and $t$:
\begin{theorem}\label{thm:integral}
For every negative-definite plumbing tree and every label $a$, there are rational numbers $\Delta_a$ and $y_a$ such that
\begin{equation}\label{eq:integral}
\hat Z_a(M_3;q,t)=q^{\Delta_a}\,t^{y_a}\;S_a(q,t)\,,\qquad S_a(q,t)\in\bZ[t,t^{-1}][[q]]\,.
\end{equation}
\end{theorem}
\noindent In other words, up to a monomial, the refined invariant is a power series in $q$ whose coefficients are Laurent polynomials in $t$ with integer coefficients. Moreover, the series $S_a(q,t)$ converges for $|q|<1$ and $t\in\bC^*$, so for any fixed $t\neq 0$ it is a holomorphic function of $q$ inside the unit disk.

To give an example, for the Brieskorn sphere $\Sigma(2,3,7)$, given by the plumbing tree
\begin{equation}\label{eq:tree237}
\begin{tikzpicture}[baseline=-0.6ex,scale=1.25,pv/.style={circle,fill,inner sep=1.6pt}]
\node[pv,label=above:{$-1$}] (c) at (0,0) {};
\node[pv,label=above:{$-2$}] (a) at (-1,0) {};
\node[pv,label=above:{$-3$}] (b) at (1,0) {};
\node[pv,label=right:{$-7$}] (d) at (0,-0.8) {};
\draw (a)--(c)--(b) (c)--(d);
\end{tikzpicture},
\end{equation}
one has 
\begin{equation}\label{eq:S237}
\begin{aligned}
\hat Z\big(\Sigma(2,3,7);q,t\big)&=q^{\frac12}\sum_{n\ge0}(-1)^n\,q^{\frac{n(n+1)}{2}}\,\frac{(qt;q)_n}{(q;q)_{2n}}\\
&=q^{\frac12}\Big(1-q-(1-t)q^2-(1-t)q^3-(1-t)q^4-q^5-(1-t^2)q^6\\
&\qquad-t(1-t)q^7-2t(1-t)q^8+(1-t)(1-2t)q^9+(2-4t+3t^2)q^{10}\\
&\qquad+(3-6t+2t^2)q^{11}+(3-7t+3t^2+t^3)q^{12}+\ldots\Big)\,.
\end{aligned}
\end{equation}
The coefficients are actually in $\bZ[t]$, and at $t=1$ it gives back the false theta function
\begin{equation}\label{eq:false237}
\begin{aligned}
\hat Z\big(\Sigma(2,3,7);q\big)&=q^{\frac12}\sum_{n\ge0}\frac{(-1)^n\,q^{\frac{n(n+1)}{2}}}{(q^{n+1};q)_n}\\
&=q^{\frac12}\big(1-q-q^5+q^{10}-q^{11}+q^{18}+q^{30}-q^{41}\\
&\qquad\quad+q^{43}-q^{56}-q^{76}+q^{93}-q^{96}+q^{115}+\ldots\big)\,.
\end{aligned}
\end{equation}
The summands of \eqref{eq:S237} are rational functions of $q$ and $t$, so that one can apply $(q,t)\mapsto(q^{-1},t^{-1})$ term by term, which corresponds to reversing the orientation, giving
\begin{equation}\label{eq:mock}
\hat Z\big(\overline{\Sigma(2,3,7)};q,t\big)=q^{-\frac12}\sum_{n\ge0}q^{n^2}\,t^{-n}\,\frac{(qt;q)_n}{(q;q)_{2n}}\,.
\end{equation}
At $t=1$, this is Ramanujan's mock theta function $F_0(q)=\sum_nq^{n^2}/(q^{n+1};q)_n$ of order seven. Therefore, we recover the relation between false and mock theta functions in \cite{Cheng:2018vpl} as the values at $(q,t)$ and at $(q^{-1},t^{-1})$ of a single sum.

\subsection{Topological invariance}

As for the original version, we show that the refinement is an invariant of plumbed 3-manifolds by proving invariance under the Neumann moves: 
\begin{theorem}\label{thm:invariance}
Let $\Gamma$ and $\Gamma'$ be negative-definite plumbing trees related by Neumann moves. Then the integrals \eqref{eq:refinedint} of $\Gamma$ and $\Gamma'$ give identical $(q,t)$-series for every $a$. Hence the collection $\{\hat Z_a(M_3;q,t)\}_a$, with the labels identified through the moves, depends only on $M_3$.
\end{theorem}

The refinement can also tell apart 3-manifolds whose series $\hat Z_a(q)$ coincide as collections. Consider the Seifert manifolds
given by the following plumbing graphs,
\begin{equation}\label{eq:pair}
\begin{aligned}
A=M\big({-2};(7,2),(7,5),(7,6)\big):\quad&\begin{tikzpicture}[baseline=-0.6ex,scale=0.95,pv/.style={circle,fill,inner sep=1.6pt}]
\node[pv,label=above:{$-2$}] (c) at (0,0) {};
\node[pv,label=above:{$-4$}] (a1) at (-1,0.55) {};
\node[pv,label=above:{$-2$}] (a2) at (-2,1.1) {};
\node[pv,label=below:{$-2$}] (b1) at (-1,-0.55) {};
\node[pv,label=below:{$-2$}] (b2) at (-2,-1.1) {};
\node[pv,label=below:{$-3$}] (b3) at (-3,-1.65) {};
\draw (c)--(a1)--(a2) (c)--(b1)--(b2)--(b3);
\foreach \i in {1,...,6} \node[pv,label=above:{$-2$}] (r\i) at (\i,0) {};
\draw (c)--(r1)--(r2)--(r3)--(r4)--(r5)--(r6);
\end{tikzpicture}
\end{aligned}
\end{equation}
and
\begin{equation}\label{eq:pairB}
\begin{aligned}
B=M\big({-2};(7,3),(7,4),(7,6)\big):\quad&\begin{tikzpicture}[baseline=-0.6ex,scale=0.95,pv/.style={circle,fill,inner sep=1.6pt}]
\node[pv,label=above:{$-2$}] (c) at (0,0) {};
\node[pv,label=above:{$-2$}] (a1) at (-1,0.55) {};
\node[pv,label=above:{$-4$}] (a2) at (-2,1.1) {};
\node[pv,label=below:{$-3$}] (b1) at (-1,-0.55) {};
\node[pv,label=below:{$-2$}] (b2) at (-2,-1.1) {};
\node[pv,label=below:{$-2$}] (b3) at (-3,-1.65) {};
\draw (c)--(a1)--(a2) (c)--(b1)--(b2)--(b3);
\foreach \i in {1,...,6} \node[pv,label=above:{$-2$}] (r\i) at (\i,0) {};
\draw (c)--(r1)--(r2)--(r3)--(r4)--(r5)--(r6);
\end{tikzpicture}
\end{aligned}
\end{equation}
which differ by reversing the two short legs. They are not homeomorphic, since their Seifert invariants differ, but they do have the same $H_1=(\bZ/7)^2$ with isomorphic linking forms and the same 49 series $\hat Z_a(q)$ up to a relabeling of $a$. 

However, their refined invariants differ, and this is visible already in the block $\hat Z_0$ labeled by the unique spin structure. For both manifolds this block vanishes at $t=1$, whereas
\begin{equation}\label{eq:pairZ0}
\begin{aligned}
\hat Z_0(A;q,t)&=-t^{-\frac47}(1-t)\Big(q^{\frac52}+2(1-t)\,q^{\frac72}+(2-t)^2\,q^{\frac92}+2(1-t)(3-t)\,q^{\frac{11}2}+\ldots\Big)\,,\\
\hat Z_0(B;q,t)&=-t^{\frac37}(1-t)\Big(q^{\frac92}-\big(t^{-1}-2+2t\big)\,q^{\frac{11}2}+\ldots\Big)\,,
\end{aligned}
\end{equation}
which differ already at the leading term. 

\subsection{Relations to (refined) Chern--Simons theory}

While for non-Seifert manifolds the refined invariant at $t=1$ is in general different from the unrefined version, the two have the same radial limits. Therefore, they can both recover the WRT invariant (see Section~\ref{sec:roots}). On the other hand, at $t=q^\beta$ with rational $\beta$, it is instead expected to recover the refined Chern--Simons theory of \cite{Aganagic:2011sg}. 

Let $Z^{\rm rCS}_k(M_3;b)$ denote the refined Chern--Simons invariant at level $k$
and refinement parameter $b=\beta+1$, computed along a plumbing graph from the refined $S$ and $T$ matrices for integer $b$ and from the matrices of \cite{Arthamonov:2015rha,Arthamonov:2017oxw} for rational $b$.
By direct computation, we verified the following in a large class of examples:
\begin{conjecture}\label{conj:radial}
Let $M_3$ be a Seifert integral homology sphere and $b$ a rational number with odd denominator. As $q\to e^{2\pi i/(k+2b)}$ radially, with $t=q^{b-1}$,
\begin{equation}\label{eq:radial}
\frac{\hat Z(M_3;q,t)}{\hat Z(S^3;q,t)}\;\longrightarrow\;\frac{Z^{\rm rCS}_k(M_3;b)}{Z^{\rm rCS}_k(S^3;b)}\,,
\end{equation}
up to a phase factor.
\end{conjecture}
There is a similar observation for more general plumbed manifolds, which we discuss in Section~\ref{sec:rcs}.

\subsection{Wilson line and DAHA}

One good way to see that our refinement is really turning on the ``Macdonald $t$'' as advertised is to further generalize it to include knots via Wilson lines.

We claim that Wilson lines along the circle fibers of the plumbing are inserted by placing Macdonald polynomials $P_c(z_v;q,\mathsf t)$ with $\mathsf t=qt$ in the integrand of \eqref{eq:refinedint}. For plumbings of $S^3$,  the refined invariant with Wilson lines (normalized by $\hat Z(S^3)$) reproduces Cherednik's DAHA--Jones polynomials \cite{Cherednik:2011nr,Cherednik:2014xza,Cherednik:2015wga}. 

More precisely, let $\Gamma$ be a negative-definite plumbing tree of $S^3$ and $v$ one of its vertices. Then the circle fiber over $v$ is an iterated torus knot $K_v$ of algebraic type with framing $-(M^{-1})_{vv}$ \cite{EisenbudNeumann:1985}. We have
\begin{theorem}\label{thm:algebraic}
For every $\lambda\ge0$,
the integral \eqref{eq:refinedint} with the Macdonald polynomial $P_\lambda(z_v;q,\mathsf t)$ inserted, the label $a$ shifted by $\lambda$ at $v$, and divided by $\hat Z(S^3;q,t)$, equals $P_\lambda(\mathsf t^{1/2};q,\mathsf t)$ times the DAHA--Jones polynomial of $K_v$ with this framing colored by $P_\lambda$, evaluated at $(q^{-1},\mathsf t^{-1})$. 
\end{theorem}

\noindent Here the DAHA--Jones polynomial of \cite{Cherednik:2014xza} carries a built-in framing, the one induced by the torus of the last cabling \cite[\S2.1 and Prop.~4.2]{Cherednik:2014xza}, and a change of framing by $f$ multiplies it by $\Theta_\lambda^{-f}$, with $\Theta_\lambda=q^{\lambda^2/4}\mathsf t^{\lambda/2}$.

With insertions at several vertices, we conjecture that one obtains the DAHA invariants of colored algebraic links.

As an example, consider the trefoil with the fundamental Wilson line $W$ colored by $P_1(z)=z+z^{-1}$, which is the fiber over the middle vertex of the plumbing graph
\begin{equation}\label{eq:treetrefoil}
\begin{tikzpicture}[baseline=-0.6ex,scale=1.25,pv/.style={circle,fill,inner sep=1.6pt}]
\node[pv,label=above:{$-2$}] (a) at (-1,0) {};
\node[circle,draw,inner sep=2.2pt,label=above:{$-1$},label=below:{$P_1$}] (c) at (0,0) {};
\node[pv] at (0,0) {};
\node[pv,label=above:{$-3$}] (b) at (1,0) {};
\draw (a)--(c)--(b);
\end{tikzpicture}
\end{equation}
of $S^3$. We have
\begin{equation}\label{eq:trefoilintro}
\langle W\rangle:=\frac{\hat Z(S^3;W)}{\hat Z(S^3)}=-q^{\frac12}\big(\mathsf t^{\frac12}+\mathsf t^{-\frac12}\big)\big(1-\mathsf t-q\mathsf t^2\big)\,,
\end{equation}
which is exactly $P_1(\mathsf t^{1/2})=\mathsf t^{1/2}+\mathsf t^{-1/2}$ times the DAHA--Jones polynomial $q^{-3/2}\mathsf t^{-2}\big(1+q\mathsf t-q\mathsf t^2\big)$ of the trefoil \cite{Cherednik:2011nr} evaluated at $(q^{-1},\mathsf t^{-1})$.

Conversely, the requirement that Wilson lines can be moved across the plumbing moves singles out the local factors $\Phi$ and $\tilde K$ in \eqref{eq:local} and \eqref{eq:kernel}. Therefore, our $t$-refinement is essentially the unique one. More details can be found in Section~\ref{sec:wilson} and Appendix~\ref{app:wilsonUV}.

\subsection{Higher genera}

The formula also has a generalization when the base of the Seifert manifold has higher genus. 

For plumbing trees whose vertices carry genera $g_v$, one replaces the vertex factor by $(z_v-z_v^{-1})^{2-d_v-2g_v}\,\Phi(z_v)^{1-d_v-g_v}$, that is, each handle contributes $[(z-z^{-1})^2\Phi(z)]^{-1}$, and $\tilde d$ by $(d_v-2+2g_v)_v$. The resulting series is again invariant under the Neumann moves, and it has the following properties (Section~\ref{sec:genus}):
\begin{itemize}
\item At $t=1$ it reduces to the formulae of \cite{Gukov:2017kmk,Chung:2018rea} for Seifert manifolds over a surface of genus $g$.

\item At $t=q^{-1}$ (i.e.~$\mathsf t=1$), it is trivial for every genus with only one block being nonzero given by a power of $q$.
\item For $g\ge2$, while the series in general have no radial limits, at $t=1$ the regularized values of the blocks can nevertheless recover the WRT invariant. 
\item At $t=q^\beta$ with $\beta$ a non-negative integer, each handle contributes the inverse of the Macdonald weight, the refined counterpart of the factor $S_{0j}^{-2}$. For circle bundles, the regularized values of the blocks recover the refined Chern--Simons invariants. 

\end{itemize}

As an example, for the analogue of $\Sigma(2,3,7)$ over a surface of genus $g$,
\begin{equation}\label{eq:tree237g}
\begin{tikzpicture}[baseline=-0.6ex,scale=1.25,pv/.style={circle,fill,inner sep=1.6pt}]
\node[pv,label={[xshift=-1pt]below left:{$-1$}}] (c) at (0,0) {};
\node[pv,label=above:{$-2$}] (a) at (-1,0) {};
\node[pv,label=above:{$-3$}] (b) at (1,0) {};
\node[pv,label=right:{$-7$}] (d) at (0,-0.8) {};
\draw (a)--(c)--(b) (c)--(d);
\draw (c) .. controls (0.6,1.0) and (-0.6,1.0) .. (c);
\node[circle,draw,fill=white,inner sep=1pt] at (0,0.74) {\scriptsize $g$};
\end{tikzpicture}\,,
\end{equation}
the series is $\hat Z(q,t)=q^{\frac12+42g^2+g}\,S_g(q,t)$, where $S_g(q,q^{-1})=1$ and, for $g=1,2$, $S_g\in\bZ[t][[q]]$ with
\begin{equation}\label{eq:star237gt}
S_g(q,t)=1-\frac{q^{12g+1}t^{12g}(1-qt)}{1-q}+\frac{q^{24g+5}t^{24g}(1-t)(1-qt)}{(1-q)(1-q^2)}+O\big(t^{28g}\big)\,.
\end{equation}
At $t=1$ it is the false theta function of $\Sigma(2,3,7)$ weighted by binomial coefficients,
\begin{equation}\label{eq:star237g}
\hat Z(q)=q^{\frac12}\sum_{n\ge1}\chi(n)\binom{\lfloor (n-1)/84\rfloor+g}{2g}\,q^{\frac{n^2-1}{168}}\,,
\end{equation}
where $\chi(n)=1$ for $n\equiv1,41,55,71$ and $\chi(n)=-1$ for $n\equiv13,29,43,83\pmod{84}$, and $0$ otherwise.

\subsection{More properties}

The refined invariant has further properties, of which we list a few.
\begin{itemize}

\item \emph{Roots of unity at $t=1$.} While for plumbings with several vertices of degree at least three, the refined series at $t=1$ in general does not reproduce the unrefined $\hat Z$, we find that they differ by terms that are exponentially small at roots of unity (Section~\ref{sec:roots}).

\item \emph{Knots, surgery and Bailey Chain.} The new invariant also leads to a refinement of the $F_K$ series for knots of Gukov and Manolescu~\cite{Gukov:2019mnk}, and the behavior of the refined $\hat Z$ invariant under knot surgeries can be organized by Bailey chains (Section~\ref{sec:knots}).

\item \emph{Closed formulae.} As an application of the surgery formula, in many cases, we obtain or conjecture closed formulae for the refined invariants, including $\Sigma(2,3,6k+1)$ and $\Sigma(2,3,6k-1)$ (Section~\ref{sec:closed}).

\item \emph{Difference equations.} As a function of $t$, the refined series satisfies linear $q$-difference equations. In the examples their order is the dimension of the skein module of $M_3$,
and their classical limit is a curve that contains the 3-manifold character variety, including irreducible flat connections (Section~\ref{sec:difference}).

\item \textit{Geometric interpretation.} For $M_3=L(p,1)$, we explain in Section~\ref{sec:higgs} that the refined invariant can be understood via the geometry of the moduli space of Higgs bundles on a disk.

\item \emph{Categorification.} In Section~\ref{sec:categorification}, motivated by the description of the $T[M_3]$ theory, we propose a candidate for the categorification of $\hat Z$.

\end{itemize}

While pursuing this work, we made substantial use of AI coding agents to carry out computational and mathematical tasks (see page~\pageref{sec:tooluse}). In the process, they established various other properties of the new invariant. Interested readers are welcome to read the details---including many explicit $q$- and $(q,t)$-series and some of the proofs that we only sketch here or outright omit---written by the agents themselves \cite{AInote}.

\section{\texorpdfstring{$\hat Z(q,t)$}{Ẑ(q,t)} from 3d--3d correspondence}\label{sec:physics}

In this section, we will explain how the various ingredients of the refined integral \eqref{eq:refinedint} arise from physics. More mathematically inclined readers are encouraged to only skim through this section and then start with Section~\ref{sec:refined} instead.

\subsection{The refinement}

The $\hat Z$ invariant is expected to capture the partition function of the 6d $(2,0)$ theory on $M_3\times D^2\times_qS^1$. When realized in M-theory, one has a stack of M5-branes wrapping the zero section of $T^*M_3$ with a local Calabi--Yau metric. When $M_3$ is Seifert, one expects a choice of a (possibly degenerate) metric with an isometry rotating the two co-normal directions of the Seifert fibers. This is expected to give an additional fugacity $t$ for counting BPS states (see, e.g.,~\cite{Gukov:2004hz,Gukov:2007tf,Aganagic:2011sg,Gukov:2015sna}).

There are two useful ways to reduce the system to lower dimensions as illustrated below.
\begin{center}
\begin{tikzpicture}[>=stealth,box/.style={draw,rounded corners=3pt,align=center,inner sep=5pt,font=\small}]
\node[box] (top) at (0,0) {6d $(2,0)$ theory\\ on $M_3\times D^2\times_qS^1$};
\node[box] (left) at (-5.1,-3.2) {3d $\cN=2$ theory $T[M_3]$\\ on $D^2\times_qS^1$\\[2pt] {\footnotesize\color{green!50!black}$\U(1)_t$: flavor symmetry}};
\node[box] (right) at (5.1,-3.2) {Rozansky--Witten theory\\ on $M_3$ with target $\cM_H(G,D^2)$\\[2pt] {\footnotesize\color{green!50!black}$\U(1)_t$: rotation of the Higgs field}};
\node (z) at (0,-6.1) {$\hat Z_a(M_3;q,t)$};
\draw[->] ($(top.south west)!1/4!(top.south east)$) -- node[above,sloped,pos=0.62,blue,font=\footnotesize,align=center] {compactify\\ on $M_3$} ($(left.north west)!2/3!(left.north east)$);
\draw[->] ($(top.south west)!3/4!(top.south east)$) -- node[above,sloped,pos=0.62,blue,font=\footnotesize,align=center] {compactify\\ on $D^2\times_qS^1$} ($(right.north west)!1/3!(right.north east)$);
\draw[->,dashed] ($(left.south west)!2/3!(left.south east)$) -- node[below,sloped,pos=0.42,blue,font=\footnotesize] {half index} ($(z.north west)!1/4!(z.north east)$);
\draw[->,dashed] ($(right.south west)!1/3!(right.south east)$) -- node[below,sloped,pos=0.42,blue,font=\footnotesize] {partition function} ($(z.north west)!3/4!(z.north east)$);
\end{tikzpicture}
\end{center}

One is to relate it to the 3d $\cN=2$ theory $T[M_3]$ \cite{dimofte2011vortex,dimofte2014gauge,Dimofte:2011py} on $D^2\times_qS^1$, for which $\hat Z$ is the half index with a boundary condition at $\partial D^2$ labeled by $a$, while the other is to first compactify the 6d $(2,0)$ theory on $S^1\times D^2$, leading to a Rozansky--Witten theory \cite{Rozansky:1996bq} on $M_3$ whose target is the moduli space $\cM_H(G,D^2)$ of Higgs bundles on the disk, with the gauge group $G$ given by data labeling the 6d $(2,0)$ theory and its polarization on $D^2\times S^1$ \cite{Witten:1996hc,Witten:1998wy,Witten:2009at,Gaiotto:2010be,Gukov:2020btk,Gukov:2025dol},
and one expects
\begin{equation}\label{eq:GHNPPS}
\hat Z(M_3)\;\sim \;Z_{\rm RW}\big[M_3;\,\cM_H(G,D^2)\big]\,
\end{equation}
can be recovered from the topological sigma model suitably defined and normalized.

The fugacity $t$ enters the two descriptions in different ways. On one side, $\U(1)_t$ is expected to be an additional flavor symmetry of $T[M_3]$ when $M_3$ is a Seifert manifold, while, on the other, it rotates the Higgs field (i.e.~the cotangent fiber). 

To actually specify $\cM_H(G,D^2)$, one needs to specify a boundary condition at $\partial D^2$. The choice made in \cite{Gukov:2020lqm} is with a Dirichlet boundary condition for the gauge field, under which the Higgs bundles are trivialized along the boundary circle. This leads to the models 
\begin{equation}\label{eq:models}
\cM_H(G,D^2)\;\sim\;G_\bC(\!(z)\!)\times_{G_\bC[[z]]}\mathfrak g_\bC[[z]]\qquad\text{and}\qquad\cM_H(G,D^2)\;\sim\;\mathrm{Map}(S^1,G_\bC)/G_\bC\,.
\end{equation}
The former is the algebraic model on the formal disk, a version of the cotangent bundle $T^*\mathrm{Gr}_{G_\bC}$ of the affine Grassmannian, while the latter is the analytic model given by Hitchin's equation on the actual disk with the Dirichlet boundary condition, which are expected to be equivalent.

For $S^3$ and $G=\SU(2)$, the geometry of this moduli space $\cM_H(G,D^2)$ gives the prediction
\begin{equation}\label{eq:S3product}
\hat Z(S^3;q,t)\sim\frac{1}{(q^2t^2;q)_\infty}\,,
\end{equation}
the character of the functions on the Hitchin base of the formal disk, which turns out to be part of our refined invariant. Indeed, for $S^3=[-1]$, taking the constant term and summing by parts in \eqref{eq:refinedint} gives
\begin{equation}\label{eq:S3sum}
\begin{aligned}
\hat Z(S^3;q,t)&=q^{\frac12}\sum_{m\ge0}\frac{(q^{-1}t^{-2};q)_m\,(1-q^{2m-1}t^{-2})}{(q;q)_m}\,q^{m^2-m}\,t^{-m}=q^{\frac12}\,\frac{(q^{-1}t^{-2};q)_\infty}{(t^{-1};q)_\infty}\\
&=\Big(-q^{-\frac12}\,t^{-3}\,\frac{\theta(t^2;q)}{\theta(t;q)}\,(qt;q)_\infty\Big)\cdot\frac{1}{(q^2t^2;q)_\infty}\,,
\end{aligned}
\end{equation}
where $\theta(y;q)=(y;q)_\infty(q/y;q)_\infty$.

The natural pairing on the space of states of the solid torus is Macdonald's inner product with parameters $(q,qt)$ \cite{FGT}. Notice that $\mathsf t=qt$ is what appears as Macdonald's parameter, as the modes $\varphi_nz^n\,dz$ of the Higgs field have weights $tq,tq^2,tq^3,\ldots$, with the extra power of $q$ coming from $dz$. 

One might wonder whether the prefactor in the above is just a ``normalization factor,'' or whether it carries physical meaning. In particular, does it suggest using a different boundary condition on $\partial D^2$ instead of the Dirichlet one?

\subsection{Integral for plumbed manifolds}

While we will return to the Higgs-bundle side at a later point in Section~\ref{sec:higgs}, for now we will explore the $T[M_3]$ side.

The two perspectives are largely complementary, often leading to different yet compatible expected properties for the refined invariant. 
On the $T[M_3]$ side, one prediction is exactly the existence of the refined integral for more general plumbed manifolds.

This comes from the observation that, if one views a Seifert manifold as a family of tori over a graph, one is expected to be able to build the $T[M_3]$ theory from BPS junctions, $S$ and $T$ domain walls and boundary conditions \cite[Sec.~5]{pei20163d} (see also~\cite{terashima2011text,Cecotti:2011iy,HwangPasquettiSacchi:2021,Comi:2022sl2z,Eckhard:2019jgg}).
Although together they preserve only 3d $\cN=2$ supersymmetry unless $M_3$ has reduced holonomy, all the ingredients are expected to share a $\U(1)_t$ global symmetry.

Therefore, the half index of $T[M_3]$ with the $t$-refinement is still expected to be given by an integral \cite{GaddeGukovPutrov:2013walls,YoshidaSugiyama:2014,Dimofte:2017tpi}. Furthermore, as these ingredients can also be used to build general plumbed manifolds that are not necessarily Seifert, one expects the integral expression to generalize to these cases as well.

To actually use this perspective to derive the integral formula \eqref{eq:refinedint}, there are two steps from the physics side: one should first find the Lagrangian (or other effective descriptions) of the various ingredients, while the second is to find the boundary condition labeled by $a$ at the boundary of the disk. 

It turns out that the prescription given in \cite[Sec.~5]{pei20163d} is a valid starting point, but one needs a slightly unusual boundary condition, which we discuss next.

\subsubsection{The Borel boundary condition}\label{sec:borel}

When trying to come up with a suitable vertex factor $\Phi$ for the refined invariant, motivated by half indices of 3d $\cN=2$ theories, one might try to start with the full Macdonald weight
\begin{equation}\label{eq:Delta}
\Delta(z)=\frac{(z^2;q)_\infty\,(z^{-2};q)_\infty}{(qtz^2;q)_\infty\,(qtz^{-2};q)_\infty}
\end{equation}
of type $A_1$, as it is the contribution of an $\SU(2)$ vector multiplet and an adjoint chiral multiplet with Neumann boundary conditions. It is a product of two factors, 
\begin{equation}
    \Delta(z)=\Delta_+(z)\,\Delta_+(z^{-1})\,
\quad \text{with }\Delta_+(z)=\frac{(z^2;q)_\infty}{(qtz^2;q)_\infty}\,,
\end{equation}
one for each root of $\SU(2)$, and it is invariant under the Weyl reflection $z\mapsto z^{-1}$. However, what we actually use is the ``positive half'' of it, in which the parameter $t$ appears only with the positive root,
\begin{equation}\label{eq:onesided}
\begin{aligned}
\Big(z-\frac1z\Big)^{2}\Phi(z)&=-\big(1-z^{-2}\big)\,\frac{(z^2/t;q)_\infty}{(z^2;q)_\infty}\;\Delta_+(z)\\
&=-\big(1-z^{-2}\big)\,\frac{(z^2/t;q)_\infty}{(qtz^2;q)_\infty}\,.
\end{aligned}
\end{equation}
Compared with $\Delta$, the factor $\Delta_+(z^{-1})$ of the negative root is replaced by $1-z^{-2}$ times $(z^2/t;q)_\infty/(z^2;q)_\infty$, and the two are related by a ratio of theta functions,
\begin{equation}\label{eq:thetaratio}
\Big(z-\frac1z\Big)^{2}\Phi(z)=-\,\frac{\theta(z^2/t;q)}{\theta(z^2;q)}\;\Delta(z)\,.
\end{equation}
We claim that this ratio is the effect of a change of boundary condition at $\partial D^2\times S^1$ from the usual Neumann boundary condition to a mixed boundary condition of ``Borel type.'' 

Concretely, at the boundary the $\SU(2)$ gauge field is reduced to its Cartan component, and the adjoint chiral multiplet $\phi$ to the Borel subalgebra of upper triangular matrices,
\begin{equation}\label{eq:borelbc}
A\big|_{\partial D^2\times S^1}\sim\begin{pmatrix}A_0&0\\0&-A_0\end{pmatrix},\qquad \phi\big|_{\partial D^2\times S^1}\sim\begin{pmatrix}\phi_0&\phi_+\\0&-\phi_0\end{pmatrix}.
\end{equation}
In other words, the Cartan component of the vector multiplet satisfies a Neumann and its root components a Dirichlet boundary condition, while $\phi_0$ and $\phi_+$ satisfy Neumann and $\phi_-$ Dirichlet boundary conditions. 

In the half index, $\theta(z^2/t;q)$ is the change of $\phi_-$ from Neumann to Dirichlet, and $1/\theta(z^2;q)$ the change of the vector multiplet together with an additional boundary Fermi multiplet which is needed to cancel the gauge anomaly and will be discussed in more detail in Section~\ref{sec:boundarytheta}. 

Since $\phi$ takes values in the Borel subalgebra at the boundary, we call this a ``Borel boundary condition.'' The same local structure---a reduction of the gauge group to the maximal torus with the Higgs field in a Borel subalgebra---characterizes the surface operators of Gukov and Witten \cite{gukov2008gauge} for generic values of their parameters. Here it is imposed at a boundary rather than along a submanifold of codimension two, but the two can be related when reducing on the meridian of the surface defect (cf.~\cite[Section~2.4]{Gukov:2025dol}).

This asymmetric boundary condition, which treats the positive and negative roots differently, is what makes the vertex factor $\Phi$ ``one-sided'' and what makes the expansion at $z_v\to0$ in the refined integral \eqref{eq:refinedint} possible---$\Phi$ is a power series in $z^2$, whereas $\Delta$ has poles at $z^2=qt,q^2t,q^3t,\ldots$ which accumulate at $z=0$. 

\subsubsection{The ``bifundamental''}

The edge kernel $\tilde K$ has a similar interpretation in terms of a half index, but with more familiar boundary conditions. Namely,
\begin{equation}\label{eq:edgehalf}
\frac{(qtx;q)_\infty}{(x/t;q)_\infty}\,\tilde K(x,y)=\frac{(qy;q)_\infty}{(qty;q)_\infty}\sum_{n\ge0}\frac{(qt;q)_n\,(qty;q)_n}{(q;q)_n\,(qy;q)_n}\Big(\frac{x}{t}\Big)^{n}
\end{equation}
is the half index of the $\cN=2^*$ version of the theory $T[\SU(2)]$ on the $S$-duality wall \cite{Gaiotto:2008ak} with Dirichlet boundary conditions for its $\U(1)$ gauge field, for one chiral multiplet $Q$ of each hypermultiplet and for the adjoint chiral multiplet, and a Neumann boundary condition for the other chiral multiplet $\tilde Q$. 

The sum in \eqref{eq:edgehalf} runs over the vortex number $n$, and $x/t$ and $y$ are the fugacities of (the Cartan parts of) the topological and the flavor $\SU(2)$ symmetries of $T[\SU(2)]$, with the shift of $x$ by $1/t$ coming from a mixed Chern--Simons coupling between the $\U(1)$ gauge field and $\U(1)_t$.

Notice that \eqref{eq:edgehalf} by itself is not truly symmetric, and one  should instead remove the prefactor
\begin{equation}
\frac{(qtx;q)_\infty}{(x/t;q)_\infty}=\frac1{R(x)}.
\end{equation}
This signifies that our edge theory is not really the $T[\SU(2)]$ theory, but a slightly modified version, which we will discuss more carefully in Section~\ref{sec:superpotential}. 
Although, due to this modification, the true edge theory is technically different from the   ``vanilla $T[\SU(2)]$ theory,'' we will still often use the latter name to refer to the edge theory when the distinction is immaterial.

Such a theory serves as a bifundamental that connects two gauge nodes (vertices). Although the boundary condition it obeys seems to be a familiar one, it turns out to be highly restricted as it has to be compatible with the Borel boundary condition for the two gauge nodes that couple to the two $\SU(2)$ global symmetries of the edge theory. Therefore, we will refer to the entire boundary condition of the $T[M_3]$ theory as ``of Borel type.''

One can also add $g_v$ handles to the vertex $v$ at the plumbing graph, which can be viewed as edges connecting $v$ with itself. However, these do not carry the $S$-duality wall. Instead, each  translates into an honest bifundamental, giving an adjoint hypermultiplet as the edge is connected to itself \cite{pei20163d} (cf.~\cite{Benini:2010uu}).

Viewing it as the pair $(\Phi_i,\tilde\Phi_i)$ of adjoint chiral multiplets, at the boundary $\Phi_i$ takes values in $\mathfrak n_+$ and $\tilde\Phi_i$ in the Borel subalgebra $\mathfrak b$. Compared with the boundary condition of \cite[Sec.~3.3.1]{Gukov:2017kmk}, the positive root component of $\Phi_i$ and the negative root component of $\tilde\Phi_i$ have changed their boundary conditions (Section~\ref{sec:superpotential}).

Accounting for their contribution leads to higher-genus generalizations of \eqref{eq:refinedint}, which we will study in Section~\ref{sec:genus}.

\subsubsection{The boundary degrees of freedom}\label{sec:boundarytheta}

The two remaining pieces, the theta function and the factor $\theta(z^{-2};q)$
of the refined integral come from the boundary degrees of freedom. 

On the boundary, similar to the proposal of \cite{Gukov:2017kmk}, there is a $\U(1)^s$ WZW model (i.e.\ $s$ chiral bosons) with one $\U(1)$ for each vertex and level matrix $M$, and its characters are the theta functions of the lattice $\bZ^s$ with the quadratic form $-M$, divided by $(q;q)_\infty^s$. In addition, there is a boundary Fermi multiplet with charge $-2$ under the Cartan $\U(1)$ and neutral under $\U(1)_t$, whose half index is
\begin{equation}\label{eq:fermi}
\theta(z^{-2};q)=(z^{-2};q)_\infty\,(qz^2;q)_\infty\,.
\end{equation}
Therefore, together they account for the remaining piece of the refined integral, provided that the theta functions indeed refine to $\Theta^{-M}_a(z;t)$.

To obtain the refined theta functions from the WZW model, one also needs the $\U(1)_t$ charges on the modes. It turns out that this is uniquely fixed by the mixed anomaly between the abelian boundary gauge symmetry and $\U(1)_t$. 

This is the mixed Chern--Simons term in the following action 
\begin{equation}\label{eq:CSterms}
\frac{1}{4\pi}\sum_{u,v}M_{uv}\,A_u\wedge dA_v\;+\;\frac{1}{2\pi}\sum_v\frac{d_v-2}{2}\,A_v\wedge dA_t\;+\;\frac{k_{tt}}{4\pi}\,A_t\wedge dA_t\,.
\end{equation}
Here $A_v$ are the abelian gauge fields, one for each vertex, while $A_t$ is the background field of $\U(1)_t$. The pure gauge term, coming from the abelian part of the bulk Chern--Simons term, corresponds to $q^{-(\ell,M^{-1}\ell)/4}$, while the mixed term gives the factor $t^{(\tilde d,M^{-1}\ell)/2}$. The last term is a background counterterm that does not contribute to the half index, but we include it to allow the boundary mode to carry fractional $\U(1)_t$ charges. In particular, the vacuum also has a non-trivial charge, leading to a constant $t^{(\tilde d,M^{-1}\tilde d)/2}$.\footnote{This charge can be understood from the partially twisted 6d theory as follows. The twist identifies the background field of $\U(1)_t$ with a connection on the log canonical bundle $K_{\Sigma_v}(D_v)$ of the base $\Sigma_v$ of each vertex, of degree $\tilde d_v=d_v-2+2g_v$. With the mixed term, the Chern--Simons terms then combine into $\frac1{4\pi}(A+cA_t)^{T}M(A+cA_t)$ with $c=M^{-1}\tilde d/2$, while the boundary ground state carries the gauge charge $\tilde d$. Thus a state of momentum $\ell$ has $\U(1)_t$ charge $(c,\ell+\tilde d)=\frac12(\tilde d,M^{-1}(\ell+\tilde d))$, the exponent in \eqref{eq:refinedtheta}, and the vacuum has $\frac12(\tilde d,M^{-1}\tilde d)$. 
} 

Notice that the mixed term is odd under the Weyl reflection $A_v\mapsto-A_v$. It therefore cannot be the restriction of a (mixed) Chern--Simons term of the non-abelian gauge fields. Accordingly, the $t$-refined theta function is not invariant under $z_v\mapsto z_v^{-1}$, $\ell\mapsto-\ell$, unlike the unrefined one. 

However, the mixed term is compatible with the Borel boundary condition, which reduces the gauge group to its maximal torus at the boundary and is itself not invariant under the Weyl reflection, and it is in fact characterizing the 't Hooft anomaly of the Borel-type boundary condition generated by integrating out fermions that become massive at the boundary. This is what we will analyze in Section~\ref{sec:boundaryanomaly}, but before that, there is a final ingredient to incorporate in the $T[M_3]$ theory.

\subsubsection{The superpotential}\label{sec:superpotential}

So far we have reproduced all the $z$-dependent part of the integrand from the $T[M_3]$ theory. However, there is an additional issue for us to take care of---the Cartan component $\phi_{v,0}$ of the adjoint chiral multiplet at each vertex.

\paragraph{The problem.} As it is neutral, it only contributes a $z$-independent $1/(qt;q)_\infty$ factor, and one might want to just factor it out and declare that the convention is to not include such factors in the integral.

However, we do not want to regularize our invariant by an $s$-dependent factor, while, on the other hand, any $s$-independent normalization would lead to tension with invariance under Kirby/Neumann moves, which can change the number of vertices $s$. 

To solve this problem, we first notice that only a diagonal combination of all $\phi_{v,0}$---whose zero mode represents the tensor-branch moduli of the 6d theory (i.e.~separating the two M5-branes in the $A_1$ case)---should remain massless, while all other combinations ought to be massive. Indeed, one should not be able to freely separate the M5-branes apart over a given vertex $v$---but not over the rest---without incurring an energy penalty. 

Therefore, it is natural to expect that there is a superpotential for each of the edge ``bifundamentals'' that enforces $\phi_{u,0}=\phi_{v,0}$ for the two connected vertices. 

In the simplest case of the abelian theory, this is realized via a Lagrange multiplier
\begin{equation}\label{eq:Wabelian}
W_e=\Lambda_e\,(\phi_{v}-\phi_{u})
\end{equation}
for each edge $e$ between the vertices $u$ and $v$, where $\Lambda_e$ has R-charge $0$ and $\U(1)_t$ charge $-1$. 

For $\SU(2)$ the Cartan components alone are not gauge invariant, and we cannot simply replace $\phi_v$ and $\phi_u$ above with $\phi_{v,0}$ and $\phi_{u,0}$, and the multiplier has to couple to the rest of the theory. 

\paragraph{The non-abelian Lagrange multiplier.} Let $\mu_H$ and $\mu_C$ be the moment maps of the flavor and of the topological $\SU(2)$ symmetry of the wall, whose fugacities are $y=z_v^2$ and $x=z_u^2$, and let $\Phi_c$ be the adjoint chiral multiplet of its $\U(1)$ gauge field. With the additional parts, the superpotential is
\begin{equation}\label{eq:Wedge}
W_e=\mathrm{Tr}\big(X_e(\phi_v-\mu_H)\big)+\mathrm{Tr}\big(\phi_u\,\mu_C\big)+\tilde Q\,\Phi_c\,Q\,,
\end{equation}
where $X_e$ is an adjoint chiral multiplet of $\SU(2)_v$ with R-charge $0$ and $\U(1)_t$ charge $-1$, whose Cartan component plays the role of $\Lambda_e$.

Notice that we only added the first term, as the last two terms are already in the $S$-duality wall theory---$\tilde Q\Phi_cQ$ is the superpotential of the $\cN=4$ theory $T[\SU(2)]$ written in the $\cN=2$ language, while $\mathrm{Tr}(\phi_u\mu_C)$ couples its topological $\SU(2)$ to the vertex $u$. Also the form of the first term is almost completely fixed by the charges. With R-charge $1$ and $\U(1)_t$ charge $\frac12$ for $Q$ and $\tilde Q$, the moment map $\mu_H$ has the same charges $(2,1)$ as $\phi_v$, while $\Phi_c$ and $\mu_C$ have $(0,-1)$. Hence $\phi_u$ can couple to $\mu_C$ directly, whereas $\mu_H$ can be identified with $\phi_v$ only through a multiplier of charges $(0,-1)$.

In the first term, what we added is really just the $\mathrm{Tr}\big(X_e(\phi_v)\big)$ half---the $\mathrm{Tr}\big(X_e\mu_H\big)$ part was introduced in \cite{Nedelin:2017nsb}, and in \cite{Aprile:2018oau} it was argued that such a term is in fact needed to make the mass deformed $T[\SU(2)]$ theory self-dual.\footnote{Our multiplier $X_e$ is referred to as a flip field in \cite{Nedelin:2017nsb,Aprile:2018oau}, where the theory with such a field included is referred to as $FT[\SU(2)]$ and found to have symmetric $S^3_b$ partition function and holomorphic blocks. 
Our analysis lends further credence to the self-duality of $FT[\SU(2)]$ by showing the consistency of the Borel boundary condition and the symmetry of the edge factor $\tilde K$. 
In particular, the multiplier/flip fields are needed to match the mixed anomalies of the Borel boundary condition. We will provide a stronger test of the conjectured self-duality of the $FT[\SU(2)]$ theory---as well as that of the Borel boundary condition---in Section~\ref{sec:categorification} at the level of BPS states.} Without such a field, the difference in the charges of $\mu_C$ and $\mu_H$ would lead to $t\mapsto (qt)^{-1}$ under the duality, but the $\mathrm{Tr}\big(X_e\mu_H\big)$ term lets $X_e$, which has the same charges as $\mu_C$, ``take up the role'' of $\mu_H$ to restore self-duality. 

\paragraph{Boundary supersymmetry.} To make sure that this superpotential is compatible with the boundary condition, we need to verify that it vanishes at the boundary. Given the Borel boundary condition of $\phi_v$, this forces $X_{e,0}$ and $X_{e,-}$ to be Dirichlet and $X_{e,+}$ Neumann, so that at the boundary $X_e$ takes values in $\mathfrak n_+$. It also forces $\mu_H$ to be upper triangular at the boundary. At the other end, $\mu_C$ takes values in $\mathfrak n_+$ at the boundary.
Its Cartan component $\Phi_c$ is Dirichlet, so that every term of \eqref{eq:Wedge} vanishes at the boundary.

\paragraph{The multiplier mechanism.} The way that the non-abelian multiplier eliminates the ``excess motion'' is through a slightly more complicated mechanism compared to the abelian case. The boundary condition selects the Higgs vacuum of the $T[\SU(2)]$ theory in which $Q$ is a highest-weight vector, so that $\mu_H$ is upper triangular. The Cartan component $\phi_{u,0}$ enters as the complex FI parameter $2\phi_{u,0}$, so the eigenvalues of $\mu_H$ are $\pm\phi_{u,0}$, and the F-term of $X_{e,0}$ sets $\phi_{v,0}=\pm\phi_{u,0}$.%
On a tree the $s-1$ constraints are independent, and exactly one combination of the $\phi_{v,0}$ survives.

\paragraph{The half index and the refined integral.} Now we can fully reproduce the proposed integrand of the refined $\hat Z$. Up to a monomial, the multiplier at $v$ contributes $(qt;q)_\infty$ times $[(z_v-z_v^{-1})\Phi(z_v)]^{-1}$,
the factor that the integrand has for each edge at $v$, and by \eqref{eq:edgehalf} the same factor at the $x$-end is canceled by the factor $(x/t;q)_\infty/(qtx;q)_\infty$ of $\tilde K$. 

The product of the half indices of the vertices of Section~\ref{sec:borel}, of the multipliers and of the walls \eqref{eq:edgehalf} is therefore the integrand of \eqref{eq:refinedint} without the theta function, times $\prod_vz_v^{-d_v}$ and $(-(q;q)_\infty)^s/(qt;q)_\infty$. After the factor $1/(q;q)_\infty^s$ of the boundary WZW model, a single factor $1/(qt;q)_\infty$ remains, that of the surviving diagonal combination. 

\paragraph{Adding handles.}  A handle is glued by the honest bifundamental, and it turns out that the native term $\mathrm{Tr}\,\tilde\Phi_i\phi_v\Phi_i$ suffices and no additional Lagrange multiplier is needed. Its content is the pair of adjoint chiral multiplets $(\Phi_i,\tilde\Phi_i)$, with charges $(0,-1)$ and $(0,0)$ under $\U(1)_R$ and $\U(1)_t$ (their $\U(1)_\beta$) and the superpotential $\mathrm{Tr}\,\tilde\Phi_i\phi_v\Phi_i$. 

When viewing $\Phi_i$ as a multiplier, it forces $\phi_v$ to commute with $\tilde\Phi_i$, which constrains only the root components, so the diagonal combination survives. 

At the boundary, we let the multiplier $\Phi_i$ take values in $\mathfrak n_+$ and $\tilde\Phi_i$ in $\mathfrak b$. Of the boundary conditions of \cite[Sec.~3.3.1]{Gukov:2017kmk}, this changes only those of the positive root component of $\Phi_i$ and of the negative root component of $\tilde\Phi_i$. The Cartan components keep their boundary conditions and contribute a factor independent of $z$, and the root components contribute
\begin{equation}
\frac{(qtz^2;q)_\infty}{(z^2/t;q)_\infty\,(1-z^2)}\,,
\end{equation}
which is the handle factor $[(z-z^{-1})^2\Phi(z)]^{-1}$ of Section~\ref{sec:genus} up to a monomial. 

\paragraph{Diagonal combination.} The remaining combination $\sum_v\phi_{v,0}$ gives a universal overall factor of $1/(qt;q)_\infty$
(more precisely one for each connected component of $M_3$) which we chose to not include in our definition of the refined invariant. Therefore, the expression \eqref{eq:refinedint} is actually the normalized version, which differs from the partition function of $T[M_3]$ by such a factor.

\subsubsection{Canceling boundary anomaly}\label{sec:boundaryanomaly}

There are two facts concerning the boundary anomaly that we will now explain:

\begin{itemize}
    \item The full gauge anomaly on the boundary matches that of the Chern--Simons term in the bulk. 
    \item The mixed gauge--$\U(1)_t$ anomaly cancels between the WZW model and other parts of the boundary condition.
\end{itemize}

In other words, we want to show that the anomaly action \eqref{eq:CSterms} is indeed describing the anomaly of the WZW part of the boundary.

\paragraph{Gauge anomaly.} It might seem that we have already achieved the first item as the boundary WZW model cancels the gauge anomaly by itself. However, it remains to be established that the other pieces of the boundary condition won't give a net contribution, and it turns out that the boundary Fermi multiplet is needed for this purpose.

In Table~\ref{tab:anomaly}, we list the contributions of the various ingredients of $T[M_3]$ to the gauge anomaly and to the mixed gauge--$\U(1)_t$ anomaly discussed below, both for the Neumann boundary condition of \cite{Gukov:2017kmk} and for the Borel boundary condition, with $\tilde d_v=d_v-2+2g_v$.

\begin{table}[htbp]
\centering
\setlength{\tabcolsep}{5pt}
\renewcommand{\arraystretch}{1.3}
\begin{tabular}{|l|c|c|c|c|c|c|}\hline
  & \multicolumn{3}{c|}{Neumann } & \multicolumn{3}{c|}{Borel}\\\cline{2-7}
  & boundary & gauge & mixed & boundary & gauge & mixed\\
 \multirow{-3}{*}{\diagbox[innerwidth=\widthof{$T[\SU(2)]$ theory (edge)},height=3.9\line]{ingredients}{boundary type}} & condition & anomaly & anomaly & condition & anomaly & anomaly\\\hline
\hline
vector multiplet $V_+$ & N & $+2$ & $0$ & D & $-2$ & $0$\\
vector multiplet $V_-$ & N & $+2$ & $0$ & D & $-2$ & $0$\\
chiral multiplet $\phi_+$ & N & $-2$ & $-1$ & N & $-2$ & $-1$\\
chiral multiplet  $\phi_-$ & N & $-2$ & $+1$ & D & $+2$ & $-1$\\ 
$T[\SU(2)]$ theory (edge) & mixed & $2M_{u\neq v}$ & --- &
mixed & $2M_{u\neq v}$ & $1,-1$\\
multiplier $X_{e,+}$ & --- & --- & --- & N & $-2$ & $0,+1$\\
multiplier $X_{e,-}$ & --- & --- & --- & D & $+2$ & $0,+1$\\
handle $\Phi_{i,+}$ & D & $+2$ & $-1$ & N & $-2$ & $+1$\\
handle $\Phi_{i,-}$ & D & $+2$ & $+1$ & D & $+2$ & $+1$\\
handle $\tilde\Phi_{i,+}$ & N & $-2$ & $0$ & N & $-2$ & $0$\\
handle $\tilde\Phi_{i,-}$ & N & $-2$ & $0$ & D & $+2$ & $0$\\\hline
Fermi multiplet $\Gamma$ &--- & --- & --- &--- & $+4$ & $0$\\
WZW model & --- & $-2M$ & $0$ & ---& $-2M$ & $-\tilde d_v$\\\hline

 Chern--Simons term & --- & $2M_{vv}$ & $0$ &--- & $2M_{vv}$ & $0$\\
\hline
total & & $0$ & $0$ & & $0$ & $0$\\\hline
\end{tabular}
\caption{Comparison of the anomaly cancellation of $T[M_3]$ for the Neumann boundary condition of \cite{Gukov:2017kmk} and for the Borel boundary condition. Here N and D stand for Neumann and Dirichlet boundary conditions for bulk superfields,  $\tilde d_v=d_v-2+2g_v$, $V_\pm$ and $\phi_\pm$ are the components of the $\SU(2)$ vector and adjoint chiral multiplet along the roots at the vertex $v$, $\Gamma$ is the boundary Fermi multiplet with charge $-2$, $X_{e,\pm}$ are the root components of the multiplier of Section~\ref{sec:superpotential} of an edge $e$ (related to the ``flip field'' in \cite{Nedelin:2017nsb,Aprile:2018oau}) whose $y$-end is $v$, and $\Phi_{i,\pm}$ and $\tilde\Phi_{i,\pm}$ those of the pair of adjoint chiral multiplets of a handle at $v$. The $T[\SU(2)]$ theory of an edge contributes $+1$ to the mixed anomaly at its $x$-end and $-1$ at its $y$-end, while the two multiplier components $X_{e,\pm}$ contribute $0$ at the $x$-end and $+1$ at the $y$-end.
The Cartan components do not contribute and are not listed.}
\label{tab:anomaly}
\end{table}

Here, we used the following facts (see e.g.~\cite[(2.46), (3.21), (3.25)]{Dimofte:2017tpi}):
\begin{itemize}
    \item A 3d chiral multiplet of charge $Q$ (equals $\pm2$ for $\phi_\pm$) contributes $-\frac{Q^2}{2}$ with a Neumann and $+\frac{Q^2}{2}$ with a Dirichlet boundary condition. The sign reflects the sign of the fermion mass picked by the boundary condition.
    \item The root components of a vector multiplet contribute like chiral multiplets with the opposite boundary condition, $+\frac{Q^2}{2}$ with Neumann and $-\frac{Q^2}{2}$ with Dirichlet, with again $Q=2$.
    \item A boundary Fermi multiplet contributes $+Q^2$, as a full 2d Weyl fermion.
    \item A left-moving chiral boson of level $K$ contributes $-K$, as the edge mode of $\frac{K}{4\pi}\,a\,da$.
    \item A bulk term $\frac{K}{4\pi}\,a\,da$ ``contributes'' $K$, in the sense that, by anomaly inflow, it needs to match/cancel such an amount of anomaly on the boundary. Also notice a level-$M_{vv}$ $\SU(2)$ Chern--Simons term becomes level-$2M_{vv}$ when restricted to the abelian part.
    \item The $T[\SU(2)]$ theory on an edge between $u$, its $x$-end, and $v$, its $y$-end, does not change the diagonal entries: the contributions of its chiral multiplets $Q$ and $\tilde Q$ to the anomalies of $A_v$ and of its gauge field $a_e$ cancel. It contributes through the Fayet--Iliopoulos coupling of $a_e$ to the Cartan of $\SU(2)_u$, which acts on the topological symmetry with charge $2$ as $x=z_u^2$. The boundary value of $Q$ locks $a_e$ to $-A_v$, up to the backgrounds of $\U(1)_t$ and $\U(1)_R$, and the coupling becomes $\frac{2}{2\pi}A_u\wedge dA_v$. In the form $\frac{1}{4\pi}\sum_{u,v}K_{uv}A_u\wedge dA_v$ of \eqref{eq:CSterms}, these are exactly the off-diagonal entries $K_{uv}=K_{vu}=2=2M_{uv}$ of $K=2M$.
    \item For the adjoint hypermultiplet associated with handles, the contributions cancel: for the Borel boundary condition the two root components of each chiral multiplet have opposite boundary conditions, and for the Neumann boundary condition of \cite{Gukov:2017kmk} $\Phi_i$ is Dirichlet and $\tilde\Phi_i$ Neumann. The two root components of the multiplier $X_e$ also have opposite boundary conditions.
\end{itemize}

Therefore, for the Neumann boundary condition of \cite{Gukov:2017kmk}, there is no need (or room) for the additional boundary Fermi multiplet from the anomaly perspective. On the other hand, for the Borel boundary condition, we have to keep it to have the gauge anomaly canceled.

\paragraph{Mixed anomaly.} The contributions to the mixed gauge--$\U(1)_t$ anomaly of various ingredients of $T[M_3]$ are listed in the columns ``mixed anomaly'' of Table~\ref{tab:anomaly}. We used the following facts when deriving the values of various entries:
\begin{itemize}
    \item A chiral multiplet of gauge charge $Q$ and $\U(1)_t$ charge $Q_t$ contributes $-\frac{QQ_t}{2}$ with a Neumann and $+\frac{QQ_t}{2}$ with a Dirichlet boundary condition. The vector multiplet, $\Gamma$ and $\tilde\Phi_i$ are neutral under $\U(1)_t$.
    \item For the boundary condition of Borel-type, $\phi_+$ and $\phi_-$ have opposite boundary conditions, and their contributions add rather than cancel. On the other hand, for the Neumann boundary condition they cancel.
    \item The root components of $X_e$ and $\Phi_i$ have $\U(1)_t$ charge $-1$. For the Borel boundary condition each of them contributes $+1$, while for the Neumann boundary condition $\Phi_{i,+}$ and $\Phi_{i,-}$ are both Dirichlet, and their contributions cancel.
    \item For the $S$-duality wall between $u$ (the $x$-end) and $v$ (the $y$-end), the boundary conditions of $Q$ and $\tilde Q$ induce an effective boundary level-$1$ mixed Chern--Simons term, which shifts $x$ to $x/t$ in \eqref{eq:edgehalf}. As the boundary value of $Q$ locks $a_e$ to $-A_v-\frac12A_t$, up to the background of $\U(1)_R$, this level contributes $-1$ at $v$, while the Fayet--Iliopoulos coupling contributes $+1$ at $u$ for the mixed anomaly.
    \item Thus all bulk fields with their boundary conditions contribute $\tilde d_v$ at each vertex, the coefficient $\tilde d_v/2$ of the mixed term in \eqref{eq:CSterms} in its normalization, and the boundary chiral bosons cancel it through their $\U(1)_t$ charges, which produce the $t$-dependence of the theta function.
\end{itemize}

Now we have explained in some detail the description for the $T[M_3]$ and its boundary condition, justifying why its half index produces the refined integral \eqref{eq:refinedint} and its higher-genus generalization. We believe the analysis above solves a mystery in the construction of $\hat Z$---how the non-abelian gauge fields of $T[M_3]$ in the bulk can couple to the abelian WZW model on the boundary.\footnote{Notice that a case where such a coupling is consistent with the Neumann boundary condition for bulk gauge field is when $M_3=S^3$, for which the boundary $\U(1)_2$ WZW model actually has an $\SU(2)$ symmetry.} 

We will later add another physical ingredient---line operators, but we will relegate their analysis to Appendix~\ref{app:wilsonUV} as we will only need it at a later point. For the rest of this section on physics, we will instead return to the simplest examples of lens spaces and see the effect of the two boundary conditions.

\subsection{\texorpdfstring{$S^3$}{S\textthreesuperior} and lens spaces}

For lens spaces $L(p,1)$, the theory $T[M_3]$ is an $\cN=2$ Chern--Simons theory with an adjoint chiral multiplet, which carries the $\U(1)_t$ flavor symmetry (see e.g.~\cite{Gukov:2015sna,Pei:2015jsa,Gukov:2016lki} for some studies of it in the 3d--3d setting).

It turns out that the prediction from the Higgs-bundle side with a Dirichlet boundary condition for the gauge field corresponds to having Neumann boundary conditions for the vector and adjoint chiral multiplets from the $T[M_3]$ perspective, which for the three-sphere ($p=1$) leads to the half index
\begin{equation}\label{eq:S3Neumann}
\frac{1}{2}\,\frac{(q;q)_\infty}{(qt;q)_\infty}\oint_{|z|=1}\frac{dz}{2\pi iz}\,\Delta(z)\,\frac{\Theta(z)}{(q;q)_\infty}=\frac{1}{(q^2t^2;q)_\infty}\,,\qquad\Theta(z)=\sum_{\ell\in2\bZ}q^{\frac{\ell^2}{4}}z^\ell\,.
\end{equation}
Here $\frac12$ is the Weyl factor of the gauge group, $(q;q)_\infty$ and $1/(qt;q)_\infty$ are the contributions of the Cartan components of the vector and adjoint chiral multiplets, and $\Theta(z)/(q;q)_\infty$ is that of the boundary degrees of freedom, with the theta function not refined by $t$. This half index is exactly the prediction \eqref{eq:S3product}.

On the other hand, the Borel boundary condition gives
\begin{equation}\label{eq:S3}
\hat Z(S^3;q,t)=q^{\frac12}\;\frac{(q^{-1}t^{-2};q)_\infty}{(t^{-1};q)_\infty}
=-\,q^{-\frac12}\,t^{-3}\;\frac{\theta(t^2;q)}{\theta(t;q)}\;\frac{(qt;q)_\infty}{(q^2t^2;q)_\infty}\,.
\end{equation}
The last factor contains the prediction $1/(q^2t^2;q)_\infty$ from the geometry of Higgs bundles, but there are some additional pieces. The factor $(qt;q)_\infty$ cancels the contribution $1/(qt;q)_\infty$ of the Cartan component of the adjoint chiral multiplet in \eqref{eq:S3Neumann}, and the ratio of theta functions, which is a monomial when $t=q^\beta$ with $\beta$ a non-negative integer, is the difference between the two boundary conditions. 

What happens for the lens spaces $L(p,1)$, given by a single vertex of weight $-p$, is quite similar. Their labels are $a\in2\bZ/2p\bZ$, and \eqref{eq:refinedint} gives
\begin{equation}\label{eq:lens}
\begin{aligned}
\hat Z_a\big(L(p,1);q,t\big)&=q^{\frac{p-3}{4}}\sum_{n\ge0:\;2-2n\equiv a\;(2p)}r_n(q,t)\;t^{-\frac{2n}{p}}\,q^{\frac{(n-1)^2}{p}}\,,\\
\sum_{n\ge0}r_n(q,t)\,w^n&=(1-w)\,\frac{(w/t;q)_\infty}{(qtw;q)_\infty}\,.
\end{aligned}
\end{equation}
This differs from the refinement studied in \cite[Sec.~3]{Gukov:2022gei} exactly because of the boundary condition.

In this previous work, the refinements---which we refer to here as ``Neumann blocks''---are obtained from the Laurent expansion of the \emph{full} Macdonald weight $\Delta$ instead of the one-sided version $\Phi$ leading to the ``Borel blocks'' in \eqref{eq:lens} that we use.

When $\beta$ is a non-negative integer, each Borel block \eqref{eq:lens} is, up to a monomial, one of the Neumann blocks (of which there are only $\lfloor p/2\rfloor+1$, since they are invariant under $a\mapsto-a$). However, for generic $t$, the two families differ---while the Neumann boundary condition always gives a series in non-negative integer powers of $t$, the Borel blocks contain fractional powers of $t$ unbounded from below.

Still, for every $p$ the Borel blocks are linear combinations of the Neumann blocks. We also observe that the relation between the two families persists for more general lens spaces. For example, on $M_3=L(3,2)=[-2,-2]$, the Neumann block is a linear combination of the Borel blocks whose coefficients are again certain combinations of theta functions \cite{AInote}.

Therefore, the two families of refined blocks should perhaps be viewed as two choices of basis in the ``space of refined invariants'' given by two boundary conditions for the same bulk theory. While the Neumann blocks enjoy a more natural connection with the geometry of affine Grassmannians, it is the Borel-type boundary condition that gives a plumbing calculus. 

We will revisit the geometric interpretation of the Borel boundary condition in terms of affine Grassmannians at a later point in Section~\ref{sec:higgs}, but before that we will first study various properties of the refined invariant itself.

\section{The refined invariant}\label{sec:refined}
We will now study mathematical aspects of the proposed invariant, starting by first rewriting the integral as a power series in $q$ and $t$.

\subsection{Integrality} \label{sec:series}

Let $w_v=z_v^2$. Taking the constant term in \eqref{eq:refinedint}, one obtains the explicit series
\begin{equation}\label{eq:refined}
\hat Z_a(M_3;q,t)=q^{\frac{2-\gamma}{4}}\sum_{m\in\bZ^s_{\ge0}:\;[m]=a}c_m(q,t)\;(qt)^{-(\tilde d,\,M^{-1}m)}\;q^{-(m,\,M^{-1}m)}\,,
\end{equation}
where $[m]$ is the class of $-\tilde d-2m$ in $(2\bZ^s+d)/2M\bZ^s$
and the coefficients $c_m$ are defined by the expansion involving $\tilde K$,
\begin{equation}\label{eq:cm}
\sum_{m}c_m(q,t)\prod_v w_v^{m_v}=\prod_{v}(1-w_v)\,R(w_v)^{1-d_v}\prod_{(u,v)}\tilde K(w_u,w_v)\,,\qquad R(w)=\frac{(w/t;q)_\infty}{(qtw;q)_\infty}\,.
\end{equation}
The number $\gamma$ in the prefactor is $\gamma=K^2+s$, where $K$ is the canonical class of the plumbed 4-manifold bounded by $M_3$---the rational linear combination of the classes $E_v$ of the spheres determined by the adjunction relations $K\cdot E_v=-a_v-2$ for all $v$. Explicitly,
\begin{equation}\label{eq:gamma}
\gamma=3s+\sum_va_v+2+\big(\tilde d,\,M^{-1}\tilde d\big)\,.
\end{equation}
In particular, it does not depend on the plumbing tree chosen for $M_3$.
Theorem~\ref{thm:integral} then follows from \eqref{eq:refined}, as the coefficients of $R^{\pm1}$ and of $\tilde K$ in $w$ are in $\bZ[t,t^{-1}][[q]]$, hence so are the $c_m$. Here we used the fact that the exponents of $q$ and $t$ are constant modulo $1$ on a label, and the exponent of $q$ grows quadratically in $m$, so that finitely many $m$ contribute to each power of $q$.

In terms of Macdonald's parameter $\mathsf t=qt$, the integral \eqref{eq:refinedint} takes the following noticeably simpler form
\begin{equation}\label{eq:sanst}
\begin{aligned}
\hat Z_a(M_3;q,t)=q^{\frac{2-\gamma}{4}}\oint_{0}\prod_v\frac{dw_v}{2\pi iw_v}\,&(w_v-1)^{2-d_v}\,\Phi(z_v)^{1-d_v}\prod_{(u,v)}\tilde K(w_u,w_v)\\
&\times\sum_{m\in M\bZ^s+(a+\tilde d)/2}q^{-(m,M^{-1}m)}\,\mathsf t^{(\tilde d,\,M^{-1}m)}\prod_vw_v^{m_v}\,,
\end{aligned}
\end{equation}
after completing the square in the theta function. Here we also used a bijection from the set of labels $(2\bZ^s+d)/2M\bZ^s$ to $\bZ^s/M\bZ^s\cong H_1(M_3;\bZ)$ given by $a\mapsto(a+\tilde d)/2$.

\subsubsection*{The leading term}

For integral homology spheres, there is only one series, which we denote as $\hat Z$ without a subscript, and for many of them, we can also control the leading term in the series:
\begin{proposition}\label{prop:lowest}
Let $M_3$ be an integral homology sphere given by a negative-definite plumbing tree that either has all weights $\le-2$, or is star-shaped with $n\ge3$ legs whose weights are $\le-2$ (as for any Seifert integral homology sphere). Then the term $m=0$ is the unique term of lowest order in \eqref{eq:refined}, and
\begin{equation}\label{eq:reduced}
\hat Z(M_3;q,t)=q^{\frac{2-\gamma}{4}}\,S_{M_3}(q,t)\,,\qquad S_{M_3}(q,t)\in1+q\,\bZ[t,t^{-1}][[q]]\,.
\end{equation}
\end{proposition}
\Proof[Sketch of proof] With $C=-M$, the exponent of $q$ of the term $m$ in \eqref{eq:refined} is $f(m)=(m,C^{-1}m)+(\tilde d,C^{-1}m)$ up to the common prefactor. Since $C^{-1}$ is integral with positive entries, $f(m)-f(m-e_v)\ge f(e_v)$ whenever $m_v\ge1$, so it suffices to show $f(e_v)\ge1$ for every vertex $v$. For all weights $\le-2$ this follows from $C(1,\ldots,1)=b-d$ with $b_v=-a_v$; for a star it follows from explicit formulae for $C^{-1}$ in terms of the continued fractions of the legs and from $\sum_{j\ne i}1/\alpha_j<n-2$ for the pairwise coprime orders $\alpha_j$ of the exceptional fibers. Finally, $c_0=1+O(q)$, since every factor of \eqref{eq:cm} has constant term $1+O(q)$ in $w$. $\square$

The hypothesis concerns vertices of weight $-1$, which in a minimal plumbing are vertices of degree at least three. If a vertex of weight $-1$ has degree at most two, the term $m=0$ need not be of lowest order---for $S^3=[-1]$, \eqref{eq:S3} starts with $-q^{-1/2}t^{-2}(1+t^{-1})$, which is not a unit. For rational homology spheres a block has a unit leading coefficient only for special labels, while for $L(p,1)$ these are $a\equiv\pm2$ modulo $2p$ in the labeling of \eqref{eq:lens}, and there are none for $p\le2$.

\subsection{Edge factor and Harish-Chandra series}

As we have observed, the refined vertex factor $\Phi$ is a one-sided version of the Macdonald measure, and one might wonder what the interpretation of the edge factor $\tilde K$ is in the Macdonald theory. It turns out that it is a ``two-sided'' (i.e.~bispectral) eigenfunction of the Macdonald difference operator, as we explain below.

Let
\begin{equation}\label{eq:Macop}
D=\frac{1-\mathsf t\,w}{1-w}\,T_{q,w}+\mathsf t\,\frac{1-\mathsf t^{-1}w}{1-w}\,T_{q,w}^{-1}\,,\qquad (T_{q,w}f)(w)=f(qw)\,,
\end{equation}
be the Macdonald operator of type $A_1$ with parameters $(q,\mathsf t)$ in the variable $w=x_1/x_2$, whose eigenvalue on the Macdonald polynomial $P_\lambda$ is $q^{\lambda/2}\mathsf t+q^{-\lambda/2}$ \cite[Chapter~VI]{Macdonald:book}. Besides the polynomials, it has eigenfunctions of the form $w^\mu$ times a power series in $w$, the (basic) Harish-Chandra series \cite{vanMeerStokman:2010,Stokman:2014}. The function $\tilde K$ of \eqref{eq:kernel} is, up to the factor $R$ of \eqref{eq:cm}, such a series---for every $\mu$,
\begin{equation}\label{eq:HC}
D\Big(w_2^{\mu}\,\frac{\tilde K(w_1,w_2)}{R(w_2)}\Big)=\big(q^{\mu}+\mathsf t\,q^{-\mu}\big)\,w_2^{\mu}\,\frac{\tilde K(w_1,w_2)}{R(w_2)}\,,\qquad w_1=\mathsf t^{-1}q^{2\mu}\,,
\end{equation}
with $D$ acting on $w=w_2$, and it is the one that is a power series in both variables. Written out, \eqref{eq:HC} says
\begin{equation}\label{eq:Keq}
\frac{1-w_2/t}{1-w_2}\;w_1\,\tilde K(w_1,qw_2)+\frac{1-tw_2}{1-w_2}\;\tilde K(w_1,w_2/q)=(1+w_1)\,\tilde K(w_1,w_2)\,,
\end{equation}
and the same equation holds with the two arguments exchanged, which is why we refer to it as ``two-sided.''

Note that $\tilde K$ is symmetric, at $t=1$ it equals $1$, and for $t=q^\beta$ with $\beta\in\bZ_{\ge0}$ it is a polynomial of degree $\beta$ in each variable, known as the Baker--Akhiezer function of the Macdonald operator \cite{Chalykh:2002}. Its first argument can also be summed: $\tilde K(x,y)=\tilde K(0,y)\,F_{y/t}(x)$ with
\begin{equation}\label{eq:F}
\tilde K(0,y)=\frac{(qy;q)_\infty}{(qty;q)_\infty}\,,\qquad F_A(x)=\sum_{n\ge0}\frac{(1/t;q)_n\,(A;q)_n}{(q;q)_n\,(qtA;q)_n}\,(qtx)^n\,,
\end{equation}
which is related to \eqref{eq:kernel} by Heine's transformation.

Products of two such series at the same argument are again combinations of such series, by the following linearization formula.
\begin{proposition}\label{prop:product}
With $C=qt^2AB$,
\begin{equation}\label{eq:product}
\frac{F_A(x)\,F_B(x)}{R(x)}=\sum_{k\ge0}c'_k\,x^k\,F_{Cq^{2k}}(x)\,,\qquad
c'_k=t^{-k}\,\frac{(qt;q)_k\,(qt^2A;q)_k\,(qt^2B;q)_k\,(Cq^k;q)_k}{(q;q)_k\,(qtA;q)_k\,(qtB;q)_k\,(Ctq^k;q)_k}\,.
\end{equation}
\end{proposition}
It is a continuation to non-integer degree of Rogers' linearization of the $q$-ultraspherical polynomials, and it follows from Heine's transformation, the terminating ${}_6\phi_5$ sum, Bailey's lemma and Sears' transformation \cite{AInote}. It is used in the proofs of Lemma~\ref{lem:edge} and of Theorem~\ref{thm:bailey}.

\subsection{Topological invariance}\label{sec:invariance}

We now prove that the refined $\hat Z$ is a 3-manifold invariant. 

\subsubsection{Two local identities}

Theorem~\ref{thm:invariance} concerns the two moves of Neumann's calculus \cite{Neumann} that relate negative-definite plumbing trees of the same oriented 3-manifold:
\begin{itemize}
\item[(L)] a new leaf of weight $-1$ is attached to a vertex $v$, and $a_v$ is lowered by one,
\begin{center}
\begin{tikzpicture}[pv/.style={circle,fill,inner sep=1.6pt},font=\small]
\draw[dashed] (-0.8,0)--(0,0);
\node[pv,label=above:{$a_v$},label=below:{$v$}] at (0,0) {};
\node at (0.9,0) {$\longleftrightarrow$};
\draw[dashed] (1.8,0)--(2.6,0);
\node[pv,label=above:{$a_v-1$},label=below:{$v$}] (v) at (2.6,0) {};
\node[pv,label=above:{$-1$},label=below:{$u$}] (u) at (3.9,0) {};
\draw (v)--(u);
\end{tikzpicture}
\end{center}
\item[(E)] an edge between $v$ and $w$ is subdivided by a new vertex of weight $-1$, and $a_v$ and $a_w$ are lowered by one,
\begin{center}
\begin{tikzpicture}[pv/.style={circle,fill,inner sep=1.6pt},font=\small]
\draw[dashed] (-0.8,0)--(0,0) (1.3,0)--(2.1,0);
\node[pv,label=above:{$a_v$},label=below:{$v$}] (v1) at (0,0) {};
\node[pv,label=above:{$a_w$},label=below:{$w$}] (w1) at (1.3,0) {};
\draw (v1)--(w1);
\node at (2.7,0) {$\longleftrightarrow$};
\draw[dashed] (3.3,0)--(4.1,0) (6.7,0)--(7.5,0);
\node[pv,label=above:{$a_v-1$},label=below:{$v$}] (v2) at (4.1,0) {};
\node[pv,label=above:{$-1$},label=below:{$u$}] (u2) at (5.4,0) {};
\node[pv,label=above:{$a_w-1$},label=below:{$w$}] (w2) at (6.7,0) {};
\draw (v2)--(u2)--(w2);
\end{tikzpicture}
\end{center}
\end{itemize}
and their inverses.

The proof reduces each move to an identity of power series in one or two variables, in which the new vertex has been summed over. Here $[X^n]$ denotes the coefficient of $X^n$.

\begin{lemma}[leaf identity]\label{lem:leaf}
\begin{equation}\label{eq:leaf}
\sum_{n\ge0}q^{n(n-1)}\Big(\frac wt\Big)^{n}\,\big[X^n\big]\Big((1-X)\,\tilde K(X,w)\Big)=R(w)\,.
\end{equation}
\end{lemma}

\begin{lemma}[edge identity]\label{lem:edge}
With $\rho(Y)=(1-Y)/R(Y)$,
\begin{equation}\label{eq:edge}
\sum_{m\ge0}q^{m^2}(AB)^m\,\big[Y^m\big]\Big(\tilde K(A,Y)\,\rho(Y)\,\tilde K(Y,B)\Big)=\tilde K(A,B)\,.
\end{equation}
\end{lemma}

Both are identities of formal power series with coefficients in $\bQ(q,t)$, and they also hold as identities of meromorphic functions for $|q|<1$.

\Proof[Proof of Lemma~\ref{lem:leaf}] By \eqref{eq:F} and the $q$-binomial theorem, summing over one of the two indices, \eqref{eq:leaf} becomes, with $x=w/t$,
\begin{equation}\label{eq:rogers}
\sum_{j\ge0}\frac{(x;q)_j\,(1-xq^{2j})\,(1/t;q)_j}{(q;q)_j\,(qtx;q)_j}\;q^{j^2}(tx)^j=\frac{(x;q)_\infty}{(qtx;q)_\infty}\,,
\end{equation}
which is the limit $c,d\to\infty$ of Rogers' nonterminating ${}_6\phi_5$ summation \cite[(II.20)]{GasperRahman} at $a=x$, $b=1/t$. $\square$

\Proof[Proof of Lemma~\ref{lem:edge}] By the product formula \eqref{eq:product} with $(A,B)\to(A/t,B/t)$,
\begin{equation}
\tilde K(A,Y)\,\rho(Y)\,\tilde K(Y,B)=\tilde K(0,A)\,\tilde K(0,B)\,(1-Y)\sum_{k\ge0}c''_k\,Y^kF_{q^{2k+1}AB}(Y)\,,
\end{equation}
with
\begin{equation}
c''_k=t^{-k}\,\frac{(qt;q)_k\,(qtA;q)_k\,(qtB;q)_k\,(q^{k+1}AB;q)_k}{(q;q)_k\,(qA;q)_k\,(qB;q)_k\,(q^{k+1}tAB;q)_k}\,.
\end{equation}
The transform
\begin{equation}
f\;\mapsto\;\sum_{m\ge0}q^{m^2}(AB)^m\,[Y^m]f
\end{equation}
of each term is computed by \eqref{eq:rogers}: it is $q^{k^2}(AB)^k\,(a;q)_\infty/(qta;q)_\infty$ with $a=q^{2k+1}AB$. The resulting sum over $k$ is $(1-\alpha)$ times a very-well-poised ${}_8W_7$ series with $\alpha=qtAB$ and parameters $qtB,qt,qtA$, in the limit in which its two remaining parameters tend to infinity, and Watson's transformation \cite[(2.5.1)]{GasperRahman}, continued to this limit, followed by Jackson's transformation \cite[(1.5.4)]{GasperRahman}, turns it into the right-hand side of \eqref{eq:kernel} with $(x,y)=(A,B)$, multiplied by $\tilde K(0,A)\tilde K(0,B)$. $\square$

\subsubsection{Proof of Theorem~\ref{thm:invariance}}

Let $\Gamma'$ be obtained from $\Gamma$ by the move (L) at $v$, with new leaf $u$, and write $m'=(m,n)$ for the summation variables of $\Gamma'$, with $n=m_u$. A short computation with the block form of the linking matrix of $\Gamma'$ gives
\begin{equation}
\begin{aligned}
-(m',M'^{-1}m')&=-(m+ne_v,\,M^{-1}(m+ne_v))+n^2\,,\\
-(\tilde d',M'^{-1}m')&=-(\tilde d,\,M^{-1}(m+ne_v))-n\,,
\end{aligned}
\end{equation}
where $\tilde d'$ is the vector $\tilde d$ of $\Gamma'$, and $\gamma(\Gamma')=\gamma(\Gamma)$. So the term of $\Gamma'$ at $(m,n)$ in \eqref{eq:refined} is the term of $\Gamma$ at $m+ne_v$, with $c_{m+ne_v}$ replaced by $q^{n(n-1)}t^{-n}c'_{(m,n)}$, and the labels correspond. In the generating function \eqref{eq:cm} of $\Gamma'$ the new leaf contributes $(1-X)\tilde K(X,w_v)$ with $X=w_u$, and $v$ has degree $d_v+1$. Summing over $n$ therefore replaces these factors by the left-hand side of \eqref{eq:leaf}, which by Lemma~\ref{lem:leaf} multiplies $R(w_v)^{-d_v}$ by $R(w_v)$ and gives back the vertex factor of $\Gamma$. For the move (E) on the edge $(v,w)$ the same computation holds with $e_v$ replaced by $e_v+e_w$ and without the term $-n$. The new vertex contributes $\tilde K(w_v,Y)\rho(Y)\tilde K(Y,w_w)$ in place of $\tilde K(w_v,w_w)$, and Lemma~\ref{lem:edge} applies. Hence the blocks of $\Gamma$ and $\Gamma'$ agree, with no additional factor. The convergence of \eqref{eq:refined}, absolutely and locally uniformly for $|q|<1$ and $t\in\bC^*$, follows from the growth of the coefficients $c_m$ and the positivity of $-M^{-1}$, and makes the identities hold for holomorphic functions. $\square$

There is one caveat concerning the labels in Theorem~\ref{thm:invariance}. To identify $(2\bZ^s+d)/2M\bZ^s$ with the set of Spin$^c$ structures of $M_3$ one has to orient the spheres of the plumbing, and reversing all orientations, which changes neither the tree nor $M_3$, replaces $a$ by $-a$. In \eqref{eq:refinedint} it exchanges the expansion at $z_v\to0$ with the one at $z_v\to\infty$. For the unrefined invariant \eqref{eq:GPPV} this is immaterial, since $\hat Z_a(M_3;q)=\hat Z_{-a}(M_3;q)$, but $\hat Z_a(M_3;q,t)\neq\hat Z_{-a}(M_3;q,t)$ in general, already for $L(3,1)$. The refined invariant is therefore a function on the set of Spin$^c$ structures only up to an overall conjugation. Equivalently, for each Spin$^c$ structure, there are two such functions, one for each of the two expansions, exchanged by conjugation. Self-conjugate labels, which correspond to spin structures, are not affected by this subtlety.

\subsection{Distinguishing manifolds}\label{sec:pairsection}

We denote a Seifert manifold with Seifert invariants $(\alpha_i,\omega_i)$ as $M(e_0;(\alpha_1,\omega_1),\ldots)$. A plumbing graph for it is the star with central weight $e_0$ and legs given by the continued fractions of $\alpha_i/\omega_i$. 

We will primarily consider Seifert manifolds with three exceptional fibers, for which the sum over the labels depends (with $q$ replaced by $q^{|H_1|}$ and up to a power of $q$) only on the splice diagram \cite{Gukov:2023srx,AInote}. The manifolds $A$ and $B$ of \eqref{eq:pair} and \eqref{eq:pairB} both have $e=-1/7$ and $\gamma=48/7$, and $H_1=(\bZ/7)^2$ with isomorphic linking forms. They are not homeomorphic, even up to reversing the orientation. One way to see this is to notice that the base orbifold $S^2(7,7,7)$ is hyperbolic, so the Seifert fibration is unique, and the Seifert invariants $\omega_i/\alpha_i$ modulo $1$ differ between the two manifolds.
\begin{proposition}\label{prop:pair}
The 49 series $\hat Z_a(A;q)$ and the 49 series $\hat Z_a(B;q)$ coincide as multisets, to all orders. The same is true when the terms are weighted as in the two-variable series of \cite{Akhmechet:2021drb} and \cite{Ri:2022bxf}.
\end{proposition}
This follows from an exact computation: the label of a term depends on the exponent at the central vertex only through its parity, and the exponents of $q$ are polynomials in it with the same coefficients for $A$ and $B$. However, their refinements differ:\footnote{In fact, $\hat Z_a(q)$ with their labels can distinguish $A$ and $B$ in the sense that, even though the sets of $\hat Z$ are isomorphic for $A$ and $B$, no affine isomorphism of the $H_1$-torsors $\mathrm{Spin}^c(A)\to\mathrm{Spin}^c(B)$ matches them. On the other hand, the refinement distinguishes the two manifolds directly without keeping track of the labels. This is not an isolated instance, with many similar cases documented in \cite{AInote}.}
\begin{proposition}
 The blocks $\hat Z_0$ of the spin structures are given by \eqref{eq:pairZ0}, and the sums over all labels are
\begin{equation}\label{eq:pairseries}
\begin{aligned}
\sum_a\hat Z_a(A;q,t)=q^{-\frac{17}{14}}\Big(&1-q^{\frac57}\big(t^{-\frac27}{\color{blue}{}+1+t^{\frac17}}\big)+q^{\frac{12}7}\big({\color{blue}t^{-\frac17}-1}+t^{\frac57}{\color{blue}{}+t+t^{\frac87}}\big)\\
&{\color{blue}{}+q^{\frac{13}7}(1-t)}+q^{\frac{17}7}\big(t^{-\frac47}-t^{\frac37}\big)+\ldots\Big)\,,\\
\sum_a\hat Z_a(B;q,t)=q^{-\frac{17}{14}}\Big(&1-q^{\frac57}\big(t^{-\frac27}{\color{red}{}+t^{-\frac17}+t^{\frac27}}\big)+q^{\frac{12}7}\big({\color{red}t^{-\frac37}-t^{-\frac27}-t^{-\frac17}+1+t^{\frac17}-t^{\frac27}}\\
&+t^{\frac57}{\color{red}{}+t^{\frac67}+t^{\frac97}}\big){\color{red}{}+q^{\frac{15}7}\big(t^{-\frac27}-t^{\frac57}\big)}+q^{\frac{17}7}\big(t^{-\frac47}-t^{\frac37}\big)+\ldots\Big)\,.
\end{aligned}
\end{equation}
\end{proposition}
\noindent The two series above are two different refinements (different terms indicated by blue vs red) of the $t=1$ limit
\begin{equation}\label{eq:pairt1}
\sum_a\hat Z_a(A;q,1)=\sum_a\hat Z_a(B;q,1)=q^{-\frac{17}{14}}\big(1-3q^{\frac57}+3q^{\frac{12}7}-q^{3}+\ldots\big)\,.
\end{equation}

\subsection{Roots of unity at \texorpdfstring{$t=1$}{t=1}}\label{sec:roots}

For a tree with at most one vertex of degree at least three (e.g.~Seifert manifolds), the two chambers of that vertex are exchanged by $\ell\mapsto-\ell$, and $\hat Z_a(M_3;q)$ becomes the average of $\hat Z_a(M_3;q,1)$ and $\hat Z_{-a}(M_3;q,1)$. 

Still, the two need not be equal---for example, on the star
\begin{equation}\label{eq:star2223}
\begin{tikzpicture}[baseline=-0.6ex,scale=1.1,pv/.style={circle,fill,inner sep=1.6pt}]
\node[pv,label=above:{$-2$}] (c) at (0,0) {};
\node[pv,label=above:{$-2$}] (a) at (-1,0) {};
\node[pv,label=above:{$-3$}] (b) at (1,0) {};
\node[pv,label=right:{$-2$}] (d) at (0,-0.8) {};
\draw (a)--(c)--(b) (c)--(d);
\end{tikzpicture}\,,
\end{equation}
for two of the three pairs of conjugate labels, we have
\begin{equation}\label{eq:conjeta}
\hat Z_a(M_3;q,1)-\hat Z_{-a}(M_3;q,1)=\pm q^{-\frac38}\,(q;q)_\infty=\pm q^{-\frac5{12}}\,\eta(\tau)\,.
\end{equation}
Self-conjugate labels (e.g.~that of integral homology spheres) are not affected---for them the refined $\hat Z$ specializes directly to the unrefined one at $t=1$.

When the plumbing tree has several vertices of degree at least three, the refined integral \eqref{eq:refinedint} at $t=1$ is one of the chambers that are averaged in the original integral \eqref{eq:GPPV}. While it differs from $\hat Z(M_3;q)$ as a $q$-series, the difference disappears at roots of unity:
\begin{theorem}\label{thm:radial}
Let $M_3$ be an integral homology sphere given by a negative-definite plumbing tree. Then for every root of unity $\zeta$ there is a constant $c>0$ such that
\begin{equation}\label{eq:radialt1}
\hat Z\big(M_3;\zeta e^{-\epsilon},1\big)-\hat Z\big(M_3;\zeta e^{-\epsilon}\big)=O\big(e^{-c/\epsilon}\big)\qquad\text{as }\epsilon\to0^+\,.
\end{equation}
In particular, if one of the two series has a radial limit or an asymptotic expansion in $\epsilon$ at $\zeta$, then so does the other, and they agree.
\end{theorem}
\noindent See \cite{AInote} for the detailed proof.

The two chambers can be quite different as $q$-series. For the integral homology sphere with plumbing tree
\begin{equation}\label{eq:T6a}
\begin{tikzpicture}[baseline=-0.6ex,scale=1.1,pv/.style={circle,fill,inner sep=1.6pt}]
\node[pv,label=above:{$-3$}] (a) at (0,0) {};
\node[pv,label=above:{$-1$}] (b) at (1,0) {};
\node[pv,label=left:{$-3$}] (c) at (-0.8,0.5) {};
\node[pv,label=left:{$-2$}] (d) at (-0.8,-0.5) {};
\node[pv,label=right:{$-5$}] (e) at (1.8,0.5) {};
\node[pv,label=right:{$-3$}] (f) at (1.8,-0.5) {};
\draw (c)--(a)--(d) (a)--(b) (e)--(b)--(f);
\end{tikzpicture}\,,
\end{equation}
the series \eqref{eq:refinedint} at $t=1$ is
\begin{equation}
q^{\frac{29}2}-q^{\frac{71}2}-q^{\frac{87}2}-q^{\frac{99}2}-q^{\frac{143}2}+q^{\frac{153}2}+q^{\frac{169}2}+q^{\frac{193}2}+q^{\frac{211}2}+\ldots\,,
\end{equation}
whereas the other chamber, in which the vertex of weight $-1$ is expanded at $z\to\infty$, gives
\begin{equation}
3q^{\frac12}+3q^{\frac32}-q^{\frac52}+2q^{\frac72}+q^{\frac92}-2q^{\frac{13}2}-4q^{\frac{15}2}+2q^{\frac{17}2}-2q^{\frac{19}2}-\ldots\,.
\end{equation}
Nevertheless, at $q=e^{2\pi i/3}e^{-\epsilon}$ the two chambers differ by $3.3$, $2\cdot10^{-3}$ and $5\cdot10^{-18}$ for $\epsilon=1/80$, $1/320$ and $1/1280$.

For trees with two adjacent vertices of degree three the radial limits of $\hat Z(M_3;q)$ are the WRT invariants \cite{Mori:2021ost}, so that the one-chamber series at $t=1$ is a second $q$-series with the same radial limits as $\hat Z$.

\subsection{Refined Chern--Simons theory}\label{sec:rcs}

One reason to be interested in the radial limit is that one important feature of the original $\hat Z$ invariant is its connection to the WRT invariant under this limit \cite{GukovMarinoPutrov:2016,Gukov:2017kmk}, which makes $\hat Z$ the intermediate step for the categorification of the WRT invariant. 

This relation was proved for Seifert integral homology spheres \cite{Andersen:2018khh} and for negative-definite plumbed manifolds \cite{Mori:2021ost,Murakami:2022wrt,Murakami:2023proof}, extended to indefinite plumbings \cite{Murakami:2022bhn} and to knots in Seifert manifolds \cite{FujiIwakiMurakamiTerashima:2021}, and studied from the points of view of quantum modular forms and non-semisimple TQFTs \cite{Hikami:2005,Cheng:2018vpl,Costantino:2021yfd}. 

For the refined version, a good test is whether it can reproduce refined Chern--Simons theory in a similar limit.

\subsubsection{Evidence for Conjecture~\ref{conj:radial}}

Our observation regarding this limit is Conjecture~\ref{conj:radial}, which more precisely states that, as $q\to e^{2\pi i/(k+2b)}$ radially with $t=q^{b-1}$,
\begin{equation}\label{eq:radialphase}
\frac{\hat Z(M_3;q,t)}{\hat Z(S^3;q,t)}\;\longrightarrow\;\exp\Big(-\frac{2\pi i\,(b-1)\gamma\,(k-2)}{8(k+2b)}\Big)\,\frac{Z^{\rm rCS}_k(M_3;b)}{Z^{\rm rCS}_k(S^3;b)}\,,
\end{equation}
where $\gamma=\gamma(M_3)$ is the invariant \eqref{eq:gamma}. 

Notice that the denominators cannot be dropped, since, at non-integer $b$, the numerator and the denominator on the left can both tend to 0 when approaching a root of unity. The factor on the right contains the $k$-independent part $e^{-2\pi i(b-1)\gamma/8}$. This factor is invisible at integer $b$ because $\gamma/8$ is an integer for integral homology spheres, which is also related to the lowest power of $q$ in $\hat Z(M_3;q)$ \cite{HNS}. 

The conjecture was tested numerically for $\Sigma(2,3,7)$ at $b\in\{1/3,2/3,4/3,5/3,1/5,2/5\}$, with agreement of the modulus to about $10^{-3}$ and of the phase to a few times $10^{-4}$, and then on 20 Brieskorn spheres with plumbing graphs of up to 15 vertices with numerical extrapolations of the radial limits.

\subsubsection{Integer \texorpdfstring{$b$}{b}}

For integer $b$ the closed formulae (cf.~Section~\ref{sec:closed}) allow exact statements for certain Brieskorn spheres. At $t=q$ the sum \eqref{eq:S237} is a combination of three sums of the type that occurs at $t=1$,
\begin{equation}
\begin{aligned}
S_{\Sigma(2,3,7)}(q,q)&=\frac{(1+q)H_0-q^2\big(H_{-2}+(1+q^{-1})H_{-1}\big)}{1-q}-2q\,,\\
H_s&=\sum_{m\ge0}(-1)^mq^{\frac{m(m+1)}{2}+sm}\frac{(q;q)_m}{(q;q)_{2m}}\,,
\end{aligned}
\end{equation}
and each of them is turned into a theta-type sum by a classical Bailey pair \cite{LOS}. The radial limit can then be taken in closed form.
\begin{proposition}\label{prop:finite}
For $\zeta=e^{2\pi i/N}$, $N>1$, the radial limit of $S_{\Sigma(2,3,7)}(q,q)$ as $q\to\zeta$ is
\begin{equation}\label{eq:finite}
\cR(\zeta)=-2\zeta+\frac{1}{2(1-\zeta)}\sum_{d=0}^{1}\;\sum_{j=d}^{d+N-1}(-1)^j\,\zeta^{E_d(j)}\big(1-\zeta^{2n_d(j)+1}\big)\,D_{n_d(j)}(\zeta)\,,
\end{equation}
with $n_0(j)=3j$, $n_1(j)=3j-1$, $E_0(j)=(21j^2+j)/2$, $E_1(j)=(21j^2-13j+2)/2$ and $D_n(q)=1+q-q^3-q^{2n+4}-q^{2-2n}$.
\end{proposition}
Comparing with the surgery computation in refined Chern--Simons theory one finds, with $N=k+4$,
\begin{equation}\label{eq:star}
Z^{\rm AS}_k\big(\Sigma(2,3,7);b=2\big)=\frac{-i\,\zeta^{10}\,\cR(\zeta)}{2(1-\zeta^2)(1-\zeta^3)}\,,
\end{equation}
where the left-hand side is computed from the refined $S$ and $T$ in the normalization of \cite{Arthamonov:2015rha}. We verified this numerically for $k=1,\ldots,60$. For $b=3,4,5$ the analogous finite sums agree with refined Chern--Simons theory at all levels tested. 

\subsubsection{Graph manifolds}

For plumbing trees with several vertices of degree at least three, the analogue of Conjecture~\ref{conj:radial} holds in all cases we tested. 

For 14 graph manifolds whose plumbing trees have two adjacent vertices of degree three and which have Heegaard genus two, including the $-1$ surgeries on the cables $C_{2,2pq+1}T(p,q)$ of the torus knots $T(2,3)$, $T(2,5)$ and $T(3,4)$, we compared $\hat Z(M_3;q,t)/\hat Z(S^3;q,t)$ with the genus-two refined Chern--Simons invariants of \cite{Arthamonov:2015rha,Arthamonov:2017oxw}, normalized in the same way, with the same factor as in \eqref{eq:radialphase}. In all 245 cases, with $b\in\{1,2,\frac13,\frac23,\frac15,\frac25,\frac17\}$ and levels up to $3$ or $4$, the radial limits agree. 

It is interesting to observe that, for these manifolds, it is the one-chamber series (from a boundary condition of Borel type), and not an average over chambers (Neumann type), that reproduces refined Chern--Simons theory.

\section{Generalizations}

In this section, we will explore two generalizations of the refined invariant, first by incorporating Wilson lines and then by allowing more general $M_3$.

\subsection{Wilson lines}\label{sec:wilson}

For $\hat Z$, one can incorporate defects along a link $L\subset M_3$ via either codimension-2 or -4 defects. They will either be space-filling or lead to a line operator in $T[M_3]$. We will be interested in the latter kind---``Wilson lines''---engineered by M2-brane-like defects labeled by representations (``spin'' for $G=\SU(2)$ in the present case). To preserve both supersymmetry and the $\U(1)_t$ symmetry, $L$ should be inserted along the Seifert fibers, and, when we generalize to plumbed manifolds, its components should be ``lying over the vertices'' of the plumbing graph.

There turn out to be still different choices for the geometry of the M2-brane, as we need to specify its geometry/behavior in the M-theory bulk, in addition to how it intersects with the stack of M5-branes. Two kinds that are of special interest to us:
\begin{itemize}
    \item A collection of M2-branes with the other end point stretched to infinity (along the direction in $T^*M_3$ ``cotangent'' to $L$).
    From the low-energy gauge theory description, this looks like an ordinary Wilson line, which we refer to as a ``bare Wilson line.''  
    \item Instead of stretching the end point to infinity, we let it end on another M5-brane extending along the conormal bundle of $L$ \cite{Ooguri:1999bv,Aganagic:2011sg}.\footnote{The added M5-brane is space-filling in the $D^2\times_q S^1$ where $T[M_3]$ lives, but, as it is stretched to infinity along the conormal direction in $T^*M_3$, it is non-dynamical with its gauge field representing a background $\U(1)_y$ symmetry under which the dressed Wilson lines are charged.}
    These are what we refer to as ``dressed Wilson lines,'' or simply just as ``Wilson lines'' as they appear to be more interesting.
\end{itemize}

The bare Wilson lines are heavy/non-dynamical objects, but the dressed Wilson lines are dynamical---as the M2-branes can now become light---which, if frozen to their zero modes, reproduce the bare ones.

While the description for the bare Wilson line is to simply insert the corresponding character (e.g.~Schur function for type $A$), 
we demonstrate in Appendix~\ref{app:wilsonUV} that inserting a dressed Wilson line in the representation of spin $\lambda/2$ along the circle fiber over a vertex $v$ is achieved by multiplying the integrand of \eqref{eq:refinedint} by the Macdonald polynomial $P_\lambda(z_v;q,\mathsf t)$ of type $A_1$ with parameters $(q,\mathsf t)$. Notice that we also shift the label $a$ by $\lambda$ at $v$ (see Appendix~\ref{app:wilsonUV}), which is different from the convention of \cite{Gukov:2017kmk} and \cite{Gukov:2022gei}.\footnote{For odd $\lambda$ (e.g.~the fundamental weight) this is necessary, as only boundary modes with odd charges can screen such a Wilson line. In particular, the integrand is otherwise odd in $z_v$ and vanishes. For even $\lambda$, it changes nothing when $M_3$ is an integral homology sphere but in general would relabel the blocks of \cite{Gukov:2017kmk,Gukov:2022gei}.} We denote the resulting invariant with an insertion of such a dressed Wilson line as $\hat Z_a(M_3;W_{\lambda,v})$. 

In $M_3$ the fiber over $v$ is a framed knot $K_v$, and for $M_3=S^3$ its framing is $-(M^{-1})_{vv}$. The identities behind Theorem~\ref{thm:invariance} have colored versions, which allow one to move Wilson lines across the moves. 

One of the simplest cases concerns an end vertex $v$ of a chain representing $S^3$, where $K_v$ is an unknot with framing $f=-(M^{-1})_{vv}$:
\begin{equation}\label{eq:unknot}
\frac{\hat Z(S^3;W_{\lambda,v})}{\hat Z(S^3)}=\Theta_\lambda^{\,f}\,d_\lambda\, .
\end{equation}
Here $d_\lambda$ is the refined quantum dimension and $\Theta_\lambda$ is the eigenvalue of the refined twist
\begin{equation}
    d_\lambda:=\mathsf t^{-\lambda/2}\,\frac{(\mathsf t^2;q)_\lambda}{(\mathsf t;q)_\lambda}=P_\lambda(\mathsf t^{1/2})\,,\qquad \Theta_\lambda:=q^{\lambda^2/4}\,\mathsf t^{\lambda/2}\,.
\end{equation}

For torus knots one obtains the DAHA--Jones polynomials of Cherednik \cite{Cherednik:2011nr}. Let $\mathrm{JD}_{\lambda+1}$
denote the DAHA--Jones polynomial of the torus knot $T(r,s)$ colored by $P_\lambda$, a function of $q$ and $\mathsf t$, in the form coming out of the polynomial representation,
\begin{equation}
\mathrm{JD}_{\lambda+1}\big(T(r,s)\big)=\frac{\vartheta\big(\hat\gamma_{r,s}(P_\lambda)\big)}{\vartheta(P_\lambda)}\,,
\end{equation}
where $\hat\gamma_{r,s}$ is the action on the spherical DAHA of an element of $\mathrm{PSL}(2,\bZ)$ with first row $(r,s)$ and $\vartheta$ is the evaluation map (e.g.~in the conventions of \cite{Gukov:2022gei}). It is a monomial, whose power of $q$ records the framing $rs$, times a polynomial in $q$ and $\mathsf t$ with constant term one. For the trefoil, $\mathrm{JD}_2(T(2,3))=q^{-3/2}\mathsf t^{-2}\big(1+q\mathsf t-q\mathsf t^2\big)$.
\begin{theorem}\label{thm:torus}
Let $\Gamma$ be a negative-definite chain representing $S^3$, $v$ one of its vertices, and $p_1$, $p_2$ the orders of the first homology of the lens spaces defined by the two sub-chains on either side of $v$ (with $p_i=1$ for an empty sub-chain). Then $K_v$ is the torus knot $T(p_1,p_2)$ with framing $p_1p_2$, and for every color $\lambda$
\begin{equation}\label{eq:torus}
\frac{\hat Z(S^3;W_{\lambda,v})}{\hat Z(S^3)}=d_\lambda(q,\mathsf t)\;\mathrm{JD}_{\lambda+1}\big(T(p_1,p_2);q^{-1},\mathsf t^{-1}\big)\,.
\end{equation}
\end{theorem}
For instance, for the trefoil, realized as the fiber over the middle vertex $v$ of the chain $[-2,-1,-3]$,
\begin{equation}\label{eq:trefoil}
\frac{\hat Z(S^3;W_{1,v})}{\hat Z(S^3)}=-q^{\frac12}\big(\mathsf t^{\frac12}+\mathsf t^{-\frac12}\big)\big(1-\mathsf t-q\mathsf t^2\big)\,.
\end{equation}
The proof assumes standard facts about the DAHA, namely the faithfulness of the polynomial representation and the realization of the generators of $\mathrm{PSL}(2,\bZ)$ by Gaussians. See \cite{AInote} for details.

The spherical DAHA of type $A_1$ at $t=1$ also appears in the $\hat Z$-TQFT of \cite{Guicardi:2025kqo}, whose algebra of operators on $T^2$ is an extension thereof. It would be interesting to understand the connection of their observation to the present work.

The reduction used for chains extends to all trees and gives Theorem~\ref{thm:algebraic}.
The proof is by applying an algorithm that moves Wilson lines toward the tips of the tree by the colored moves, and each time a line passes a leg of the graph, a cabling matrix is applied. The algorithm terminates as blowing down a vertex without a Wilson line lowers the number of vertices, blowing down the colored leaf lowers it as well, and the cabling move keeps the number of vertices but moves the color to a vertex created earlier in the sequence of blow-ups that produces the graph from a point. So the pair formed by the number of vertices and the position of the colored vertex in that sequence decreases. For several Wilson lines a similar measure works. The colored moves also hold in plumbings of other manifolds, and reduce Wilson lines in Seifert manifolds to Wilson lines along the exceptional fibers.

Wilson lines also give an explanation for the choice of the local factors $\Phi$ and $\tilde K$.
\begin{proposition}\label{prop:unique}
Let $0<|q|<1$ and $t\ne0$. Consider rules of the form \eqref{eq:refinedint} in which $\Phi(z)$ is replaced by a power series $\phi(z^2)$ and $\tilde K(x,y)$ by a symmetric power series $\kappa(x,y)$, with $\phi(0)=\kappa(0,0)=1$, while the factors $(z_v-z_v^{-1})^{2-d_v}$, the theta function and the expansion at $z_v\to0$ are kept.
\begin{enumerate}
\item The rules of this form that satisfy the identities \eqref{eq:leaf} and \eqref{eq:edge} underlying the moves {\rm(L)} and {\rm(E)}, with $\tilde K$ replaced by $\kappa$ and $R(w)$ by $(1-w)\phi(w)$, form a family parametrized by the power series $\kappa(x,0)$.
\item Exactly one rule of this form satisfies these identities and allows the fundamental Wilson line $z+z^{-1}$ on a leaf of weight $-1$ to be replaced, when the leaf is blown down, by a multiple of the fundamental Wilson line on the neighboring vertex, namely \eqref{eq:refinedint}.
\end{enumerate}
\end{proposition}
Therefore, the only way to get other refinements with a similar list of properties would necessarily involve modifying the theta function. It would be interesting to see whether another non-trivial refinement exists (e.g.~a trivial one would be replacing $t$ by $t^2$ everywhere), or whether they are prevented by a stronger no-go theorem.

\subsection{Higher genus}\label{sec:genus}

Seifert manifolds over a closed surface of genus $g$ are plumbed along trees whose central vertex carries a genus $g$ (i.e.~$g$ ``handles'' are attached to it). In general, we can consider a plumbing graph with genera $g_v$ associated to its vertices. Each vertex then represents a degree-$a_v$ circle bundle over a surface of genus $g_v$ with $d_v$ boundaries.

At $t=1$, a vertex of degree $d_v$ and genus $g_v$ carries the factor $(z-z^{-1})^{2-d_v-2g_v}$ \cite{Gukov:2017kmk,Chung:2018rea}. We similarly define
\begin{equation}\label{eq:genusint}
\hat Z_a(M_3;q,t)=q^{-\frac{3s+\sum_va_v}{4}}\oint_{0}\prod_{v}\frac{dz_v}{2\pi iz_v}\,\Big(z_v-\frac1{z_v}\Big)^{2-d_v-2g_v}\Phi(z_v)^{1-d_v-g_v}\prod_{(u,v)}\tilde K(z_u^2,z_v^2)\;\Theta^{-M}_{a}(z;t)\,,
\end{equation}
where the theta function is the same as \eqref{eq:refinedtheta} but now with $\tilde d=(d_v-2+2g_v)_v$. Each handle thus contributes $[(z-z^{-1})^2\Phi(z)]^{-1}$ with a single negative power of $\Phi$.

The constant term is again an explicit series,
\begin{equation}
\begin{aligned}
\hat Z_a(M_3;q,t)&=q^{\frac{2-\gamma}{4}-g}\sum_{[m]=a}c_m(q,t)\,(qt)^{-(\tilde d,M^{-1}m)}q^{-(m,M^{-1}m)}\,,\\
\sum_mc_m\prod_vw_v^{m_v}&=\prod_v(1-w_v)^{1-g_v}R(w_v)^{1-d_v-g_v}\prod_{(u,v)}\tilde K(w_u,w_v)\,,
\end{aligned}
\end{equation}
where $\gamma=K^2+s$ with $K\cdot E_v=2g_v-2-a_v$. The proof of Theorem~\ref{thm:invariance} applies without change, because the moves change the degree of a vertex but not its genus, and the vertex factors of degrees $d+1$ and $d$ have the same ratio for every genus. For the same reason the moves do not determine the handle factor. For the present choice, it satisfies the following properties.

\begin{itemize}
\item At $t=1$, \eqref{eq:genusint} is the plumbing integral with the factors $(z-z^{-1})^{2-d-2g}$ expanded at $z_v\to0$. For circle bundles over $\Sigma_g$ the average over $a\mapsto-a$ is, up to normalization, the series of \cite[(3.127)]{Gukov:2017kmk}.
\item At $t=q^\beta$ with $\beta$ a non-negative integer, $(z-z^{-1})^2\Phi(z)$ is a monomial times the Macdonald weight $\Delta(z)=(z^2;q)_{\beta+1}\,(z^{-2};q)_{\beta+1}$, so that a handle contributes $\Delta(z)^{-1}$ up to a monomial. Under the correspondence of \cite[(3.138)]{Gukov:2017kmk}, this is, up to a normalization, the handle operator $S_{0j}^{-2}$ of refined Chern--Simons theory \cite{Aganagic:2011sg}.
\item At $t=q^{-1}$ one has $R(w)=1/(1-w)$ and $\tilde K(x,y)=1/\big((1-x)(1-y)\big)$, so that the right-hand side of the generating function is $1$, with only the label of $-\tilde d$ giving a nonzero block equal to $q^{(2-\gamma)/4-g}$, for every genus. For a single vertex this is the counterpart of \cite[(3.134)]{Gukov:2017kmk}.
\end{itemize}

\subsubsection*{Radial limits}

For $g\ge2$, the blocks in general have no radial limits, as their coefficients grow polynomially, and the divergent terms of the radial expansion cancel only at special roots of unity.

At $t=1$ there is nevertheless an exact relation with the WRT invariant of a circle bundle over $\Sigma_g$ via a $\zeta$-regularization, which can be generalized to $t=q^\beta$ with $\beta$ a positive integer, relating the limit to the refined Chern--Simons invariant. More detail regarding this is given in \cite{AInote}, where a second way to evaluate the refined invariant at a root of unity is also studied and found to reproduce refined Chern--Simons theory for a large class of Seifert manifolds. Like the equivariant Verlinde formula \cite{Gukov:2015sna,Andersen:2016hoj,Halpern-Leistner:2016uay}, it is a sum over regular labels only, whereas the regularized radial limit carries extra terms from additional ``wall labels,'' a structure that parallels the non-semisimple invariants of \cite{Costantino:2021yfd}.

\section{Additional properties}

In this section, we discuss three additional topics that might be of interest to the reader. The first is the refined version of the Gukov--Manolescu series $F_K$~\cite{Gukov:2019mnk} and associated surgery formula, the second is a collection of closed formulae for the refined $\hat Z$, while the third concerns the $q$-difference equations obeyed by the new invariants.

\subsection{Knots and surgery}\label{sec:knots}

In the unrefined case, considering the $\hat Z$ invariant for complements of knots leads to the Gukov--Manolescu series $F_K$, which enjoys a relatively simple behavior under surgery.

Namely, if the complement of $K\subset S^3$ is plumbed and $S^3_{-1/k}(K)$ is given by a negative-definite plumbing, then, up to a monomial, $\hat Z\big(S^3_{-1/k}(K);q\big)$ is the ``Laplace transform'' \cite[Theorem~1.2]{Gukov:2019mnk}
\begin{equation}
\cL_{-1/k}\Big[\big(x^{\frac1{2k}}-x^{-\frac1{2k}}\big)F_K(x,q)\Big]\,,\quad\text{with}\;\cL_{-1/k}:\;x^u\mapsto q^{ku^2}\,,
\end{equation}
applied term by term to the expansion in $x$.

With refinement, it turns out that the Laplace transform is replaced by a more complicated $k$-fold sum for the $-1/k$ surgery.

\subsubsection{Refinement of $F_K$}

In Section~\ref{sec:wilson}, we considered inserting a Wilson line along a knot as the fiber over a vertex $v$ of a plumbing, but another option is to leave an edge at $v$ open, which then gives a series of the knot complement that we refer to as the ``dressed complement series,''
\begin{equation}\label{eq:PhiK}
\Phi_K(x,q,t):=\sum_{m\in\bZ^s_{\ge0}}c^{\mathrm{op}}_m(x;q,t)\,(qt)^{-(\tilde d,\,M^{-1}m)}\,q^{-(m,\,M^{-1}m)}\,x^{-(M^{-1}m)_v}\,,
\end{equation}
with
\begin{equation}
\sum_{m}c^{\mathrm{op}}_m(x;q,t)\prod_uw_u^{m_u}=\tilde K(w_v,x)\prod_{u}(1-w_u)\,R(w_u)^{1-d_u}\prod_{(u,u')}\tilde K(w_u,w_{u'})\,,
\end{equation}
generalizing the $F_K$ series.\footnote{The word ``dressed'' in its name reflects the fact that it still contains the edge kernel $\tilde K$ of the open edge. One can also define a ``bare complement series'' $\Phi^{\mathrm{bare}}_K(x,q,t)$, given also by \eqref{eq:PhiK} except with the kernel $\tilde K(w_v,x)$ of the open edge replaced by $1$. Notice that both versions reduce to $F_K$ in the $t\to 1$ limit (where $\tilde K=1$) and are hence two refinements of $F_K$ reminiscent of the two options to insert Wilson lines that we have discussed in the previous section.} Here $K$ is the fiber over the vertex $v$ of a negative-definite plumbing tree of $S^3$ with $s$ vertices and linking matrix $M$, the products run over the vertices and edges of the tree, and the degrees $d_u$ and $\tilde d$ also count the open edge at $v$ (cf.~\eqref{eq:refined} and \eqref{eq:cm}).

For example, the right-handed trefoil $3_1$ is the fiber over the central vertex of the plumbing graph $[-1;-2,-3]$ of $S^3$. Leaving open an edge at that vertex,
\begin{equation}\label{eq:opentrefoil}
\begin{tikzpicture}[baseline=-0.6ex,scale=1.1,pv/.style={circle,fill,inner sep=1.6pt},ov/.style={circle,draw,inner sep=1.6pt}]
\node[pv,label=above:{$-1$}] (c) at (0,0) {};
\node[pv,label=above:{$-2$}] (a) at (-1,0) {};
\node[pv,label=above:{$-3$}] (b) at (1,0) {};
\node[ov,label=right:{$x$}] (y) at (0,-0.8) {};
\draw (a)--(c)--(b) (c)--(y);
\end{tikzpicture}\,,
\end{equation}
means that the kernel $\tilde K$ of the edge stays in the integrand of \eqref{eq:refinedint}, while the variable $x$ of the open vertex is not integrated over and becomes a parameter. The dressed complement series of the trefoil is thus
\begin{equation}\label{eq:FK}
\Phi_{3_1}(x)=\tilde K(0,x)\sum_{j\ge0}(-1)^jq^{\frac{j(j+1)}{2}}\,\frac{(qt;q)_j}{(q;q)_j\,(qx;q)_j}\,x^{2j},
\end{equation}
which gives, expanded in powers of $q$, the series
\begin{equation}\label{eq:FKseries}
\begin{aligned}
\Phi_{3_1}(x)&=1-x\,(1-t+x)\,q-x\big(1-t+(1-t^2)\,x+t\,x^2\big)\,q^2\\
&\qquad-(1-t)\,x\big(1+t\,x-(1-t-t^2)\,x^2-(1+t)\,x^3\big)\,q^3\\
&\qquad-(1-t)\,x\big(1+2t\,x-(2-t-t^2)\,x^2-(1+t-t^2-t^3)\,x^3\\
&\qquad\qquad-(t+t^2)\,x^4\big)\,q^4+O(q^5)\,.
\end{aligned}
\end{equation}

At $t=1$ the prefactor $\tilde K(0,x)$ is $1$, the sum is (up to normalization) the series $F_{3_1}$ of \cite{Gukov:2019mnk}, and $(1-x)\Phi_{3_1}(x)$ becomes the inverted Habiro series of the trefoil \cite{Park:2021ufu}. However, there appears to be no way to obtain the refined $\Phi_{3_1}$ at generic $t$ from the series at $t=1$ by any simple substitution.

Attaching a leg to the open edge then performs a surgery on the knot, and for $-1/k$ surgeries on a torus knot the dependence on $k$ 
turns out to give a sequence known as a ``Bailey chain.'' We will discuss this in more detail next.

\subsubsection{Surgery formulae via Bailey chains}

Throughout this section, $S_{M_3}$ denotes the reduced series starting with 1 (cf.~Proposition~\ref{prop:lowest}). 

Recall that two sequences $(\alpha_n)_{n\ge0}$, $(\beta_m)_{m\ge0}$ form a Bailey pair relative to $a$ if
\begin{equation}
\beta_m=\sum_{n=0}^{m}\frac{\alpha_n}{(q;q)_{m-n}\,(aq;q)_{m+n}}\,.
\end{equation}
Bailey's lemma \cite{Bailey:1949,Andrews:1984,Warnaar:2001} produces new pairs from old ones. In its simplest form, $\alpha'_n=a^nq^{n^2}\alpha_n$ and
\begin{equation}\label{eq:chain}
\beta'_m=\sum_{r=0}^{m}\frac{a^r\,q^{r^2}}{(q;q)_{m-r}}\,\beta_r
\end{equation}
is again a Bailey pair relative to $a$. Iterating this procedure gives the Bailey chain
\begin{equation}
(\alpha,\beta)\;\longrightarrow\;(\alpha',\beta')\;\longrightarrow\;(\alpha'',\beta'')\;\longrightarrow\;\cdots\,,\qquad\alpha^{(k)}_n=a^{kn}\,q^{kn^2}\,\alpha_n\,,
\end{equation}
in which each step is \eqref{eq:chain}, so that the $k$-th pair has  $\beta^{(k)}$ given by $k$ applications of \eqref{eq:chain}.
At $t=1$ the WRT invariants and the $\hat Z$ invariants of $\Sigma(2,3,6k\pm1)$ are organized in this way \cite{Hikami:2005,LOS,Matsusaka:2022}.

In the refined setting the chain arises as follows. Realize a torus knot $K$ of genus $g$ as the fiber over a vertex $v$ of a plumbing tree of $S^3$, and keep free the variable $x$ of the vertex at the far end of the edge that connects $v$ to a surgery leg, instead of integrating over it.
The dressed complement series is a function $\Phi_K(x)$ of this variable, and it can be expanded as
\begin{equation}\label{eq:HCexp}
\Phi_K(x)=\sum_{n\ge0}c_n\,x^n\,F_{Aq^{2n}}(x)\,,
\end{equation}
with $F$ the Harish-Chandra series in \eqref{eq:F} and $A=q^{2g-1}t^{2g-2}$, and we call $c_n$ its $n$-th Harish-Chandra component, which is individually an invariant of $K$. 

Each vertex of weight $-2$ added to the surgery leg then multiplies $c_n$ by $a^nq^{n^2}$ with $a=At=(qt)^{2g-1}$, which is the action of \eqref{eq:chain} on the $\alpha$-side of a Bailey pair.

Passing to the $\beta$-side, one finds:
\begin{proposition}\label{prop:baileyform}
Let $K$ be a torus knot of Seifert genus $g$, $A=q^{2g-1}t^{2g-2}$ and $a=At=(qt)^{2g-1}$. Let $k_0=1$ if $K$ is positive and $k_0=2$ if $K$ is negative. There is a sequence $\beta^{(k_0)}$, determined by $K$, such that for all $k\ge k_0$,
\begin{equation}
S_{S^3_{-1/k}(K)}(q,t)=\sum_{m\ge0}(-1)^m q^{\frac{m(m-1)}{2}}A^m\,(qt;q)_m\;\beta^{(k)}_m\,,
\end{equation}
where $\beta^{(k+1)}$ is obtained from $\beta^{(k)}$ by \eqref{eq:chain} relative to $a$.
\end{proposition}

Thus we only need to determine the $\beta^{(k_0)}$ sequence,  ``the seed,''  from the knot $K$ and then produce the rest from the Bailey chain relative to $(qt)^{2g-1}$. In terms of Bailey pairs, the seed $\beta^{(k_0)}$ is the Bailey partner relative to $a$ of
\begin{equation}\label{eq:seedalpha}
\alpha_n=(-1)^n\,q^{\frac{n(n-1)}{2}}\,\frac{c_n}{c_0}\,\frac{(aq;q)_{2n}}{(Aq^n;q)_n\,(qt;q)_n}\,,
\end{equation}
with $c_n$ the Harish-Chandra components \eqref{eq:HCexp} of the dressed complement. The $\alpha$-side is thus explicit, and what has to be found is a closed form of its partner $\beta^{(k_0)}$. 

At $t=1$ the operation \eqref{eq:chain} reduces to the Laplace transform $x^u\mapsto q^{ku^2}$ of \cite{Gukov:2019mnk} recalled at the beginning of this section. As in the situation there, the formula for the refined case diverges for positive slopes. 

The $k\to\infty$ limit turns out to be particularly simple, depending only on the genus of the knot:
\begin{proposition}\label{prop:stable}
For a torus knot $K$ of genus $g$ and its mirror image $\overline K$, the reduced series of $S^3_{-1/k}(K)$ and of $S^3_{-1/k}(\overline K)$ converge coefficient-wise to
\begin{equation}\label{eq:stable}
\lim_{k\to\infty}S_{S^3_{-1/k}(K)}(q,t)=\frac{(q^{2g-1}t^{2g-2};q)_\infty}{(q^{2g}t^{2g-1};q)_\infty}\,.
\end{equation}
\end{proposition}

\subsection{Closed formulae for Brieskorn spheres}\label{sec:closed}

The relation between knot surgery and Bailey chains leads to closed formulae for the refined invariants of the resulting Brieskorn spheres, such as the formula
\begin{equation}\label{eq:S237closed}
\hat Z\big(\Sigma(2,3,7);q,t\big)=q^{\frac12}\sum_{n\ge0}(-1)^n\,q^{\frac{n(n+1)}{2}}\,\frac{(qt;q)_n}{(q;q)_{2n}}\,
\end{equation}
we have seen in the introduction. We now discuss such phenomena more generally.

\subsubsection{The right-handed trefoil}

For the following plumbing graph of the trefoil,
\begin{equation}\label{eq:trefoilgraph}
\begin{tikzpicture}[baseline=-0.6ex,scale=1.1,pv/.style={circle,fill,inner sep=1.6pt}]
\node[pv,label=above:{$-1$}] (c) at (0,0) {};
\node[pv,label=above:{$-2$}] (a) at (-1,0) {};
\node[pv,label=above:{$-3$}] (b) at (1,0) {};
\draw (a)--(c)--(b);
\draw (c) circle (0.17);
\end{tikzpicture}\,,
\end{equation}
the $-1/k$ surgery on the circled node, i.e.\ on the right-handed trefoil, gives $\Sigma(2,3,6k+1)$, with the plumbing graph
\begin{equation}\label{eq:surgerygraph}
\begin{tikzpicture}[baseline=-0.6ex,scale=1.1,pv/.style={circle,fill,inner sep=1.6pt}]
\node[pv,label=above:{$-1$}] (c) at (0,0) {};
\node[pv,label=above:{$-2$}] (a) at (-1,0) {};
\node[pv,label=right:{$-3$}] (b) at (0,-0.8) {};
\node[pv,label=above:{$-7$}] (d) at (1,0) {};
\node[pv,label=above:{$-2$}] (e) at (2,0) {};
\node[pv,label=above:{$-2$}] (f) at (3.2,0) {};
\draw (a)--(c)--(b) (c)--(d)--(e);
\draw[dotted] (e)--(f);
\draw (c) circle (0.17);
\end{tikzpicture}\,,
\end{equation}
where the leg to the right of the circled node has $k-1$ vertices of weight $-2$.

Applying the procedure above gives

\begin{theorem}\label{thm:bailey}
For every $k\ge1$,
\begin{equation}\label{eq:plusfamily}
\begin{aligned}
S_{\Sigma(2,3,6k+1)}(q,t)&=\sum_{m\ge0}(-1)^mq^{\frac{m(m+1)}{2}}\,(qt;q)_m\;\beta^{(k)}_m\,,\\
\beta^{(1)}_m&=\frac{1}{(q;q)_{2m}}\,,\qquad\beta^{(k+1)}_m=\sum_{r=0}^{m}\frac{(qt)^r\,q^{r^2}}{(q;q)_{m-r}}\,\beta^{(k)}_r\,.
\end{aligned}
\end{equation}
\end{theorem}
For $k=1$ this is the formula for $\Sigma(2,3,7)$ in \eqref{eq:S237closed},
and for $k=2$
\begin{equation}
S_{\Sigma(2,3,13)}(q,t)=\sum_{m\ge r\ge0}(-1)^mq^{\frac{m(m+1)}{2}}\,(qt;q)_m\,\frac{t^r\,q^{r(r+1)}}{(q;q)_{m-r}\,(q;q)_{2r}}\,.
\end{equation}

The content of Theorem~\ref{thm:bailey} beyond Proposition~\ref{prop:baileyform} is the closed-form description of the seed $\beta^{(1)}$, which is possible in this case as the dressed complement series \eqref{eq:FK} of the right-handed trefoil has the Bailey partner $1/(q;q)_{2m}$ relative to $qt$. 

\Proof[Sketch of proof] By Proposition~\ref{prop:baileyform}, it remains to show that the seed is $\beta^{(1)}_m=1/(q;q)_{2m}$, which is the statement about \eqref{eq:FK} just made. There are three main ingredients. First, the three vertices of $[-1;-2,-3]$ are summed in the reverse order of the blow-ups that create the graph from a point, so that every sum is of the types of Lemmas~\ref{lem:leaf} and~\ref{lem:edge}. Second, since the central vertex is then summed while it has three neighbors, a product of two kernels at one vertex has to be written as a sum of single kernels, which is done by the linearization formula of Proposition~\ref{prop:product}. Third, the remaining sum is done with Bailey's lemma, the $q$-Chu--Vandermonde sum and a terminating ${}_6\phi_5$ sum \cite{GasperRahman}. 

\subsubsection{The left-handed trefoil and other families}

For the left-handed trefoil, we have numerical evidence supporting

\begin{conjecture}\label{conj:minus}
For every $k\ge1$, $S_{\Sigma(2,3,6k-1)}(q,t)$ is given by \eqref{eq:plusfamily} but now with the seed $\beta^{(1)}_m=t^{-m}q^{m^2-m}/(q;q)_{2m}$. In particular
\begin{equation}\label{eq:S235}
\begin{aligned}
S_{\Sigma(2,3,5)}(q,t)&=\sum_{m\ge0}(-1)^mq^{\frac{m(3m-1)}{2}}\,t^{-m}\,\frac{(qt;q)_m}{(q;q)_{2m}}\,,\\
S_{\Sigma(2,3,11)}(q,t)&=\sum_{m\ge r\ge0}(-1)^mq^{\frac{m(m+1)}{2}}\,(qt;q)_m\,\frac{q^{2r^2}}{(q;q)_{m-r}\,(q;q)_{2r}}\,.
\end{aligned}
\end{equation}
\end{conjecture}
For $k\ge2$ the statements for different $k$ all follow, by Proposition~\ref{prop:baileyform}, from the single identity
\begin{equation}\label{eq:betatwo}
\beta^{(2)}_m=\sum_{r=0}^m\frac{q^{2r^2}}{(q;q)_{m-r}\,(q;q)_{2r}}
\end{equation}
for the left-handed trefoil, while the case of $k=1$---the Poincar\'e sphere---lies one step outside the chain. This is because the star-shaped plumbing of $\Sigma(2,3,6k-1)$, illustrated below,
\begin{equation}\label{eq:minusgraph}
\begin{tikzpicture}[baseline=-0.6ex,scale=1.0,pv/.style={circle,fill,inner sep=1.6pt}]
\node[pv,label=above:{$-2$}] (c) at (0,0) {};
\node[pv,label=right:{$-2$}] (u) at (0,-0.8) {};
\node[pv,label=above:{$-2$}] (l1) at (-1,0) {};
\node[pv,label=above:{$-2$}] (l2) at (-2,0) {};
\node[pv,label=above:{$-2$}] (r1) at (1,0) {};
\node[pv,label=above:{$-2$}] (r2) at (2,0) {};
\node[pv,label=above:{$-2$}] (r3) at (3,0) {};
\node[pv,label=above:{$-2$}] (r4) at (4,0) {};
\node[pv,label=above:{$-3$}] (r5) at (5,0) {};
\node[pv,label=above:{$-2$}] (r6) at (6,0) {};
\node[pv,label=above:{$-2$}] (r7) at (7.2,0) {};
\draw (c)--(u) (l2)--(l1)--(c)--(r1)--(r2)--(r3)--(r4)--(r5)--(r6);
\draw[dotted] (r6)--(r7);
\end{tikzpicture}
\end{equation}
has the surgery leg $(-2,-2,-2,-2,-3,-2,\ldots,-2)$ with $k-2$ final vertices of weight $-2$, which are the $k-2$ steps of the chain from $\beta^{(2)}$. For $k=1$ the surgery leg $(-2,-2,-2,-2)$ of the $E_8$ graph ends before the vertex of weight $-3$, one step before the start of the chain.
In particular, the proof of Theorem~\ref{thm:bailey} does not apply, because the minimal plumbings of this family, such as the $E_8$ graph, have no vertex of weight $-1$ to start from.

The two seeds for the two trefoils of opposite chirality are dual Bailey pairs in the following sense. For a Bailey pair $(\alpha,\beta)$ relative to $a=qt$, the dual pair
\begin{equation}\label{eq:dualpair}
\alpha^*_n(q,t)=a^n\,q^{n^2}\,\alpha_n(q^{-1},t^{-1})\,,\qquad\beta^*_m(q,t)=a^{-m}\,q^{-m^2-m}\,\beta_m(q^{-1},t^{-1})
\end{equation}
is again a Bailey pair relative to $a$~\cite{Andrews:1984}, and the dual of the seed $1/(q;q)_{2m}$ of Theorem~\ref{thm:bailey} is the seed $t^{-m}q^{m^2-m}/(q;q)_{2m}$ of Conjecture~\ref{conj:minus}. Duality reverses the direction of the chain---applying \eqref{eq:chain} to the dual of $\beta'$ gives back $\beta^*$. In other words, the conjecture says that the Bailey chain of the left-handed trefoil starts from the dual of the seed of the right-handed one.

We observe similar chains for other families, including surgeries of slope $-2/(2k-1)$ on the left-handed trefoil, which include the $E_7$ graph, and a chain containing $\Sigma(2,5,10k+7)$. The $E_6$ graph belongs to another family, the integral surgeries of slope $-r$ on the left-handed trefoil, which for $r=1,2,3$ are the $E_8$, $E_7$ and $E_6$ graphs. 

For other torus knots the chain of Proposition~\ref{prop:baileyform} still holds, except that we do not know closed forms of the seed sequences at generic $t$.

\subsubsection{Mirror images and mock theta functions}

The closed formulae allow the substitution $(q,t)\mapsto(q^{-1},t^{-1})$ term by term, which gives formulae for $\overline{M_3}$ (e.g.~\eqref{eq:mock} for $\overline{\Sigma(2,3,7)}$). For the Poincar\'e sphere, this leads to
\begin{equation}\label{eq:mock235}
S_{\Sigma(2,3,5)}(q^{-1},t^{-1})=\sum_{n\ge0}q^{n}\,\frac{(qt;q)_n}{(q;q)_{2n}}\,,
\end{equation}
which at $t=1$ is Ramanujan's mock theta function $\chi_0(q)=\sum_nq^n/(q^{n+1};q)_n$ of order five, reproducing the result in \cite{Cheng:2018vpl}. 

The ``mirror map'' \eqref{eq:dualpair} relates the two seeds given by the two trefoils, which matches the topology as $\Sigma(2,3,7)$ and $\Sigma(2,3,5)$ are the $-1$ surgeries on the right- and left-handed trefoils, while $\overline{\Sigma(2,3,7)}$ and $\overline{\Sigma(2,3,5)}$ result from the $+1$ surgeries. 

For $k\ge2$, the mirror images of the sums \eqref{eq:plusfamily} diverge, and it would be interesting to understand how to obtain the refined mock side of $\Sigma(2,3,6k\pm1)$ in these cases.

One can also include Wilson lines. For example, the fundamental Wilson line along the exceptional fiber of order $7$ of $\Sigma(2,3,7)$ multiplies the $m$-th term of \eqref{eq:plusfamily} with $k=1$,
up to an overall monomial, by $1+q^{-m}$ (more on this in Section~\ref{sec:difference}), and the same holds for the exceptional fiber of order $5$ of $\Sigma(2,3,5)$ and \eqref{eq:S235}. 

Under $(q,t)\mapsto(q^{-1},t^{-1})$ this factor becomes $1+q^m$, and since $(1+q^m)/(q^{m+1};q)_m=1/(q^m;q)_m$ for $m\ge1$, at $t=1$ the mirrored series are
\begin{equation}\label{eq:mockwilson}
\sum_{m\ge0}q^{m^2}\,\frac{1+q^m}{(q^{m+1};q)_m}=2+F_1(q)\,,\quad\text{and}\quad\sum_{m\ge0}q^m\,\frac{1+q^m}{(q^{m+1};q)_m}=2+q\,\chi_1(q)\,,
\end{equation}
where
\begin{equation}
F_1(q)=\sum_{m\ge1}\frac{q^{m^2}}{(q^m;q)_m}\,,\quad\text{and}\quad \chi_1(q)=\sum_{m\ge0}\frac{q^m}{(q^{m+1};q)_{m+1}}\,.
\end{equation}
Here $F_1$ is another mock theta function of order seven, and $\chi_1$ is the partner of $\chi_0$ among Ramanujan's mock theta functions of order five. These give the series of $\overline{\Sigma(2,3,7)}$ and $\overline{\Sigma(2,3,5)}$ with a Wilson line, corresponding to the plumbed graphs
\begin{equation}\label{eq:wilsongraphs}
\begin{tikzpicture}[baseline=-0.6ex,scale=1.1,pv/.style={circle,fill,inner sep=1.6pt}]
\node[pv,label=above:{$1$}] (c) at (0,0) {};
\node[pv,label=above:{$2$}] (a) at (-1,0) {};
\node[pv,label=above:{$3$}] (b) at (1,0) {};
\node[circle,draw,inner sep=2.2pt,label=right:{$7$},label=left:{$P_1$}] (d) at (0,-0.8) {};
\node[pv] at (0,-0.8) {};
\draw (a)--(c)--(b) (c)--(d);
\end{tikzpicture}
\qquad\text{and}\qquad
\begin{tikzpicture}[baseline=-0.6ex,scale=0.9,pv/.style={circle,fill,inner sep=1.6pt}]
\node[pv,label=above:{$2$}] (c) at (0,0) {};
\node[pv,label=right:{$2$}] (u) at (0,-0.8) {};
\node[pv,label=above:{$2$}] (l1) at (-1,0) {};
\node[pv,label=above:{$2$}] (l2) at (-2,0) {};
\node[pv,label=above:{$2$}] (r1) at (1,0) {};
\node[pv,label=above:{$2$}] (r2) at (2,0) {};
\node[pv,label=above:{$2$}] (r3) at (3,0) {};
\node[circle,draw,inner sep=2.2pt,label=above:{$2$},label=below:{$P_1$}] (r4) at (4,0) {};
\node[pv] at (4,0) {};
\draw (c)--(u) (l2)--(l1)--(c)--(r1)--(r2)--(r3)--(r4);
\end{tikzpicture}
\end{equation}
with the fundamental Wilson line inserted at the circled vertices.

\subsection{Difference equations}\label{sec:difference}

It was observed in \cite{Gukov:2022gei} that, for $L(p,1)$, the insertion of an adjoint Wilson line amounts to $t\mapsto qt$, while in \cite[Section~4.1]{Gukov:2017kmk} it was found that inserting Wilson lines shifts the unrefined blocks.

Here we share yet another related observation that the refined blocks satisfy linear $q$-difference equations in $t$. For Brieskorn spheres the equations follow from the closed formulae. A direct computation gives
\begin{theorem}\label{thm:rec}
Let $S(q,t)$ denote the normalized refined series for $\Sigma(2,3,7)$. Then
\begin{equation}\label{eq:rec237}
\begin{aligned}
&\sum_{j=0}^4a_j(q,t)\,S(q,q^jt)=0\,, \text{ with }\\
a_4&=-(1-q^2t)(1-q^3t)(1-q^4t)\,,\qquad a_3=(1+q)(1+q^2)(1-q^2t)(1-q^3t)\,,\\
a_2&=-q(1-q^2t)\big(1+q+2q^2+q^3+q^4-q^6t^2-q^7t^2-q^9t^3\big)\,,\\
a_1&=q^3\big(1+q+q^2+q^3-q^4t^2-2q^5t^2-q^6t^2-q^7t^3\big)\,,\qquad a_0=-q^6(1+qt)(1-q^3t^2)\,.
\end{aligned}
\end{equation}
\end{theorem}
Notice that the order $4$ is also the number $1+(p_1-1)(p_2-1)(p_3-1)/4$ of flat $\SL(2,\bC)$-connections on $\Sigma(2,3,7)$, and for $L(p,1)$ we similarly have the order being $\lfloor p/2\rfloor+1$. In these examples the number of characters is also the dimension of the Kauffman bracket skein module \cite{gunningham2023finiteness,detcherry2025kauffman}. This observation, together with the connection between skein modules and $\hat Z$ observed in \cite{Pei:2026skein,Park:2026jis},
leads to the following:
\begin{conjecture}\label{conj:order}
For a Seifert rational homology sphere, the refined series, together with its Wilson-line insertions along a fiber, spans a module over $\bQ(q,t)[\sigma^{\pm1}]$ with $\sigma$ being the shift $t\mapsto qt$, whose rank is the dimension of the skein module of $M_3$. For an integral homology sphere the series satisfies a $q$-difference equation in $t$ of exactly that order.
\end{conjecture}

For example, for the Poincar\'e sphere $\Sigma(2,3,5)$, the sum
\begin{equation}
S(q,t)=\sum_{m\ge0}(-1)^mq^{\frac{m(3m-1)}{2}}\,t^{-m}\,\frac{(qt;q)_m}{(q;q)_{2m}}
\end{equation}
in \eqref{eq:S235} satisfies
\begin{equation}\label{eq:rec235}
\begin{aligned}
&(1+qt)(1-q^3t^2)\,S(q,t)-qt\big(1+q-q^3t^2-q^4t^2-q^5t^2\big)S(q,qt)\\
&\quad+q^3t^2(1+q+q^2)(1-q^2t)\,S(q,q^2t)+q^2t(1-q^2t)(1-q^3t)\,S(q,q^3t)=0\,,
\end{aligned}
\end{equation}
of order three, the number of its flat $\SL(2,\bC)$-connections as well as the dimension of the skein module. The second part of the conjecture is tested in further cases, including $\Sigma(2,3,13)$, $\Sigma(2,3,19)$, $\Sigma(2,3,25)$, and  $\Sigma(2,3,31)$. 

One can also incorporate Wilson lines. Conceptually, the insertion of $W_\rho$ is a quantization of the function $\mathrm{tr}\,\rho(f)$ on the character variety, and the insertions are thus expected to satisfy a linear relation with coefficients in $\bZ[q,t]$, giving a $t$-deformation of the description of the skein module by powers of the trace of the core curve (here the fiber $f$) of the surgery \cite{detcherry2025kauffman}. We explain this in more detail in \cite{AInote}.

\subsubsection*{Classical limit and character variety}

The classical limit becomes more interesting as we can keep $t$ fixed while taking $q\to1$. The difference equation becomes an algebraic curve
\begin{equation}\label{eq:classcurve}
\sum_ja_j(1,t)\,y^j=0,\quad \text{with}\quad y=\lim_{q\to 1} \frac{S(q,qt)}{S(q,t)},
\end{equation}
in the $(t,y)$-plane.

For $M_3=\Sigma(2,3,7)$, this gives
\begin{equation}\label{eq:curve237}
-(1-t)^3y^4+4(1-t)^2y^3-(1-t)\big(6-2t^2-t^3\big)y^2+\big(4-4t^2-t^3\big)y-(1-t)(1+t)^2=0\,,
\end{equation}
with four sheets over the $t$-line, and three of them go to infinity at $t=1$. With $Y=(1-t)y$ all four stay finite, and their values at $t=1$ are the roots of
\begin{equation}\label{eq:curve}
Y\,(Y^3-4Y^2+3Y+1)=0\,.
\end{equation}

We claim that this is exactly the $\SL(2,\bC)$ character variety of $\Sigma(2,3,7)$, with the root $Y=0$ corresponding to the trivial flat connection, and the remaining roots, $Y=1-2\cos(2\pi k/7)$ for $k=1,2,3$, correspond to the other flat connections and generate the trace field $\bQ(\zeta_7)^+$ of the irreducible flat connections.

For the Poincar\'e sphere, \eqref{eq:rec235} gives in the same way
\begin{equation}\label{eq:curve235}
Y\,(Y^2+3Y+1)=0\,,
\end{equation}
with the trace field $\bQ(\sqrt5)$ generated by the two non-trivial roots $Y=(-3\pm\sqrt5)/2$.

For $L(p,1)$ the curve is parametrized by
\begin{equation}\label{eq:lenscurve}
y\propto(1-tz^2)\big(1-tz^{-2}\big)\,,\qquad \frac{z^p\,(z^2-t)}{tz^2-1}=\pm1\,,\quad z^2\neq1\,,
\end{equation}
where $z$ and $z^{-1}$ are related by Weyl symmetry. The second equation is the vacuum (``Bethe ansatz'') equation of the equivariant Verlinde formula \cite[(5.31)]{Gukov:2015sna}. As $t\to1$ its solutions tend to those of $z^{2p}=1$, and the values of $z^2$, up to $z^2\sim z^{-2}$, are the holonomies of the $\lfloor p/2\rfloor+1$ flat connections of $L(p,1)$.

\subsubsection*{Recovering Chern--Simons invariants}

In these examples, it might seem that our statement is simply that two sets of isolated points are isomorphic. However, turning on the $t$ parameter allows us to go between the isolated points at $t=1$, enabling us to make a much stronger statement.

Namely, in the examples we examined, the periods
\begin{equation}\label{eq:periods}
W_\alpha=-\int_{\gamma_\alpha}\log y\,\frac{dt}{t}\,,
\end{equation}
taken along paths $\gamma_\alpha$ on the curve from a common base point to the point over $t=1$ corresponding to a flat connection $\alpha$, reproduce the Chern--Simons invariants of the irreducible flat connections,
\begin{equation}\label{eq:periodsCS}
\frac{\mathrm{Re}\,(W_\alpha-W_0)}{4\pi^2}\equiv\mathrm{CS}(\alpha)\pmod{\frac12}\,,
\end{equation}
where $0$ represents the trivial flat connection.

For example, this gives 0, $-1/120$ and $-49/120$ for the Poincar\'e sphere. Thus turning on $t$ enables us to interpolate
between the trivial flat connection, which is the only one that $\hat Z$ sees perturbatively at $t=1$ for a homology sphere, and all the others. 

The curve \eqref{eq:classcurve} and its periods \eqref{eq:periods} in the classical limit of a $q$-difference equation are reminiscent of the AJ conjecture \cite{Frohman:2002Apoly,Gukov:2003na,Garoufalidis:2004AJ}.
There, the colored Jones polynomials $J_{K,n}(q)$ for a knot $K\subset S^3$ also satisfy a linear $q$-difference equation whose classical limit becomes the A-polynomial $A_K(x,y)$ of the knot, with its zero locus related to the $\SL(2,\bC)$ character variety of the knot complement and the periods of $\log y\,d\log x$ giving the Chern--Simons invariants of the flat connections \cite{Gukov:2003na}. 

Interestingly, in this comparison, $t$ plays the role of $x=q^n$, while the shift $\sigma$ corresponds to (the quantization of) the longitudinal holonomy variable $y$.\footnote{The role of $\sigma$ appears to fit the observation that for $L(p,1)$ the shift $t\mapsto qt$ inserts an adjoint Wilson line \cite{Gukov:2022gei}, as the quantization of $y$ raises the color of the Wilson line along $K$.} Naively, one would not expect any analogue of the AJ conjecture for closed 3-manifolds, as there are simply not enough variables to quantize---in particular, in the examples above, the flat connections are all isolated---but surprisingly this problem is solved by adding the new $t$ variable. 

Given the recently found counter-example to the AJ conjecture \cite{LiLiSun:2026}, instead of stating its 3-manifold analogue as a precise conjecture, we ask the following question:

\begin{question}\label{q:AJ}
Let $M_3$ be a negative-definite plumbed 3-manifold. Does its refined series $\hat Z_a(M_3;q,t)$ always satisfy a linear $q$-difference equation in $t$, and does the classical limit of this equation, after a suitable rescaling of $y$, always contain the $\SL(2,\bC)$ character variety of $M_3$ in its fiber over $t=1$?
\end{question}

Notice that the 3-manifold character variety can have components of positive dimensions, and it would be interesting to understand how (or whether) they are represented in the fiber over $t=1$. Are they roots with multiplicity, branch points of the curve, or simply a collection of points but with the same period $W_\alpha$? In the case of the A-polynomial, the precise relation with the character variety involves a projection, and it would be interesting to understand its counterpart for closed 3-manifolds in the context of the question above.

For a knot complement, Gukov and Manolescu conjectured that the quantum A-polynomial also annihilates $F_K(x,q)/(x^{1/2}-x^{-1/2})$. It would be interesting to find the equations in $x$ and in $t$ satisfied by the dressed complement series $\Phi_K$, and to compare them with the deformations of the A-polynomial obtained from colored knot homologies and from large-$N$ duality \cite{Awata:2012vzi,Fuji:2012nx,Aganagic:2012jb}.

A related statement is a refined version of Witten's asymptotic expansion, which states that, at large level, the contribution of a flat connection to the refined Chern--Simons invariant contains the corresponding root $Y$ raised to the power $\beta$. We verify this on three Brieskorn spheres in \cite{AInote}.

\section{Higgs bundles and the Borel boundary condition }\label{sec:higgs}

In Section~\ref{sec:physics} we argued that the integral for refined $\hat Z$ is naturally interpreted as the half index of $T[M_3]$ with a ``Borel-type'' boundary condition \eqref{eq:borelbc}. In this section we return to the Higgs-bundle side and show how several ingredients of the refined integral \eqref{eq:refinedint} are interpreted in this dual perspective. 

We take $G_\bC=\mathrm{SL}(2,\bC)$, and the algebraic model for the moduli space of Higgs bundles on a disk is
\begin{equation}\label{eq:Tmodel}
\cT=G_\bC(\!(s)\!)\times_{G_\bC[[s]]}\mathfrak g_\bC[[s]]\,ds\,,
\end{equation}
written with the disk coordinate $s$ (to distinguish it from the Cartan variable $z$ in many of our integrals). Its fixed points under the maximal torus $T$, the loop rotation $\U(1)_q$ and the rotation $\U(1)_t$ of the Higgs field are the points $s^m$, $m\in\bZ$, of the affine Grassmannian, and $z$ will be the fugacity of $T$.

\subsection{The Borel disk}

On $\cT$, the boundary condition \eqref{eq:borelbc} on the Higgs field can be imposed by a Hamiltonian reduction by the boundary unipotent loop group $N(\!(s)\!)$, where $N\subset B$ is the unipotent radical of the Borel subgroup. Let
\begin{equation}\label{eq:Yspace}
\cY=\cT/\!\!/_{0}\,N(\!(s)\!)
\end{equation}
be the derived reduction at moment map $0$, with the residual boundary gauge group $T[[s]]$. The moment map pairs the Higgs field $\varphi$ with $\mathfrak n(\!(s)\!)$ by the residue pairing, and since $\mathfrak n^\perp=\mathfrak b$, it vanishes exactly when $\varphi\in\mathfrak b(\!(s)\!)\,ds$, which is the condition on $\phi$ in \eqref{eq:borelbc}. Its zero locus is the union of the conormal bundles of the semi-infinite orbits $N(\!(s)\!)\cdot s^m$ over $m$ in the affine Grassmannian, and $\cY$ is the quotient of this locus by $N(\!(s)\!)$, which as a derived quotient keeps the stabilizers in degree $-1$.

Now we can interpret the vertex factor of \eqref{eq:refinedint} in terms of the geometry of $\cY$:

\begin{proposition}\label{prop:Ychar}
At the fixed point $s^m$, the character of the functions on $\cY$, without the Cartan part, is
\begin{equation}\label{eq:Ychar}
\chi_m(z)=c\,t^{-2m}\,\cV\big(q^mz\big)\,,\quad \text{with}\quad\cV(z):=\big(1-z^{-2}\big)\frac{(z^2/t;q)_\infty}{(qtz^2;q)_\infty}=-\Big(z-\frac1z\Big)^2\Phi(z)\,,
\end{equation}
where $c=t^{-1/2}$ is a regularization constant independent of $m$ and $z$.
\end{proposition}
\Proof[Sketch of proof] Writing $w=z^2$ for the character of the root, the virtual tangent space of $\cY$ at $s^m$ is $f_m+t f_m^\vee-e_m-te_m^\vee$, where $f_m$ has the weights $w^{-1}q^k$, $k<-2m$, and $e_m$ the weights $wq^j$, $j\ge2m$. This is also the tangent space of the affine Grassmannian at $s^m$, minus $\mathfrak n(\!(s)\!)$, plus the $t$-twisted duals from the Higgs field. The bosonic directions $f_m$ and $tf_m^\vee$ give $1/(q^{2m+1}w;q)_\infty$ and $1/(q^{2m+1}tw;q)_\infty$, the ``fermionic'' ones $e_m$ and $te_m^\vee$ give $(q^{2m}w;q)_\infty$ and $(q^{2m}w/t;q)_\infty$, and the monomials combine to $-(q^{2m}w)^{-1}$ times a power of $t$. The exponent of $t$ is the number of modes of $tf_m^\vee$, one for each $k<-2m$. Therefore we have $M-2m$ of them with the cutoff $|k|\le M$, and the Hurwitz zeta value $\zeta(0,2m+1)=-\frac12-2m$ in zeta-function regularization, so that the power of $t$ is $t^{-1/2-2m}=c\,t^{-2m}$. $\square$

Notice that the fermionic directions correspond to the fields with Dirichlet boundary conditions in \eqref{eq:borelbc}, with $e_m$ associated with the root components of the vector multiplet together with the Fermi multiplet, and $te_m^\vee$ corresponding to the component $\phi_-$ of the adjoint chiral multiplet.

The same computation for the disk with the Dirichlet boundary condition of \cite{Gukov:2020lqm}, equivariant under the full group $G_\bC[[s]]$, gives the Macdonald weight $\Delta$ instead of $\cV$, hence the ``Neumann blocks.'' The ratio of the two characters is exactly the ratio of theta functions in \eqref{eq:thetaratio},
\begin{equation}
\frac{\cV(z)}{\Delta(z)}=\frac{\theta(z^2/t;q)}{\theta(z^2;q)}\,.
\end{equation}

Besides the boundary condition itself, the geometry of the Borel-reduced moduli stack $\cY$ and Proposition~\ref{prop:Ychar} account for several ingredients and features of the refined invariant and its generalizations.
\begin{itemize}

\item \emph{The mixed anomaly.} The factor $t^{-2m}$ in \eqref{eq:Ychar}, which comes from the change in the number of polar modes between fixed points, is the mixed anomaly between the gauge symmetry and $\U(1)_t$ of Section~\ref{sec:borel}. On a single vertex of weight $-p$, it is canceled by the powers of $t$ of the theta function, so that the total $\U(1)_t$ charge in a sector does not depend on $m$.

\item \emph{Higher rank.} For a simple group $G_\bC$ the computation goes root by root. At the fixed point $s^m$, with $m$ a cocharacter of $T$, the character of the functions on $\cY$, without the Cartan part, is
\begin{equation}\label{eq:YcharG}
\chi_m(z)=c\,t^{-(2\rho,m)}\prod_{\alpha>0}\big(1-q^{-(\alpha,m)}z^{-\alpha}\big)\,\frac{(q^{(\alpha,m)}z^{\alpha}/t;q)_\infty}{(q^{(\alpha,m)+1}tz^{\alpha};q)_\infty}\,,
\end{equation}
with $c=t^{-|R_+|/2}$ in zeta-function regularization, $|R_+|$ being the number of positive roots. For $\mathrm{SL}(3,\bC)$ the positive roots are $\alpha_1$, $\alpha_2$ and $\alpha_1+\alpha_2$, and at the base point $m=0$ the character is, with $z_1=z^{\alpha_1}$ and $z_2=z^{\alpha_2}$,
\[
\begin{aligned}
&t^{-3/2}\prod_{\alpha\in\{\alpha_1,\alpha_2,\alpha_1+\alpha_2\}}\big(1-z^{-\alpha}\big)\,\frac{(z^{\alpha}/t;q)_\infty}{(qtz^{\alpha};q)_\infty}\\
&\qquad=t^{-3/2}\Big(1-\frac1{z_1}\Big)\Big(1-\frac1{z_2}\Big)\Big(1-\frac1{z_1z_2}\Big)\,\frac{(z_1/t;q)_\infty\,(z_2/t;q)_\infty\,(z_1z_2/t;q)_\infty}{(qtz_1;q)_\infty\,(qtz_2;q)_\infty\,(qtz_1z_2;q)_\infty}\,,
\end{aligned}
\]
with the coupling $t^{-(2\rho,m)}$ at the other fixed points.
\item \emph{Higher genus.} For a Rozansky--Witten model whose target $X$ is the Higgs branch $T^*V/\!\!/\!\!/G$ of a 3d $\cN=4$ gauge theory, the contribution of a handle at a fixed point $p$ is the $K$-theoretic Euler class $\Lambda_{-1}T_p^\vee X$ of the virtual tangent space $T_pX=V+tV^\vee-\mathfrak g-t\mathfrak g^\vee$, which is the inverse of the character of the functions on $T_pX$. The virtual tangent space of $\cY$ at the origin $s^0=1$ has this form, though with the infinite-dimensional $V=T_{s^0}\mathrm{Gr}$ and $\mathfrak g=\mathfrak n(\!(s)\!)$. So a handle is expected to contribute the inverse of \eqref{eq:Ychar} at $m=0$, leading to the total factor $(z-z^{-1})^{2-2g}\Phi(z)^{1-g}$. However, there are also other fixed points $s^m$ with $m>0$, and the $t^{2m}$ factors associated with these shift the coupling to $\U(1)_t$, giving $\tilde d_v=d_v-2+2g_v$ in the theta function. 
\end{itemize}

\subsection{The boundary modules}\label{sec:boundarymodules}

What cannot yet be obtained from $\cY$ alone is the theta function associated with the WZW model at the boundary \eqref{eq:refinedtheta}.
The first step in deriving it geometrically would be to realize the boundary states as sections of a line bundle on a semi-infinite flag variety. 

Since $\cT$ is the cotangent bundle of the affine Grassmannian $\mathrm{Gr}=G_\bC(\!(s)\!)/G_\bC[[s]]$, the reduction $\cY$ is, formally, the cotangent bundle of $N(\!(s)\!)\backslash\mathrm{Gr}$, and dividing also by the residual group $T[[s]]$ replaces the base by the double quotient
\begin{equation}\label{eq:doublequotient}
N(\!(s)\!)\,T[[s]]\backslash G_\bC(\!(s)\!)/G_\bC[[s]]\,.
\end{equation}
Under $g\mapsto g^{-1}$ this is the quotient $G_\bC[[s]]\backslash\mathrm{Fl}^{\infty/2}$ of the semi-infinite flag variety
\begin{equation}\label{eq:semiinfflag}
\mathrm{Fl}^{\infty/2}=G_\bC(\!(s)\!)/N(\!(s)\!)\,T[[s]]
\end{equation}
by the arc group.

To describe a line bundle over $\mathrm{Fl}^{\infty/2}$ associated with the theta function, we should equivalently describe a one-dimensional representation of $N(\!(s)\!)\,T[[s]]$, or more precisely of its pre-image in the central extension of $G_\bC(\!(s)\!)$. 

For a vertex of weight $-p$, the center acts with level $p$, $N(\!(s)\!)$ and the elements of $T[[s]]$ equal to $1$ at $s=0$ act trivially, $T$ acts by a weight $z^{\ell_0}$ with $\ell_0\equiv a$ modulo $2p$, and $\U(1)_t$ acts trivially on $\mathrm{Fl}^{\infty/2}$ but on the fiber as $z\mapsto t^{1/p}z$ (i.e.~same as $T$ but with the charge $\ell_0/p$ required by the mixed term in \eqref{eq:CSterms}). 

Equivalently, this corresponds to a module of the loop group $T(\!(s)\!)$ of the torus. This group normalizes $N(\!(s)\!)$, so it acts on $\mathrm{Fl}^{\infty/2}$ from the right, and its orbit through the base point contains the fixed points $s^m$. Inducing the one-dimensional representation from $T[[s]]$ to the Heisenberg group of $T(\!(s)\!)$ at level $p$ gives the module $\bV_a$
of the boundary $\U(1)$ WZW model of Section~\ref{sec:boundarytheta} with momenta $\ell\in2p\bZ+a$, on which $\U(1)_t$ acts with charge $\ell/p$. Its character
\begin{equation}\label{eq:latticemodule}
\frac{1}{(q;q)_\infty}\sum_{\ell\in2p\bZ+a}q^{\frac{\ell^2}{4p}}\,t^{\frac{\ell}{p}}\,z^\ell
\end{equation}
is $t^{2/p}$ times the theta function $\Theta_a^p(q,t)$ of \eqref{eq:refinedtheta} for a single vertex of weight $-p$, divided by $(q;q)_\infty$, and for $a=0$ the module is the vacuum module.

This perspective also answers the questions raised in \cite{Gukov:2020lqm} about the interpretation of the label $a$ from the point of view of Higgs bundles.

This module can be used to give an interpretation of our results in the arc model of the disk as the graded Euler characteristic of a relative Lie algebra (co)homology. For the Dirichlet boundary condition one takes the following relative cohomology 
\begin{equation}\label{eq:arcDirichlet}
H^\bullet\Big(\mathfrak g[[s]],\mathfrak g;\;L_p(\lambda)\otimes\mathrm{Sym}\big((\mathfrak g[[s]]\,ds)^*\big)\Big)\,,
\end{equation}
where $L_p(\lambda)$ is the integrable module of level $p$ and highest weight $\lambda$ and is tensored with the functions $\mathrm{Sym}\big((\mathfrak g[[s]]\,ds)^*\big)$ on the Higgs field. For $p>0$ the higher cohomology of \eqref{eq:arcDirichlet} vanishes \cite[Theorem~E]{FGT}, so that only the $\mathfrak g[[s]]$-invariants contribute.

For the vacuum module at level one this gives the prediction \eqref{eq:S3product}, and at level $p$ it gives the Neumann blocks up to a change of basis. 

For the Borel boundary condition, the integrable module is replaced by a module $\bV^{\mathfrak b}_a$ of Verma type of the affine Borel algebra. It is induced from $\mathfrak b[[s]]$ acting on the lattice $\bC[2p\bZ+a]$, with $\mathfrak n[[s]]$ and $s\,\mathfrak t[[s]]$ acting trivially, $\mathfrak t$ by the momenta $\ell$ and $\U(1)_t$ with charge $\ell/p$, and twisted by the character $-z^{-2}$. Its Heisenberg part, generated by the modes of $\mathfrak t(\!(s)\!)$, is the module $\bV_a$ above twisted by the same character. As the modes of $\mathfrak n\otimes s^{-1}\bC[s^{-1}]$ contribute $1/(qz^2;q)_\infty$, the character of $\bV^{\mathfrak b}_a$ is
\begin{equation}\label{eq:VbChar}
\mathrm{ch}\,\bV^{\mathfrak b}_a=-\frac{z^{-2}}{(q;q)_\infty\,(qz^2;q)_\infty}\sum_{\ell\in2p\bZ+a}q^{\frac{\ell^2}{4p}}\,t^{\frac{\ell}{p}}\,z^\ell\,.
\end{equation}
As a module of $\mathfrak b[s^{-1}]$, each lattice sector of $\bV^{\mathfrak b}_a$ is induced from $\mathfrak b$, and the complex is now the \textit{homology} of $\mathfrak b[s^{-1}]$ relative to the Cartan subalgebra $\mathfrak t$,
\begin{equation}\label{eq:arcBorel}
H_\bullet\big(\mathfrak b[s^{-1}],\mathfrak t;\;\bV^{\mathfrak b}_a\otimes\cA_{\mathfrak n}\big)\,,
\end{equation}
with the $\mathfrak b[s^{-1}]$-module
\begin{equation}\label{eq:An}
\cA_{\mathfrak n}=\mathrm{Sym}\big(\mathfrak n\otimes s^{-1}\bC[s^{-1}]\big)\otimes\Lambda^\bullet\big(\mathfrak n\otimes s^{-1}\bC[s^{-1}]\,ds\big)\,,
\end{equation}
on which $\mathfrak b[s^{-1}]$ acts by the adjoint action and $\U(1)_t$ with weight $1$ on the first factor and $-1$ on the second. Its generators correspond to the boundary modes of the components $\phi_+$ (Neumann) and $\phi_-$ (Dirichlet) of the adjoint chiral multiplet, with their charges. By the residue pairing, the first factor is the algebra of functions on $\mathfrak n_-[[s]]\,ds$.
The graded Euler characteristic is then the Borel block \eqref{eq:lens}, as we will explain in more detail in the next subsection.

Therefore, on the Higgs-bundle side, the Neumann blocks come from integrable modules and the Borel blocks from modules of Verma type. Interestingly, in the second case, the higher homology does not vanish \cite{AInote}.

\subsection{\texorpdfstring{$\hat Z$}{Ẑ} from the arc model}

Now we can compute the Euler characteristic of \eqref{eq:arcBorel} and verify that it indeed reproduces the refined $\hat Z$ for $L(p,1)$ by assembling the ingredients in the right way. 

The graded Euler characteristic of \eqref{eq:arcBorel} is the constant term in $z$ of the product of three factors: 
\begin{itemize}
    \item the ghosts $(q;q)_\infty(z^2;q)_\infty$ of the relative homology, from $\mathfrak t\otimes s^{-1}\bC[s^{-1}]$ and $\mathfrak n\otimes\bC[s^{-1}]$;
    \item the character \eqref{eq:VbChar} of $\bV^{\mathfrak b}_a$;
    \item and the character $(z^2/t;q)_\infty/(qtz^2;q)_\infty$ of $\cA_{\mathfrak n}$.
\end{itemize}
 Putting them together gives 
 \begin{equation}
     -(z-z^{-1})^2\,\Phi(z)\sum_{\ell}q^{\ell^2/4p}\,t^{\ell/p}\,z^\ell,
 \end{equation} 
 which is the integrand of \eqref{eq:refinedint} for a single vertex of weight $-p$ up to the constant $-t^{2/p}$,
\begin{equation}\label{eq:arcindex}
\chi\Big(H_\bullet\big(\mathfrak b[s^{-1}],\mathfrak t;\;\bV^{\mathfrak b}_a\otimes\cA_{\mathfrak n}\big)\Big)=-\,t^{\frac2p}\,q^{\frac{3-p}{4}}\,\hat Z_a\big(L(p,1);q,t\big)\,,
\end{equation}
for every $p$ and $a$.\footnote{Notice that the prefactor $-\,t^{\frac2p}\,q^{\frac{3-p}{4}}$ can be canceled by some choice of conventions, either on the $T[M_3]$ side or on the Higgs side. For example, if we want to keep all our conventions for the refined integral, we can on the Higgs side shift the weights of $\bV^{\mathfrak b}_a$ under the two U(1)'s to cancel the powers of $q$ and $t$, and then shift its homological degree to cancel the minus sign.}

The factors of this Euler characteristic correspond one by one to those of the half index of $T[L(p,1)]$ with the Borel boundary condition of Section~\ref{sec:borel}, as listed below: 
\begin{center}
\renewcommand{\arraystretch}{1.4}
\newcolumntype{M}[1]{>{\begin{minipage}[c]{#1}\raggedright\strut}c<{\strut\end{minipage}}}
\begin{tabular}{M{0.24\textwidth}|M{0.11\textwidth}|M{0.27\textwidth}|c}
\raggedright fields of $T[L(p,1)]$ & \raggedright boundary condition & \raggedright arc model \eqref{eq:arcBorel} & factor\tabularnewline
\hline\hline
\raggedright vector multiplet $V_0$ & \raggedright Neumann & \raggedright ghosts of $\mathfrak t\otimes s^{-1}\bC[s^{-1}]$ & $(q;q)_\infty$\tabularnewline
\hline
\raggedright vector multiplet $V_+$ & \raggedright Dirichlet & \raggedright modes of $\mathfrak n\otimes s^{-1}\bC[s^{-1}]$ in $\bV^{\mathfrak b}_a$ & $1/(qz^2;q)_\infty$\tabularnewline
\hline
\raggedright vector multiplet $V_-$ & \raggedright Dirichlet & \multirow{2}{\linewidth}{\raggedright ghosts of $\mathfrak n\otimes\bC[s^{-1}]$ and the twist of $\bV^{\mathfrak b}_a$} & \multirow{2}{*}{$-z^{-2}(z^2;q)_\infty$}\tabularnewline
\cline{1-2}
\raggedright boundary Fermi multiplet $\Gamma$ & \centering --- & & \tabularnewline
\hline
\raggedright chiral multiplet $\phi_+$ & \raggedright Neumann & \multirow{2}{\linewidth}{\raggedright $\cA_{\mathfrak n}$ \eqref{eq:An}}
& \multirow{2}{*}{$(z^2/t;q)_\infty/(qtz^2;q)_\infty$}\tabularnewline
\cline{1-2}
\raggedright chiral multiplet $\phi_-$ & \raggedright Dirichlet & & \tabularnewline
\hline
\raggedright boundary $\U(1)$ WZW model & \centering --- & \raggedright lattice part of $\bV^{\mathfrak b}_a$, up to the constant $t^{2/p}$ & $\Theta_a^p/(q;q)_\infty$\tabularnewline

\end{tabular}
\end{center}
In particular, the Fermi multiplet, together with the Dirichlet component of the vector multiplet along $\mathfrak n_-$, accounts for the ghosts of $\mathfrak n\otimes\bC[s^{-1}]$, up to the twist of $\bV^{\mathfrak b}_a$ by $-z^{-2}$. One can also incorporate the contribution of the Cartan component $\phi_0$ by changing $\cA_{\mathfrak n}$ into
\begin{equation}\label{eq:Ab}
\cA_{\mathfrak b}=\mathrm{Sym}\big(\mathfrak b\otimes s^{-1}\bC[s^{-1}]\big)\otimes\Lambda^\bullet\big(\mathfrak n\otimes s^{-1}\bC[s^{-1}]\,ds\big)\,,
\end{equation}
with Cartan modes added.

When $M_3=S^3$ (i.e.~$p=1$), the Euler characteristics for the two boundary conditions are products and can be compared explicitly.

Let 
\begin{equation}
    \Pi_{\rm N}(x)=\frac1{(x;q)_\infty}\quad \text{and}  \quad \Pi_{\rm D}(x)=(q x^{-1};q)_\infty.
\end{equation}
The subscripts reflect the fact that they are half indices of a chiral multiplet of weight $x$ with Neumann and Dirichlet boundary conditions.

The refined invariant for $S^3$ is
\begin{equation}\label{eq:S3Dirichlet}
\hat Z(S^3;q,t)=q^{\frac12}\,\frac{(q^{-1}t^{-2};q)_\infty}{(t^{-1};q)_\infty}=q^{\frac12}\,\frac{\Pi_{\rm D}(q^2t^2)}{\Pi_{\rm D}(qt)}\,.
\end{equation}
For the Dirichlet boundary condition, the vacuum module at level one gives, by the results of \cite{FGT}, the prediction \eqref{eq:S3product}. More explicitly, the functions on the Hitchin base of the formal disk are generated by the modes of $\mathrm{Tr}\,\varphi^2$, of weights $q^{n+2}t^2$ with $n\ge0$, leading to $\Pi_{\rm N}(q^2t^2)$ (or $\Pi_{\rm N}(q^2t^2)/\Pi_{\rm N}(qt)$ without the Cartan part).

 Comparing with \eqref{eq:S3Dirichlet}, $\mathrm{Tr}\,\varphi^2$ and the Cartan mode now satisfy Dirichlet instead of Neumann boundary conditions.

\subsection{Gluing two hemispheres}\label{sec:hemispheres}

The index of $T[M_3]$ on $S^2\times_qS^1$ factorizes into contributions of the two hemispheres, blocks and ``anti-blocks,'' which see $M_3$ with the opposite orientation. 

Therefore, one expects that, in simple cases such as $L(p,1)$, one should be able to produce the gluing formula from two copies of the geometry of $\cY$ together with the boundary module. However, it is not a priori clear what the right boundary condition(s) for the two hemispheres is (are).

For $p\ge1$ and $\lambda\in\{0,2,\ldots,2\lfloor p/2\rfloor\}$, let $M_\lambda(q,t)$ be the graded Euler characteristic of \eqref{eq:arcDirichlet} (to which only the $\mathfrak g[[s]]$-invariants $H^0$ contribute).
For $p=1$, we have $M_0=1/(q^2t^2;q)_\infty$. Then the mirror image $M_\lambda(q^{-1},t^{-1})$ is defined term by term.
\begin{proposition}\label{prop:sphere}
The superconformal index of $T[L(p,1)]$ for $G=\SU(2)$ given in \cite{Gukov:2017kmk} can be decomposed as
\begin{equation}\label{eq:sphere}
I_p(q,t)=\sum_{\lambda}M_\lambda(q,t)\,M_\lambda(q^{-1},t^{-1})\,,
\end{equation}
and the topologically twisted index in \cite{Gukov:2017kmk} is $\sum_\lambda M_\lambda(q,t)M_\lambda(q^{-1},t)$, which equals $1-t^3$ for $p\ge3$, $1-t^4$ for $p=2$ and $(t^2/q;q)_3$ for $p=1$.
\end{proposition}
\noindent The same decomposition holds for every simple, simply connected $G$, with the twisted index being again the Poincar\'e polynomial of $G$ for $p\ge2h^\vee-1$ \cite{AInote}. 

So the gluing of the two hemispheres is diagonal in the integrable modules of the boundary loop group. The blocks enter through a change of basis---the Neumann blocks of $L(p,1)$ are combinations of the $M_\lambda$ with string functions of $\hat{\mathfrak{sl}}(2)_p$ as coefficients. For the other hemisphere we observe that the one-chamber blocks \eqref{eq:refinedint} of $\overline{L(p,1)}$, represented by the chain of $p-1$ vertices of weight $-2$,
are the anti-blocks of \cite{Gukov:2017kmk}. 

Therefore, the two hemispheres appear to have different boundary conditions, as we have Neumann blocks of $M_3$ on one side and Borel-type blocks of $\overline{M_3}$ on the other. It would be interesting to understand whether this is a general phenomenon.

\subsubsection*{Poincar\'e sphere}

Can one generalize the homological-block decomposition of Proposition~\ref{prop:sphere} to 3-manifolds other than $L(p,1)$? This seems difficult as there is no description yet of the analogue of $M_\lambda$ in terms of the geometry of $\cY$ and boundary modules. However, we share the observation below that seems to give three blocks and anti-blocks, which we label by $\{+,-,\sigma\}$ (i.e.~simple objects in the Ising fusion category).

For the Poincar\'e sphere, only one orientation has a negative-definite plumbing, and we will obtain the blocks via solutions of the $q$-difference equation. Let
\begin{equation}\label{eq:isingM}
M_\pm(q,t)=\sum_{j\ge0}(qt)^{2j}\,\frac{(\mp q^{1/2};q)_j}{(q;q)_{2j}}\,,\qquad M_\sigma(q,t)=\sum_{j\ge0}(qt)^{2j+1}\,\frac{(-q;q)_j}{(q;q)_{2j+1}}\,,
\end{equation}
whose mirror images, defined term by term with $q^{1/2}\mapsto q^{-1/2}$, are
\begin{equation}\label{eq:isingMmirror}
M_\pm(q^{-1},t)=\sum_{j\ge0}(\pm1)^jq^{\frac{j(3j-2)}{2}}\frac{(\mp q^{1/2};q)_j}{(q;q)_{2j}}\,t^{2j}\,,\qquad
M_\sigma(q^{-1},t)=-\sum_{j\ge0}q^{\frac{j(3j+1)}{2}}\frac{(-q;q)_j}{(q;q)_{2j+1}}\,t^{2j+1}\,.
\end{equation}
Then
\begin{equation}\label{eq:ising}
\begin{aligned}
S_{\Sigma(2,3,5)}(q,t)=\frac{1}{(t^{-1};q)_\infty}\Big[&\tfrac12(-q^{1/2};q)_\infty\,M_+(q^{-1},t^{-1})+\tfrac12(q^{1/2};q)_\infty\,M_-(q^{-1},t^{-1})\\
&+(-q;q)_\infty\,M_\sigma(q^{-1},t^{-1})\Big].
\end{aligned}
\end{equation}
The coefficients $(\mp q^{1/2};q)_\infty$ and $(-q;q)_\infty$ are the characters of a free fermion in the Neveu--Schwarz and Ramond sectors, i.e.~combinations of the three characters of the Ising model, and they play the role of the string functions for integrable modules. The three functions $M_i(q^{-1},t^{-1})/(t^{-1};q)_\infty$ form a basis of solutions of \eqref{eq:rec235}, and the coefficient of $t^n$ in $M_i(q^{-1},t)$ is, up to a sign and a power of $q$, a finitized Ising character of size $n$ divided by $(q;q)_n$. Namely, the numerators $(\mp q^{1/2};q)_{n/2}$ ($n$ even) and $(-q;q)_{(n-1)/2}$ ($n$ odd) are the polynomials of \cite{Melzer:1993zk}, which tend to the characters $(\mp q^{1/2};q)_\infty$ and $(-q;q)_\infty$ as $n\to\infty$.
 
The $M_i$ then satisfy the identity
\begin{equation}\label{eq:isinggluing}
1=\tfrac12\big[M_+(q,t)\,M_+(q^{-1},t)+M_-(q,t)\,M_-(q^{-1},t)\big]+M_\sigma(q,t)\,M_\sigma(q^{-1},t)\,.
\end{equation}
Interpreting it along the lines of Proposition~\ref{prop:sphere}, the gluing is again diagonal, and the twisted index is predicted to equal 1 for the Poincar\'e sphere.

In the remainder of this section, we attempt to find geometric interpretations of the two remaining ingredients of the refined $\hat Z$ invariant, one is the dressed Wilson line, while the other is the edge factor $\tilde K$ associated with the $S$-duality wall theory in $T[M_3]$.

\subsection{Wilson lines and Macdonald polynomials}\label{sec:higgswilson}

The Macdonald polynomials $P_\lambda(z;q,\mathsf t)$ that implement dressed Wilson lines in Section~\ref{sec:wilson} and Appendix~\ref{app:wilsonUV} can also be seen on the Higgs-bundle side. We will first work with the Dirichlet boundary condition, where the space of states of the solid torus is the equivariant $K$-theory of the stack of Higgs fields on the formal disk, 
\begin{equation}\label{eq:Kdisk}
K_{\U(1)_q\times\U(1)_t}\big(\mathfrak g_\bC[[s]]\,ds\,/\,G_\bC[[s]]\big)\cong R(G)[q^{\pm1},t^{\pm1}]\,,
\end{equation}
with a basis given by the evaluation bundles $V_\lambda\otimes\mathcal O$. 

Its Euler pairing $\chi\big(\mathrm{RHom}_{G_\bC[[s]]}(f,g)\big)$ is (up to a factor) the constant term of
\[
f(z^{-1})\,g(z)\,\Delta(z)
\]
with the Macdonald weight \eqref{eq:Delta} \cite{FGT}.

\paragraph{Bare and dressed lines.}

The bare Wilson line along the core of $D^2\times_qS^1$, the trace of the holonomy in $V_\lambda$, acts on \eqref{eq:Kdisk} by tensoring with $V_\lambda\otimes\mathcal O$ (i.e.~by multiplication with the character $s_\lambda$), whereas 't~Hooft lines act by Hecke modifications of the Higgs bundle at the center of the disk. This is given by convolution with the corresponding piece of the BFN ``raviolo'' space for the pair $(G,\mathfrak g)$ \cite{Braverman:2016wma}. 

Localizing at the fixed points, the Higgs modes killed by a minuscule modification give the factors $1-\mathsf t\,x_j/x_i$, and for $G=\mathrm{GL}_n$ and the minuscule coweight $(1^r,0^{n-r})$ the Hecke operator is
\begin{equation}\label{eq:heckemacdonald}
(H_rf)(x)=\sum_{|I|=r}\;\prod_{i\in I,\,j\notin I}\frac{1-\mathsf t\,x_j/x_i}{1-x_j/x_i}\;f\big(q^{-1}x_I,\,x_{\bar I}\big)\,,
\end{equation}
where $q^{-1}x_I$ means that the variables $x_i$ with $i\in I$ are multiplied by $q^{-1}$. 

Up to a power of $\mathsf t$, this is Macdonald's difference operator with parameters $(q^{-1},\mathsf t^{-1})$, so the joint eigenbasis of the Hecke operators consists of the Macdonald polynomials $P_\lambda(x;q,\mathsf t)$. 

At $t=1$, they reduce to the characters $s_\lambda$ of the bare Wilson lines, while, for $t\ne1$ and $\lambda$ not minuscule, the bare Wilson lines are neither eigenstates of the 't~Hooft lines nor orthogonal for the Euler pairing, and one should instead use the dressed Wilson lines, realized by M2-branes that end on a non-dynamical ``conormal fivebrane.'' 

Now the question is how to realize the dressed Wilson line as a geometric object on the side of Higgs bundles.

\paragraph{The ``Macdonald Koszul complex.''}

Following the discussion in Appendix~\ref{app:wilsonUV}, the endpoints of $n$ M2-branes give the degree-$n$ part $\bW_n$ of the Koszul complex of $\varphi$ acting on $Q\in V[[s]]$, with $V$ the doublet,
\begin{equation}\label{eq:Kn}
\bW=\Big(\cO\big(\mathfrak g_\bC[[s]]\,ds\times V[[s]]\big)\otimes\Lambda^\bullet\big((V[[s]]\,ds)^\vee\big),\;d\Big)\,,\qquad d\eta=\eta(\varphi\cdot Q)\,,
\end{equation}
where the degree counts both $Q$ and the Koszul generators $\eta\in(V[[s]]\,ds)^\vee$. In other words, $\bW_n$ is the degree-$n$ part of the functions on the derived zero locus of $\varphi\cdot Q$, and its class in \eqref{eq:Kdisk} is $\frac{(\mathsf t;q)_n}{(q;q)_n}P_n(x;q,\mathsf t)$. 

Since $\cT/G_\bC(\!(s)\!)=\mathfrak g_\bC[[s]]\,ds/G_\bC[[s]]$ by \eqref{eq:Tmodel}, this $G_\bC[[s]]\times\U(1)_q\times\U(1)_t$-equivariant complex is the same as a $G_\bC(\!(s)\!)\times\U(1)_q\times\U(1)_t$-equivariant complex of sheaves on $\cT$, so that the dressed Wilson line gives an object on $\cT$. Inserting the level-one boundary module of Section~\ref{sec:boundarymodules}, its Gaussian evaluated at the joint spectrum of the Hecke operators gives the eigenvalues of $T$, and the pairing of two such states gives the refined $S$-matrix and Hopf link, as in Cherednik's difference Macdonald--Mehta identity \cite{Cherednik:1997dmm}.

\paragraph{On the Borel disk.} As the Wilson line is inserted at the center of the disk, one should expect that the moduli space $\cY$ of Higgs bundles on the Borel disk admits the same description. In other words, the natural candidate for the object representing the dressed line on $\cY$ is again the Koszul complex $\bW_n$ of the M2-brane defect above in \eqref{eq:Kn}. 

\begin{conjecture}\label{conj:object}
The complexes $\bW_n$ are eigen-objects of the spherical Hecke functors, and their pullbacks to the Borel disk $\cY$ represent the dressed Wilson lines.
\end{conjecture}

One can verify this at the level of equivariant K-theory classes. Indeed, in the virtual localization of the Hecke correspondences at the fixed points $s^m$ of $\cY$, one keeps the excess factor of the mode of the Higgs field along $\mathfrak n_-$ that the modification kills. The resulting operator is \eqref{eq:heckemacdonald} with its coefficients evaluated at $q^{-m}x$, so that the pullbacks of the $P_\lambda$ to $\cY$ are again Hecke eigenclasses. 

Also, in the pairing at a single vertex, moving between neighboring fixed points produces the factors $t^{-2m}$ of \eqref{eq:Ychar}, so that Macdonald's operator is self-adjoint only up to the factors $t^{\mp1}$ multiplying its two shifts. This is related to the mixed anomaly discussed in Section~\ref{sec:boundaryanomaly}. 

Notice that the factor $\frac{(\mathsf t;q)_n}{(q;q)_n}$ in its class comes from differential forms on $\mathrm{Sym}^n\bC$, the positions of the $n$ endpoints of the M2-branes, and does not change the Hecke eigenvalues. Therefore, one can try to define a ``normalized version'' of $\bW_n$, which seems to be closely related to the categorification of Macdonald polynomials by Kato, Khoroshkin and Makedonskyi \cite{Kato:2021kkm}. 

Under Koszul duality, which pairs $\mathfrak g[s]\xi$ ($\xi$ odd, $\xi^2=0$) with the linear coordinates of the Higgs field, $\bW_n$ corresponds to the super-symmetric power $\mathrm{Sym}^n(V[s,\xi])$ of $V[s,\xi]=V\otimes\bC[s,\xi]$, whose supercharacter (degrees in $s$ and $\xi$ counted by $q$ and $-\mathsf t$ \cite[Sec.~5.1]{Kato:2021kkm}) is again $\frac{(\mathsf t;q)_n}{(q;q)_n}P_n$. Its highest-weight space is the algebra $\mathrm{Sym}^n(\bC[s,\xi])$ of differential forms on $\mathrm{Sym}^n\bC$, which acts on it by module endomorphisms, freely over the functions by Chevalley's theorem. The fiber at the origin of $\mathrm{Sym}^n\bC$, divided further by the odd form $\sum_i\xi_i$ of the center of mass, has supercharacter $(q\mathsf t;q)_{n-1}P_n$.

We checked that it is the module of \cite[Lemma~6.34]{Kato:2021kkm} induced from their local nonsymmetric Macdonald module of weight $n$ for $n\le4$. This is the local version of their complex $\mathrm{PM}_n$, whose character is proportional to $P_n$ \cite[Cor.~5.12]{Kato:2021kkm}. In this sense $\bW_n$ is a global version of their objects that keeps the positions of the endpoints.

\subsection{A candidate for the \texorpdfstring{$S$}{S}-wall}\label{sec:swall}

Although the rest of the refined integral \eqref{eq:refinedint} determines the edge factor $\tilde K$ by invariance under the plumbing moves, it would still be useful to directly obtain the latter from the geometry of $\cY$. In particular, this is needed in order to categorify $\hat Z$ via the Higgs-bundle side in the path that we have followed so far.

It is expected to come from the $S$-transformation on the $T^2$ Hilbert space in the Rozansky--Witten theory, which, by a folding trick, is a boundary condition for two copies of the theory. 
One expects that the sheaf on $\cY\times \cY$ coming from this boundary condition is a certain relative Fourier--Mukai kernel in this infinite-dimensional setting, whose restriction to pairs of fixed points gives $\tilde K$. This consideration leads to a candidate for this ``edge kernel.''

\begin{conjecture}\label{conj:swall}
The edge kernel on $\cY\times\cY$ is, over the locus where $\varphi_u$ is regular semisimple, the Poincar\'e line bundle of the two eigenline bundles, that is, the classical limit of the Langlands kernel of \cite{DonagiPantev:2012} restricted to the Borel-reduced spaces, extended over the discriminant by quasimaps as in Drinfeld's compactification.
\end{conjecture}
\noindent The support of the kernel lies over $\mathrm{Tr}\,\varphi_u^2=\mathrm{Tr}\,\varphi_v^2$, as expected from the F-terms of \eqref{eq:Wedge}.

We give some supporting evidence of this conjecture in \cite{AInote}, but one ingredient missing is the differential on the complex obtained from the proposed edge kernel, as the natural one turns out to \textit{not} lead to a categorification of $\hat Z$ invariant under Neumann moves. 

\section{Categorification of $\hat Z$ via BPS states}\label{sec:categorification}

We mostly restrict ourselves to numerical invariants in this work, but, as we have just seen,
a categorification of $\hat Z$ for lens spaces is already available as a relative homology, while extending it to general plumbed manifolds requires a better understanding of the ``edge kernel.'' This point appears to be related to the modification made concerning the edge theory---it is not just the $T[\SU(2)]$ theory or its mass deformation, but instead has a multiplier field together with a superpotential.

Given the rather concrete description of the edge theory together with the boundary conditions on $D^2$, one way to find the correct differential is to incorporate these additional ingredients to modify the complex and differential obtained from geometry naively. 

In this section, while we will not be able to give a precise geometric translation for the edge theory, we will propose a complex with a differential inspired by the spectrum of BPS states in our description of the $T[M_3]$ theory.

\subsection{The complex}\label{sec:catcomplex}

Let $\Gamma$ be a
plumbing tree for $M_3$ with $s$ vertices, linking matrix $M$ and degrees $d_v$, and let $\tilde d=(d_v-2)_v$ as before, but now we can finally drop the condition that $M$ is negative definite, as long as we are willing to allow the categorification to involve infinite-dimensional vector spaces. 

What we are interested in are BPS boundary local operators of $T[M_3]$ with the boundary condition of Borel type. One can alternatively view them as the $Q$-cohomology associated with the holomorphic-topological twist of the $D^2$ Hilbert space \cite{GaddeGukovPutrov:2013walls,YoshidaSugiyama:2014,Dimofte:2017tpi,Costello:2020ndc}.

Given a UV Lagrangian description, a good starting point is the BPS spectrum of the individual multiplets. These include bosons in multiplets with Neumann boundary conditions and fermions of those with Dirichlet ones, with towers of states labeled by momentum modes $j\ge 0$. They can be thought of as modes in the expansion $\phi(s)=\sum_j\phi_js^j$ on the boundary circle, but the BPS condition also allows one to view $s$ as the holomorphic coordinate of the disk (hence only non-negative modes for boundary degrees of freedom associated with bulk fields). 

Each generator at a vertex $v$, or at the end $v$ of an edge $e$, carries the $\U(1)_v$ fugacity $w_v=z_v^2$, and has the internal $\U(1)_q\times\U(1)_t\times\U(1)_v$ weight and homological degree $r$, expected to be given by the R-charge, summarized in the table below:
\begin{equation}\label{eq:catgen}
\begin{array}{c|c|c|c}
\text{generator}&\text{weight}&\text{R-charge}&\text{origin}\\
\hline
\lambda_v&w_v&-1&\text{$\Gamma$}\\\hline
\psi_{v,j\ge0}&q^jt^{-1}w_v&-1&\phi_{v,-}\\
b_{v,j\ge0}&q^{j+1}t\,w_v&2&\phi_{v,+}\\\hline
A_{e,v,j\ge0}&q^jt^{-1}w_v&0&X_{e,+}\\
\eta_{e,v,j\ge1}&q^jw_v&1&Q_2\\
B_{e,v,j\ge1}&q^jt\,w_v&2&\tilde Q_2\\
\nu_{e,v,j\ge1}&q^jt\,w_v&1&X_{e,-}\\\hline
C_{k\ge1}&q^kt&2&\sum_v\phi_{v,0}
\end{array}
\end{equation}
They respectively have the following origins:
\begin{itemize}
    \item $\lambda_v$ are modes of the Weyl fermion in the boundary Fermi multiplet $\Gamma$. 
    \item $b_v$ and $\psi_v$ come from the components $\phi_{v,+}$ and $\phi_{v,-}$ of the adjoint chiral multiplet.
    \item Two of the four edge generators $A,\nu$ come from the multiplier/flip fields $X_{e,+}$ and $X_{e,-}$.
    \item The other two edge generators $ \eta,B$, come from the chirals $Q_2$ and $\tilde Q_2$ in the ``electron hypermultiplet'' from the edge theory. 
    \footnote{    
    Notice that the interpretation of generators in terms of fields is different at the two ends of the edge, as the self-duality is a non-Lagrangian phenomenon. At the other end $u$, $A_{e,u}$ can be interpreted as the modes of the raising monopole operator $(\mu_C)_+$ and $\eta_{e,u}$ those of the fermion of $\Phi_c$ with vortex attachment, so that $n$ factors $A_{e,u}$ or $\eta_{e,u}$ carry vortex number $n$ as in \eqref{eq:edgehalf}.}
    \item The $C_k$ are not associated with a vertex but with the diagonal combination of the Cartan components of the adjoint chiral multiplets at all vertices.
\end{itemize}

We do not include the other neutral modes in the table, as our proposed differential will eliminate them pairwise in the end.

For every edge $e$, with $x$-end $u$ and $y$-end $v$, we require the vectors $(A_{e,u},\eta_{e,u},B_{e,u})(s)$ and $(A_{e,v},\eta_{e,v},B_{e,v})(s)$ to be proportional. This amounts to imposing the following set of equations,
\begin{equation}\label{eq:catrel}
A_{e,u}\,\eta_{e,v}-\eta_{e,u}A_{e,v}=\eta_{e,u}\,\eta_{e,v}=A_{e,u}B_{e,v}-B_{e,u}A_{e,v}=\eta_{e,u}B_{e,v}-B_{e,u}\,\eta_{e,v}=0\,.
\end{equation}
Intuitively, this is because the fields charged under the $\U(1)$ gauge symmetry of the edge theory vanish at the vortices (cf.~\cite{Costello:2020ndc}).

This set of generators and relations defines an algebra $\cC$,
which is graded by the charge vector $m$ (the number of generators at each vertex) and by the weights and the degree $r$ of \eqref{eq:catgen}.\footnote{Naively, one might want to use the weight $R$ under the UV R-symmetry $\U(1)_R$ of the bulk theory (e.g.~those in Section~\ref{sec:superpotential}), but this symmetry is broken by the boundary value of the chiral multiplet of the edge theory. Instead, $r$ is an ``IR R-charge'' preserved by the boundary condition and is the difference between charges of the $\U(1)_R$ and the $\U(1)$ gauge symmetry of the edge theory. Notice that as the gauge field of the wall has a Dirichlet boundary condition, this $\U(1)$ is a global symmetry at the boundary and hence can mix with R-symmetry. Also, under this preserved R-symmetry, the fermions all have odd degrees and the bosons even degrees.}

The last step before arriving at the complex is to include the boundary WZW model and impose gauge invariance. One way of achieving this is to add the boundary modes and gauge ghosts, and then pass to BRST cohomology. Instead we will do it in one go, by just working with physical degrees of freedom that are gauge-neutral.

In the present case, this is a much simpler procedure once one notices that the boundary chiral boson has a unique primary with charge $-m$ under $\U(1)^s$. Therefore, we just need to remember the quantum numbers of the chiral boson mode through $\cC$, which amounts to picking out the charge-$m$ part of $\cC$, and shifting its weights according to $(qt)^{-(\tilde d,M^{-1}m)}q^{-(m,M^{-1}m)}$.\footnote{There has been an open question about relating the two interpretations of $\hat Z$, one from counting BPS states from M2-branes, the other being the solid torus partition function. The observation here about the ``auxiliary'' role played by the boundary WZW model might be one ingredient of the solution.} Assembling all $m$ with $[m]=a$ then gives $\cC_a$, a subsector of $\cC$. 

This allows us to work with the same $\cC$ as a graded vector space, but the shift in $q$-degree, which is quadratic in $m$, does not respect its original algebra structure coming from the free fields in the UV theory. 

For negative-definite $M$, we additionally have $\cC$ being finite dimensional in each degree in $q$, while for positive-definite $M$, it can be infinite dimensional in some of the degrees.

For $\det M=0$ (which happens when $b_1(M_3)>0$), there is a subgroup of $\U(1)^s$ with a vanishing Chern--Simons level. A natural choice of boundary condition for it is still Dirichlet, for which the complex $\cC$ and the differential below remain unchanged. The chiral bosons now have the non-degenerate level $M|_H$ on a complement $H$ of $\ker M$, so that $M^{-1}$ in the weight shift is replaced by the generalized inverse of $M$ with image $H$, while the charge under $\U(1)^{b_1}$, now a boundary flavor symmetry, becomes an additional grading. 

\subsection{The differential}\label{sec:catdiff}

We propose the following differential, motivated by the superpotential and physics of the $T[M_3]$ theory.

 On the charged generators, for every edge $e$ and each of its ends $v$,
\begin{equation}\label{eq:catd}
d\psi_v=\sum_{e\ni v}A_{e,v}\,,\qquad d\nu_{e,v}=s\,b_v-B_{e,v}\,,\qquad d\eta_{e,v}=C\,A_{e,v}\,,
\end{equation}
with $C(s)=\sum_{k\ge1}C_ks^k$, and $d$ vanishes on the bosons and on $\lambda_v$, as the boundary Fermi multiplet has no E- or J-term. At the $y$-end $v$ of an edge these are the F-terms of the three charged fields with Dirichlet boundary conditions. At the $x$-end $u$, the last equation has a different origin, from the physics of vortices (cf.~Section~\ref{sec:borel}), where $\tilde Q_1$ vanishes.

With this differential, for negative-definite $M$, one can check that the graded Euler characteristic is the refined invariant,
\begin{equation}\label{eq:catchi}
\sum_r(-1)^r\,\mathrm{ch}\,H^r\big(\cC_a,d\big)=\frac{q^{\frac{\gamma-2}4}}{(qt;q)_\infty}\,\hat Z_a(M_3;q,t)\,.
\end{equation}
When $\det M=0$ but $M$ is negative semi-definite, $\cC_a$ is finite dimensional in each degree, and for zero surgery on a knot $K$ the graded Euler characteristic gives $(x^{1/2}-x^{-1/2})\Phi_K(x)$ up to a monomial \cite{AInote}.

 The fact that the proposed complex reproduces (refined) $\hat Z$ and $F_K$ is hardly a miracle, as it is largely engineered to mirror how the refined integral counts BPS states. A real test of the proposed categorification is whether the homology is invariant under Neumann moves, which, unfortunately, it turns out to not be. 

\subsubsection*{Additional differentials}

We propose to repair the topological invariance by a modification of the differential with additional terms at leaves with weight $-1$, whose physical origin is not clear at the moment but might point to dynamic aspects of $T[M_3]$ that we have overlooked. In particular, the proposed modification involves chiral bosons that we previously tried to ``absorb'' into $\cC$.

For a leaf $v$ of weight $-1$ connected via an edge $e$ to a vertex $u$ ($x$-end), the F-term differentials \eqref{eq:catd} of $\psi_v$, $\nu_{e,v}$ and $\nu_{e,u}$ remove them together with $A_{e,v}$, $b_v$ and $B_{e,u}$. What remains are 
\begin{equation}
   a=A_{e,u}\quad \text{and}\quad \alpha=s^{-1}\eta_{e,u} 
\end{equation} at $u$, and 
\begin{equation}
   \hat\eta=V(\lambda_v+\eta_{e,v})\quad \text{and}\quad \hat b=s^{-1}VB_{e,v} 
\end{equation}
at $v$. Here $V$ is the vertex operator of the ``off-diagonal'' chiral bosons of weight $t^{-1}w_u/w_v$. 

The proposed modification to the differential is to also include
\begin{equation}\label{eq:leafd}
d\hat\eta=a\,,\qquad d\alpha=\hat b+s^{-1}C\,a\,,
\end{equation}
and to replace the relations \eqref{eq:catrel} of this edge by all modes of
\begin{equation}\label{eq:leafrel}
\begin{gathered}
\hat\eta\,\partial\hat\eta\,,\qquad a\,\partial\hat\eta-\partial a\,\hat\eta\,,\qquad \hat b\,\hat\eta\,,\qquad \hat b\,\partial\hat\eta-\partial\hat b\,\hat\eta\,,\\
a\,\hat b\,,\qquad a\,\partial\hat b-\partial a\,\hat b\,,\qquad \alpha\,\hat b\,,\qquad \hat b\,\hat b\,,
\end{gathered}
\end{equation}
with $\partial=\partial_s$. These relations are preserved by $d$, and with them we find that the homology does not change when the leaf is blown down. 

There are two aspects of the proposal that are not too satisfactory. One is that the term $V\eta_{e,v}$ of $\hat\eta$ respects only the parity of $r$, leading to a homology that is only $\bZ/2$-graded. Another is that it is only invariant under the other Neumann move in a rather limited sense \cite{AInote}. These suggest that additional modifications are needed.

We hope to further study this candidate, its variants and the categorification problem in a future work. 

\section{Future directions}\label{sec:discussion}

In the introduction, we chose to highlight the expected properties of the refined invariant, but here we will instead focus on some of the unexpected observations as well as limitations, as a better understanding of these might lead to promising new directions to explore.

\paragraph{More flat connections.} At $t=1$, the $\hat Z_a$'s are closely connected to abelian flat connections, while the $q$-difference equations that the refined series satisfy in the variable $t$, and their classical limits, contain information about all irreducible flat connections together with their Chern--Simons invariants (Section~\ref{sec:difference}). It would be interesting to understand this from the point of view of resurgent and Stokes phenomena \cite{Gukov:2016njj,Chun:2017dbf,Andersen:2018khh,Garoufalidis:2020nut,Garoufalidis:2020xec}.

\paragraph{From false to mock via exact formulae.} We have seen in examples that the false and mock theta functions of a Brieskorn sphere become two specializations of one function, as in \eqref{eq:mock}. Perhaps this is not too surprising, as adding another parameter should conceptually help the analytic continuation from $|q|<1$ to the outside. However, the way this is achieved is somewhat unusual, relying on certain exact formulae that we only know in certain limited cases. We hope to better understand the physical origins of these formulae and the Bailey chains, which would shed light on various related issues discussed here.

\paragraph{Beyond negative-definite plumbings.} One might hope that refinement can help extend the definition of $\hat Z$ to a wider class of manifolds, as an additional parameter can regularize divergences. However, the refined integral does not seem to achieve this in a simple way. For the original $\hat Z$, extensions beyond negative-definite plumbings are possible with surgery formulae \cite{Gukov:2019mnk,Park:2020edg}
or a regulator \cite{Ri:2022bxf}, and the first steps toward extending the refined invariant are to follow similar strategies and to find new ones that are made possible by the additional parameter.    

\paragraph{Higher rank.} For higher rank, the one-vertex formulae extend to $\SU(N)$ and to general simple $G$, and the missing ingredient for a plumbing formula is the edge kernel $\tilde K$, the Harish-Chandra series of the Macdonald operators of type $A_{N-1}$. For $N=3$, there is a natural candidate---the half index of the $\cN=2^*$ deformation of $T[\SU(3)]$. It remains to be tested whether this choice leads to a refined integral that is invariant under the Neumann moves. 

\paragraph{Further refinements.} As our refined series are qualitatively different from other two-variable versions of $\hat Z$ such as \cite{Akhmechet:2021drb,Ri:2022bxf}, it is interesting to ask whether one can combine the refinements. One way to achieve this is to first understand the geometric meaning of the other refinements in terms of Higgs bundles or their physical meaning in terms of $T[M_3]$.

\paragraph{Boundary condition from M-theory.} The ``$a$'' label in M-theory is designed to characterize sectors of M2-brane charges. It remains to be understood why the Borel-type boundary condition together with the boundary module is the right way to separate the sectors. Revisiting the analysis in Section~\ref{sec:categorification} and lifting it to M-theory might shed light on this issue.

\bigskip

There are many other open questions, such as whether the phase factor in Conjecture~\ref{conj:radial} can be understood as a framing or gravitational anomaly, how to obtain a refined $F_K$ for hyperbolic knots, which part of the TQFT structure (cf.~\cite{Costantino:2021yfd,Jagadale:2022abr,Guicardi:2025kqo}) is compatible with the refinement,
and how to extend the two-hemisphere picture to more general $M_3$. We encourage the interested reader who has followed our journey to this point to find their own questions and problems.

\section*{Acknowledgment}

We thank J{\o}rgen E.~Andersen, Sergei Gukov, Hiraku Nakajima, Pavel Putrov, and Cumrun Vafa for illuminating discussions over the years which have served as our main source of knowledge on the subject of $\hat Z$ and Higgs bundles. We also thank the audience at the AIM workshop on ``Categorification of Verma modules and surgery formulae'' held at Caltech, Pasadena in December 2026, where this work was first presented, for their comments and feedback.

This work is partly supported by Research Grant 42125 from Villum Fonden, the Simons Collaboration on ``New Structures in Low-Dimensional Topology,'' the National Science Foundation Grant No.~DMS-2424139 while in residence at the Simons Laufer Mathematical Sciences Institute (SLMath) during the Fall 2026 semester, and the project ``Dynamics of Non-Commutative Gauge Theory'' that provides access to SDU's UCloud, where much of our computation takes place and many of our inference requests are processed.

\providecommand{\doihref}[2]{\href{#1}{#2}}
\providecommand{\arxivfont}{\tt}

\appendix
\section{Macdonald polynomials from M2-branes}\label{app:wilsonUV}

Here we give a physical derivation of the claim that the dressed Wilson line gives rise to a Macdonald polynomial in the refined integral, which we believe fills a gap in the literature by grounding the expected appearance of Macdonald polynomials in the refined BPS counting (see e.g.~\cite{Awata:2008ed,Aganagic:2011sg,Gadde:2011uv})
on an explicit derivation via half indices in quantum field theories.

\paragraph{M2-branes in $T[M_3]$.} Let $n$ M2-branes end on the fivebranes along $K_v\times S^1\subset M_3\times S^1$, at the center of $D^2$. On their other side they end on another ``probe'' M5-brane lying along the conormal bundle of $K_v$ and filling $D^2\times_qS^1$, as in the refined version of the Ooguri--Vafa setup \cite{Ooguri:1999bv,Aganagic:2011sg}, and $n$ is their charge under the $\U(1)_y$ of the probe. 

The M2-branes stretched between the original stack and the probe M5-branes give a boson and a fermion in the bifundamental representation, and in $T[M_3]$ they form a hypermultiplet at the vertex $v$, consisting of a chiral multiplet $Q$ in the doublet of $\SU(2)_v$ and $\tilde Q$ in 
the anti-doublet, coupled to the adjoint chiral multiplet $\phi$ by the $\cN=4$ superpotential $W=\tilde Q\phi Q$, as for the defect theories of \cite{Gang:2015wya}. The charges of the fields are
\begin{equation*}
\begin{array}{c|cccc}
 & \SU(2)_v & \U(1)_y & \U(1)_t & \U(1)_R\\\hline
Q & \mathbf 2 & 1 & 0 & 0\\
\tilde Q & \bar{\mathbf 2} & -1 & -1 & 0\\
\phi & \text{adj} & 0 & 1 & 2
\end{array}
\end{equation*}
and one can check that the superpotential $W$ has R-charge $2$ and is neutral under $\U(1)_t\times\U(1)_y$.

At the boundary of $ D^2\times S^1$, $Q$ satisfies a Neumann and $\tilde Q$ a Dirichlet boundary condition. Hence $W$ vanishes on the boundary, which preserves the $(0,2)$ supersymmetry without a boundary superpotential. As the Neumann component of $Q$ and the Dirichlet component of $\tilde Q$ contribute in the opposite fashion, the probe does not change the boundary anomalies.

\paragraph{Partition function.} The half index of the probe is then given by
\begin{equation}\label{eq:probe}
    \cI_{\text{probe}}=\prod_{\pm}\frac{(\mathsf t\,y\,z_v^{\pm1};q)_\infty}{(y\,z_v^{\pm1};q)_\infty}\,,
\end{equation}
which has a $y$-expansion in terms of the Macdonald polynomials
\begin{equation}\label{eq:probeexp}
\cI_{\text{probe}}=\sum_{n\ge0}y^n\,\frac{(\mathsf t;q)_n}{(q;q)_n}\,P_n(z_v;q,\mathsf t)\,.
\end{equation}

Indeed, by the $q$-binomial theorem, the coefficient of $y^n$ on the left is
\begin{equation*}
\sum_{k=0}^n\frac{(\mathsf t;q)_k\,(\mathsf t;q)_{n-k}}{(q;q)_k\,(q;q)_{n-k}}\,z_v^{n-2k}\,,
\end{equation*}
which is $(\mathsf t;q)_n/(q;q)_n$ times $P_n(z_v;q,\mathsf t)$ by the explicit formula for the Macdonald polynomials of type $A_1$. Thus \eqref{eq:probe} is the Macdonald--Cauchy kernel with the single variable $y$ on one side (cf.~\cite[(4.14)]{Aganagic:2011sg}). 

The defect of spin $n/2$ is the sector of $n$ M2-branes, the coefficient of $y^n$, which multiplies the integrand by
\begin{equation}
\frac{(\mathsf t;q)_n}{(q;q)_n}\cdot P_n(z_v;q,\mathsf t)\,.
\end{equation}
The prefactor $(\mathsf t;q)_n/(q;q)_n$ does not depend on $z_v$, and we strip it off as a choice of normalization of the defect. Similar to the factor $1/(qt;q)_\infty$ of the separation of the two M5-branes that we normalize by to arrive at \eqref{eq:refinedint}, this factor represents the motion of the $n$ M2-branes along $D^2$---the positions of their endpoints in $\mathrm{Sym}^n\bC$ together with their fermionic partners (cf.~Section~\ref{sec:higgswilson}).

\paragraph{Dressed vs.~bare.} Each M2-brane contributes the ``single particle index'' $\frac{1-\mathsf t}{1-q}\,(z_v+z_v^{-1})\,y$, with the half index \eqref{eq:probe} being its plethystic exponential. At $t=1$, i.e.~$\mathsf t=q$, all but the static mode of the boson cancel, the prefactor is $1$, and $P_n(z;q,q)=s_n(z)$---the defect becomes equivalent to the bare Wilson line. 

For $t\ne1$, the cancellation won't take place and we see in the index all modes that the bare Wilson line is dressed by. Notice that both the choice of the boundary condition and the superpotential for the ``M2-brane fields'' $Q$ and $\tilde Q$ play important roles in the derivation, even though the half index does not depend on the latter. For example, the superpotential ensures that the $t$ (or $\mathsf t$) in $P_n$ is the same variable as that for the vertex factor $\Phi$. 

\paragraph{Boundary sectors.} This setup also explains why we should shift the label $a$ by $n$ at $v$ when $n$ is odd. Each M2-brane is charged under the center $\bZ_2$ of $\SU(2)_v$. Therefore, a stack of an odd number of M2-branes can only be screened by a sector of the boundary $\U(1)^s$ WZW model with odd charges under the Cartan $\U(1)_v\subset\SU(2)_v$ at $v$. In particular, the integral over $z_v$ imposes Gauss's law for the Cartan $\U(1)_v\subset\SU(2)_v$ over the disk $D^2$, and would simply vanish if $a$ and $n$ are not congruent mod 2. We implement this congruence relation by demanding that $a$ is shifted by $n$ at $v$, regardless of the parity of $n$
(cf.~\cite[Sec.~5.7.2]{Gukov:2025dol}).

\paragraph{Generalization and categorification.} For $A_{N-1}$ of higher rank, to have enough $y$'s to separate the Macdonald polynomials of different weights as in \eqref{eq:probeexp}, the probe should itself be a stack of $M\ge N-1$ M5-branes (or $M\ge N$ for the $\U(N)$ theory).
The key identity for general rank is the Cauchy identity for Macdonald polynomials \cite[Chapter~VI]{Macdonald:book}, of which \eqref{eq:probeexp} is the specialization to $N=2$, $M=1$. It would be interesting to understand how our derivation generalizes to other types of gauge groups, and whether the added fields should simply be $G$--$\U(M)_y$ bifundamentals, or $\U(M)_y$ should be more naturally replaced by, e.g.,~either $G$ or its Langlands dual. 

The expression \eqref{eq:probe}, as a plethystic exponential, can be categorified. And this is what leads to the Koszul complex of $\varphi$ acting on $V[[s]]$ as described in Section~\ref{sec:higgswilson} in the arc model for Higgs bundles on $D^2$.

\section*{Tool use}\phantomsection\label{sec:tooluse}

This work made substantial use of AI coding agents, including Claude Fable 5.1 and 5.2 and Opus 5.5 (Anthropic), DeepSeek V4.1-Flash, GLM-5.3 and GLM-5.3-Flash (on SDU's UCloud), and GPT-6, GPT-6.2 Astra and GPT-6.2 Sol (OpenAI). They were used to
\begin{itemize}
\item Develop and run computer code for the computations and checks, such as expansions of $q$- and $(q,t)$-series, lattice sums, verification of identities, and numerical tests, with key results reproduced by independently written programs (often by a different model). 
\item Carry out derivations and proofs, many of which are written out in \cite{AInote}.
\item Search the literature to find known statements and established results on this subject.
\item Proofread the manuscript, check its formulae, and assist in typesetting. In particular they drew all the plumbing graphs.
\end{itemize}
The author reviewed the AI-generated content included in the paper and is responsible for it. 

The programs were written in Python~3 with SymPy, NumPy and mpmath and SageMath. Some of our larger programs are run on SDU's computing cluster, UCloud. 

\bibliographystyle{utphys} 
\bibliography{refined}

\end{document}